\documentclass[12pt]{article}
\usepackage[margin=1.25in]{geometry}
\usepackage[T1]{fontenc}
\usepackage[utf8]{inputenc}
\usepackage{lmodern}
\usepackage{amsmath,amssymb,amsthm,mathtools}
\usepackage{booktabs,array,graphicx}
\usepackage{microtype}
\usepackage{enumitem}
\usepackage{setspace}
\usepackage{natbib}
\usepackage[colorlinks=true,linkcolor=blue,citecolor=blue,urlcolor=blue,filecolor=blue]{hyperref}
\newcommand{\V}{\operatorname{Var}}
\newcommand{\Cov}{\operatorname{Cov}}
\newcommand{\1}{\mathbf 1}
\newcommand{\cF}{\mathcal F}
\newcommand{\cR}{\mathcal R}
\newcommand{\cP}{\mathcal P}
\newcommand{\cC}{\mathcal C}
\newcommand{\cM}{\mathcal M}
\newcommand{\cB}{\mathcal B}

\newcommand{\R}{\mathbb R}
\newcommand{\toP}{\overset{p}{\longrightarrow}}
\newcommand{\toD}{\overset{d}{\longrightarrow}}
\theoremstyle{plain}
\newtheorem{theorem}{Theorem}
\newtheorem{proposition}{Proposition}
\newtheorem{corollary}{Corollary}
\newtheorem{lemma}{Lemma}
\newtheorem{assumption}{Assumption}

\title{Testing the Judge Leniency Design\\ When Judges Are Hard to Rank}
\author{Ulrich Hounyo\thanks{Department of Economics, University at Albany, State University of New York, 1400 Washington Avenue, Albany, NY 12222, USA. Email: \texttt{khounyo@albany.edu}.}}
\date{\today}
\begin{document}
\maketitle
\setstretch{1.4}
\begin{abstract}
\noindent Judge-leniency designs are often tested by sorting judges into groups by their estimated leniency and comparing outcomes across groups. When a judge's leniency is close to a group boundary, sampling error can put that judge in the wrong group, and a valid design can then fail the test. In a simulation with 20,000 cases, a recent test rejects a valid design 37 percent of the time at the five percent level, although its bootstrap re-estimates the groups. The same uncertainty limits the power of every valid test. I propose a test that compares judges in pairs and allows for pairs ranked in the wrong order. It controls size however close the judges are to the boundaries, and it detects small violations shared by many judges. In Miami-Dade bail records the groups often cannot be determined. In Philadelphia, apparent violations disappear once magistrates are compared within the same periods.
\end{abstract}


\section{Introduction}\label{sec:intro}

In many courts, cases are assigned to judges more or less at random, and some judges detain far more defendants than others. Researchers use these differences to estimate the effect of detention. The approach rests on two assumptions: judges affect outcomes only through the detention decision (exclusion), and a stricter judge detains everyone whom a more lenient judge would detain (monotonicity). Both assumptions have testable implications, and researchers now routinely test them \citep{frandsenlefgrenleslie2023,chynfrandsenleslie2025,gphk2026}. Violations do occur: \citet{sigstad2026} finds frequent violations of strict monotonicity in judicial panels.

A popular approach sorts judges into groups by their detention rates and compares case outcomes across the groups. \citet[hereafter CHMW]{chmw2024} show that, taken over all possible groupings, these comparisons exhaust what the data can reveal about the design. But detention rates must be estimated from each judge's cases, so the groups are estimated too. CHMW handle this by re-estimating the groups in every bootstrap sample. I show that this correction can fail and propose a test that remains valid however close the judges are to one another and to the group boundaries. The new test compares judges in pairs and makes an allowance for pairs that may be ranked in the wrong order.

A simple example shows what can go wrong. Consider two judges who agree on almost every case. Each detains close to half of the defendants, one is slightly stricter than the other, and a detention rate of one half happens to separate the lenient group from the strict group. The few defendants whom only the stricter judge would detain are convicted if detained. This design satisfies exclusion and monotonicity. Yet in a given sample the two estimated detention rates are in the wrong order almost half of the time. When that happens, the additional convictions show up in the lenient group, the data look like a violation of monotonicity, and the test rejects.

More data do not solve the problem when the two judges are close enough: the estimated rates converge to one half, but their order remains uncertain. Re-estimating the groups in the bootstrap does not help either, because the bootstrap distribution is centered at the sample contrast, which already has the wrong sign. Take 20{,}000 cases split evenly between two judges whose detention rates differ by 0.2 percentage points. At a nominal level of five percent, the CHMW test rejects this valid design in 37 percent of simulated assignments. It rejects just as often in a balance test, where the outcome is a characteristic fixed before assignment. What matters is the gap between the judges relative to the sampling error, not the size of the caseloads. Proposition~\ref{prop:pluginsize} derives the limiting rejection probability, which can be close to one half at any nominal level. The result also holds when a third, clearly more lenient judge is added, so it is not a weak-instrument problem.

No valid test can remove this problem entirely. Theorem~\ref{thm:power} constructs two-judge designs in which group membership is hard to learn, even though the violation would be plain to anyone who knew the true groups. In one of them the judge near the boundary hears two percent of the cases. A test that uses the true groups then rejects with limiting probability of at least 99 percent, whereas no test that controls size under exclusion and monotonicity can exceed 21 percent. As that judge's share goes to zero, the gap approaches one minus the size of the test, its largest possible value (Corollary~\ref{cor:sharp}). The bound applies to all valid tests, whether or not they use groups, because in such designs the data cannot reveal the violation. It also covers a case that CHMW leave for future research, in which all propensities converge to one another at the root-$n$ rate.

Whether such errors matter in a given court depends on how its judges are distributed around the boundary. Theorem~\ref{thm:supportphase} describes the effect of misclassification for a few large judges, for a continuum of judges, and for cases in between. The CHMW correction is designed for courts with many judges and relies on the density of detention rates at the boundary. A density describes a court with a very large number of judges well, but not one with eight. In a simulated court with 100 judges whose rates are spread around the boundary, the CHMW test rejects a true null in five to six percent of samples and has high power.

The test I propose in Section~\ref{sec:ua}, the pooled pairwise test, builds on a simple property of valid designs. The share of cases that end in detention and a given outcome can differ between two judges by no more than the difference in their detention rates. Judges are ranked in a training sample, and lenient judges are matched with strict ones. In the remaining cases the test averages the outcome differences over these pairs, after subtracting the estimated difference in detention rates for any pair that appears to be in the wrong order. Theorem~\ref{thm:pooled} shows that the test controls size for any number of judges, even when the ranking is wrong. Proposition~\ref{prop:clusterpooled} extends this result to courts that assign whole court dates rather than single cases.

A simpler alternative is to compare all pairs of judges and adjust for multiple comparisons. CHMW propose a finite-sample test of this type for binary outcomes; it does not require the judges to be ordered either. It works well when there are few judges or when one judge departs sharply from the others, but it has little power against a small violation shared by many judges. In a simulated court with 100 judges and 1{,}000 cases per judge, the test of all pairs detects a one-point violation in 7 percent of samples. The pooled test detects it in 95 percent, and in 88 percent when the judges crowd a boundary. A test based on average outcomes, as in \citet{frandsenlefgrenleslie2023}, detects it in at most 6 percent, because the judge means still lie on a smooth curve with a bounded slope. The CHMW grouped test is more powerful than all three in this setting, but, as the example above shows, it need not control size when there are few judges. Since the pooled test and the test of all pairs detect different violations, I recommend using both and splitting the level between them.

The empirical analysis uses bail records from two courts. In Miami-Dade, judges sit together on so few comparable court dates that their groups cannot be determined, and under a finer stratification no comparable judges remain. Philadelphia has only eight magistrates, each with a large caseload. There the grouped tests do not reject, whereas the pairwise tests reject strongly, because the groups average over the two magistrates who differ most. But these rejections do not survive a check for time effects. The two magistrates share a shift and sat in successive periods, and their gap is almost exactly matched by the change over the same periods among the magistrates who sat throughout. When only magistrates who sat in the same period are compared, neither the test of all pairs nor the pooled test rejects. A pairwise test, like a grouped one, needs judges who heard cases in the same periods. The applications are meant to compare the tests, not to revisit the original studies.

\paragraph{Related literature.} Group membership is a discontinuous function of the first-stage estimate, so the results on generated regressors \citep{pagan1984,mammenrotheschienle2012} do not apply, and orthogonal moments \citep{dml2018} do not remove the first-stage error. Nor is this a problem of threshold estimation in the sense of \citet{hansen2000} and \citet{canerhansen2004}, where the threshold is unknown and the variable that crosses it is observed. Here the cell endpoints are known, and it is the leniencies that cross them that are estimated. The problem is closer to inference after model selection \citep{leebpotscher2005}, inference on nondifferentiable functionals \citep{hiranoporter2012,fangsantos2019}, and uncertain group membership in panel data \citep{dzemskiokui2024}. \citet{elliottmullerwatson2015} bound the power of valid tests when a nuisance parameter is present under the null and compute nearly optimal tests. Theorem~\ref{thm:power} is a bound of the same type, derived analytically for the assignment experiment. \citet{mccloskey2017} and \citet{romanokshaikhwolf2014} combine confidence sets with second-stage tests in other nonregular problems. I also draw on work on many moment inequalities \citep{andrewssoares2010,cck2019,coxshi2023} and on design-based inference \citep{abadie2020,abadie2023}. Other tests of instrument validity include \citet{kitagawa2015} and \citet{mourifiewan2017}.

Section~\ref{sec:sharp} sets out the design. Sections~\ref{sec:power} and~\ref{sec:generated} contain the bound on power and the analysis of boundary errors, and Section~\ref{sec:ua} the pooled test. Sections~\ref{sec:mc} and~\ref{sec:empirical} report simulations and applications. Proofs are in Appendices A to C, and further results in Appendices S1 to S5.

\section{Design, restrictions and null hypotheses}\label{sec:sharp}

\subsection{The assignment experiment}

There are $N$ cases and $J=J_N$ judges. Case $i$ has covariates $X_i$, a potential treatment $D_i(j)\in\{0,1\}$ under each judge $j$, and potential outcomes $Y_i(d,j)$. Write $Y_i(j)=Y_i(D_i(j),j)$. The judge assigned to case $i$ is $Z_i$, and the data contain $D_i=D_i(Z_i)$ and $Y_i=Y_i(Z_i)$. The collection
\[
\cF_N=\sigma\{Y_i(d,j),D_i(j),X_i:\ i\le N,\ d\in\{0,1\},\ j\le J\}
\]
is called the \emph{schedule}. I condition on the schedule throughout, so that assignment is the only source of randomness, and probabilities, expectations and variances are conditional on $\cF_N$ unless stated otherwise. Because courts often assign cases in batches, I partition the cases into $G=G_N$ assignment clusters $C_1,\ldots,C_G$ and let $Z_{C_g}$ collect the assignments in cluster $g$.

\begin{assumption}[Assignment]\label{as:assign}
Conditional on $\cF_N$, the vectors $Z_{C_1},\ldots,Z_{C_G}$ are independent. Dependence within a cluster is unrestricted.
\end{assumption}

To simplify the notation, suppose that every case has the same probability $\pi_j>0$ of being assigned to judge $j$, with $\sum_j\pi_j=1$. If there are several strata, such as courts crossed with years, $j$ indexes a judge within a stratum and all comparisons are made within strata. Randomized rosters and fixed calendars are treated in Appendix~\ref{app:rosters}.

The \emph{propensity} of judge $j$ is the share of all cases that the judge would treat, $p_j=N^{-1}\sum_iD_i(j)$. Given the schedule it is a fixed number; only its estimate is random. For a set $\mathcal Y$ of outcomes define the signed judge means
\[
\mu_{1j}(\mathcal Y)=\frac1N\sum_iD_i(j)\1\{Y_i(j)\in\mathcal Y\},\qquad
\mu_{0j}(\mathcal Y)=-\frac1N\sum_i\{1-D_i(j)\}\1\{Y_i(j)\in\mathcal Y\}.
\]
With the minus sign, both means are weakly increasing in the propensity under the assumptions tested below.

\subsection{Grouped restrictions}

A \emph{cell} is a closed interval $I\subseteq[0,1]$ of propensities. Judge $j$ belongs to the cell if $p_j\in I$. The exposure of the cell and its signed outcome mean are
\[
w(I)=\sum_j\pi_j\1\{p_j\in I\},\qquad
m_d(\mathcal Y,I)=\sum_j\pi_j\mu_{dj}(\mathcal Y)\1\{p_j\in I\}.
\]
Let $I_2$ and $I_1$ be two cells whose lower and upper endpoints are weakly ordered, with $I_2$ the lower cell. The grouped restriction of CHMW is
\begin{equation}\label{eq:sharp}
\nu_d(\mathcal Y;I_2,I_1)=m_d(\mathcal Y,I_2)\,w(I_1)-m_d(\mathcal Y,I_1)\,w(I_2)\le0 .
\end{equation}
If both cells contain judges, \eqref{eq:sharp} states that the average of $\mu_{dj}(\mathcal Y)$ is no larger in the lower cell than in the upper one. If one of them is empty, it holds with equality. The outcome sets $\mathcal Y$ are half-open intervals $(y,y']$. Cells are closed, as in CHMW, so a judge whose propensity equals a common endpoint belongs to both adjacent cells.

The researcher fixes a finite list $\cR_N$ of restrictions $r=(d,\mathcal Y,I_2,I_1)$ in advance. I write $\nu_{N,r}$ for the corresponding value of $\nu_d(\mathcal Y;I_2,I_1)$. The \emph{grouped null} is
\[
H_0^{\rm grp}:\quad \nu_{N,r}\le0\ \text{ for every } r\in\cR_N .
\]

\subsection{Grouped and structural null hypotheses}

The \emph{structural null} $H_0^{\rm str}$ states that exclusion and monotonicity hold: $Y_i(d,j)=Y_i(d)$ for all $i,d,j$, and $p_j\ge p_k$ implies $D_i(j)\ge D_i(k)$ for every case.

\begin{proposition}[The structural null implies the grouped null]\label{prop:primitivenull}
Suppose assignment probabilities are common across cases and $H_0^{\rm str}$ holds. Then $\mu_{dj}(\mathcal Y)$ is a nondecreasing function of $p_j$ for $d=0,1$ and every $\mathcal Y$, and \eqref{eq:sharp} holds for every pair of ordered cells. With several strata, the same is true within each stratum. Restrictions pooled across strata hold if that function is the same in every stratum.
\end{proposition}

The converse is not true. Suppose three judges have equal caseloads, propensities $(.2,.4,.6)$, and shares $(.15,.10,.25)$ of cases that are treated with a positive outcome, while all untreated cases have a zero outcome. The second judge treats more cases than the first but has fewer treated positives, which contradicts monotonicity and exclusion. If the judges are grouped into the cells $[0,1/2]$ and $[1/2,1]$, the first two are averaged and every restriction \eqref{eq:sharp} holds.

The structural null can also be tested without cells. For judges $j$ and $k$, let $\Delta p=p_j-p_k$ and $\Delta_d=\mu_{dj}(\mathcal Y)-\mu_{dk}(\mathcal Y)$. Then $H_0^{\rm str}$ implies
\begin{equation}\label{eq:cellfree}
\Delta_d\,(\Delta p-\Delta_d)\ge0,\qquad d=0,1 .
\end{equation}
That is, $\Delta_d$ lies between zero and $\Delta p$, whether $\Delta p$ is positive or negative. The finite-sample test of CHMW uses the condition $\Delta_d\,\Delta p\ge0$ for the event that a binary outcome equals one. Applied to a set and to its complement, this condition gives \eqref{eq:cellfree}. If \eqref{eq:cellfree} holds for all pairs and all outcome sets, the observed distributions are compatible with $H_0^{\rm str}$. This is the sharpness result of CHMW, stated for pairs of judges (Appendix~\ref{app:cellfree}). I refer to tests based on \eqref{eq:cellfree} as \emph{cell-free}. A test that uses only some of the pairs, such as the pooled test of Section~\ref{sec:ua}, checks a consequence of the structural null rather than all of its implications.

By Proposition~\ref{prop:primitivenull}, rejecting the grouped null implies rejecting the structural null. If the grouped null is not rejected, one can only conclude that the chosen groups show no violation. The reason to use groups is precision, since a cell averages over the cases of many judges, and the simulations in Section~\ref{sec:mc} show how large this advantage can be.

\subsection{Estimated membership}

Let $B_j=\sum_i\1\{Z_i=j\}$ be the caseload of judge $j$ and $A_j=\sum_iD_i\1\{Z_i=j\}$ the number of treated cases. The estimated propensity is $\widehat p_j=A_j/B_j$, with $\widehat p_j=1/2$ if $B_j=0$. I write $m=(\1\{p_j\in I\})_{j,I}$ for a \emph{membership pattern}, where $I$ runs over the cells used in $\cR_N$. The true pattern is $m_N^0$ and the plug-in pattern uses $\widehat p_j$. A \emph{membership oracle} is a test that knows $m_N^0$ but still has to estimate the outcome means.

Let $\partial I$ be the endpoints of a closed interval $I$. Membership changes only if the estimation error exceeds the distance to an endpoint:
\begin{equation}\label{eq:cross}
\bigl|\1\{\widehat p_j\in I\}-\1\{p_j\in I\}\bigr|
\le\1\bigl\{\operatorname{dist}(p_j,\partial I)\le|\widehat p_j-p_j|\bigr\}.
\end{equation}
If $p_j$ stays away from every endpoint, membership is recovered because $\widehat p_j$ is consistent. This is no longer true when the distance to an endpoint is of the same order as the estimation error, and in that case no other classification rule does better.

\begin{proposition}[Membership cannot be learned near a boundary]\label{prop:minimax}
Let $K_n$ be binomial with parameters $n$ and $p$, and let $g(p)=\1\{p\ge b\}$ for a fixed boundary $b\in(0,1)$. For every $h>0$,
\[
\liminf_{n\to\infty}\inf_{\widehat g_n}\max_{p=b\pm h/\sqrt n}P_p\{\widehat g_n(K_n)\ne g(p)\}
=\Phi\!\left(-\frac{h}{\sqrt{b(1-b)}}\right),
\]
where the infimum is over all classifiers and $\Phi$ is the standard normal distribution function. The plug-in rule $\1\{K_n/n\ge b\}$ attains the limit. Over the neighborhood $0<|p-b|\le\bar h/\sqrt n$, the worst-case error of any classifier has lower limit at least one half, for every $\bar h>0$.
\end{proposition}

The sample sizes needed to classify a judge reliably can be large. Suppose a detention rate of 49.5 percent is to be told apart from one of 50.5 percent, with an error probability of at most five percent in each direction. This takes 27{,}055 cases per judge (Appendix~\ref{app:classification}). The same bound applies to a training sample, so sample splitting does not recover the groups.

I now show how misclassification affects the size of the CHMW test, in the version for judge identities and a binary outcome. The test statistic is a weighted sum of squared positive parts of studentized contrasts over a grid of cells. Standard errors and critical values come from a weighted bootstrap with moment selection, in which the propensities are re-estimated in each draw. The details are in Appendix~\ref{app:powerproof}.

Let judges $L$ and $H$ each receive a share $q\le1/2$ of the cases. If $q<1/2$, the remaining cases are heard by a judge $S$ whose propensity is close to $.3$. Cases are assigned independently. Let $(V_1,V_2)$ be standard normal variables with correlation $q/(1-q)$.

\begin{proposition}[A valid design can be rejected]\label{prop:pluginsize}
Let $\alpha\in(0,1/2)$, $q\in[.01,1/2]$ and $cq^2\ge10^{-5}$. There is a sequence of schedules satisfying $H_0^{\rm str}$, with $p_L<1/2<p_H$ and $\sqrt N(p_H-p_L)\to c$, along which the CHMW test of nominal level $\alpha$ rejects with probability tending to
\[
P\bigl\{\min(V_1,V_2)>c_q\bigr\},\qquad c_q=c\sqrt{\frac{q}{1-q}} .
\]
If cases are instead drawn independently from a population with the same proportions, the limit is $\Phi(-c\sqrt q)^2$.
\end{proposition}

The lower bounds on $q$ and $cq^2$ come from the tuning constants of CHMW and are of no practical importance. With two judges ($q=1/2$) the first limit equals $\Phi(-c)$, which is close to one half when $c$ is small. With three judges who hear equal shares of the cases it is close to one third for small $c$. Under independent sampling, which is the framework of CHMW, both numbers become one quarter. The limits are the same at every nominal level $\alpha<1/2$.

For two judges this is the example of the introduction. Judges $L$ and $H$ disagree on about $c\sqrt N$ cases. Suppose $L$ happens to receive more than half of the cases that both would treat. Then $H$ receives fewer than half of them, and the estimated propensity of $H$ tends to fall below one half. When both estimates are on the wrong side of one half, the marginal cases end up in the lower cell. The CHMW bootstrap reverses the order of the judges in some of its draws, but the draws are centered at the sample contrast. A draw in which the judges return to the correct order lowers the contrast and therefore does not raise the critical value.

CHMW establish uniform size control over a compact class of designs. For discrete propensities they note that a convergent sequence in this class is eventually constant, and they leave the case in which all propensities converge to one another for future research. The designs of Proposition~\ref{prop:pluginsize}, in which two judges approach an endpoint, are therefore outside the scope of their theorem, and the proposition does not contradict it. What it shows is that this case matters, even when the instrument is strong: the propensity of judge $S$ is about $.2$ below the others. The bootstrap fails at the expansion of the cell means in the first-stage parameter. The expansion uses a density for the propensity, whereas with finitely many judges the cell means jump when a propensity crosses an endpoint.

None of this happens when all judges are far from the endpoints relative to the sampling error. In other valid designs a test with estimated cells rejects too rarely (Appendix~\ref{app:twosign}).

\section{Limits of power}\label{sec:power}

Proposition~\ref{prop:minimax} concerns classification. A test need not classify judges, but the uncertainty about their order still limits its power.

A Gaussian example explains why. Let $X\sim N(h,1)$ measure the position of a judge relative to a boundary, and let $Y\sim N(\mu,1)$, independent of $X$, measure the outcome contrast. Suppose that there is a violation only if $\mu>0$ and the judge is above the boundary, $h>0$. The null is then $\{h\le0\}\cup\{\mu\le0\}$. An alternative $(h_1,\mu_1)$ with $h_1,\mu_1>0$ differs from the null point $(0,\mu_1)$ only in the distribution of $X$. By the Neyman--Pearson lemma, a test of level $\alpha$ has power of at most $\Phi(h_1-z_{1-\alpha})$, where $z_{1-\alpha}=\Phi^{-1}(1-\alpha)$. This bound does not involve $\mu_1$, so even very strong evidence on outcomes cannot compensate for uncertainty about the position of the judge.

The same argument can be made in the assignment experiment. Suppose there are two judges, $L$ and $H$, and each case is assigned independently to $H$ with known probability $q\in(0,1)$ and to $L$ otherwise. The cells are $[0,1/2]$ and $[1/2,1]$, and the restriction $r$ concerns treated cases with outcomes in $(0,1]$. For $c>0$ and $\rho\in(0,1)$ define
\begin{align*}
\mathcal I&=q(1-q)c^2\min\left\{\frac{16}{1-\rho^2},\ \frac{4}{\rho(2-\rho)}\right\},\\
\overline\omega&=\min\left\{1,\ \frac{\Phi(\sqrt{\mathcal I}-z_{1-\alpha})}{2\Phi(c)-1}\right\},\qquad
\underline\omega=\Phi\!\left(c\sqrt{\frac{2q(1-q)}{\rho}}-z_{1-\alpha/2}\right).
\end{align*}

\begin{theorem}[Limits of power]\label{thm:power}
Fix $q,\alpha,\rho\in(0,1)$ and $c>0$ in the two-judge design. Let $\varphi_N\in[0,1]$ be any sequence of tests with
\[
\limsup_{N\to\infty}\ \sup_{\cF_N\in H_0^{\rm str}}E[\varphi_N\mid\cF_N]\le\alpha .
\]
There is a sequence of schedules, which may depend on the tests, with the following properties.
\begin{enumerate}[label=\textup{(\roman*)},leftmargin=2.4em]
\item Exclusion holds, $p_L<1/2<p_H$, and $\sqrt N(p_H-p_L)\to c$. The grouped restriction is violated, with $\sqrt N\,\nu_{N,r}\to q(1-q)c$. The variance of the linearized statistic for $\sqrt N\nu_{N,r}$ at the true cells tends to $q(1-q)(\rho/2)(1-\rho/2)>0$.
\item Along this sequence, $\limsup_N E[\varphi_N\mid\cF_N]\le\overline\omega$.
\item There is a test that uses the true cells, has level $\alpha$ under the grouped null for every $N$, and has power with lower limit at least $\underline\omega$ along this sequence.
\end{enumerate}
\end{theorem}

In the proof I construct two distributions over schedules. All schedules drawn from the first satisfy exclusion and monotonicity. In those drawn from the second, some defendants would be treated only by $H$ and others only by $L$, so monotonicity fails. The two distributions generate nearly the same data. They differ in which judge has the higher propensity and by how much, and this is hard to learn when the propensities are $c/\sqrt N$ apart. The averaging over schedules is used only in the proof; the theorem concerns fixed schedules.

The bound applies to every test that is valid under the structural null, including cell-free tests such as the finite-sample test of CHMW. The benchmark in part (iii) controls size over the larger grouped null, and its only additional information is which judge belongs to which cell. The limiting variance in part (i) is positive, so the statistic is not degenerate. For $\alpha=.05$ and $(q,c,\rho)=(.1,.5,.005)$ the two bounds are $\overline\omega=.387$ and $\underline\omega=.851$, and for $(q,c,\rho)=(.02,1,.002)$ they are $.204$ and $.993$.

\begin{corollary}[The gap is as large as it can be]\label{cor:sharp}
For every $\alpha\in(0,1)$ and $\varepsilon>0$ there are fixed $q,\rho\in(0,1)$ and $c>0$ with $\overline\omega\le\alpha+\varepsilon$ and $\underline\omega\ge1-\varepsilon$. Consequently, over two-judge designs, the largest asymptotic power loss relative to the oracle test in Theorem~\ref{thm:power}\textup{(iii)} is at least $1-\alpha$ for every family of uniformly valid tests. The test that ignores the data and rejects with probability $\alpha$ never loses more than $1-\alpha$.
\end{corollary}

\begin{figure}[t]
\centering
\includegraphics[width=.98\textwidth]{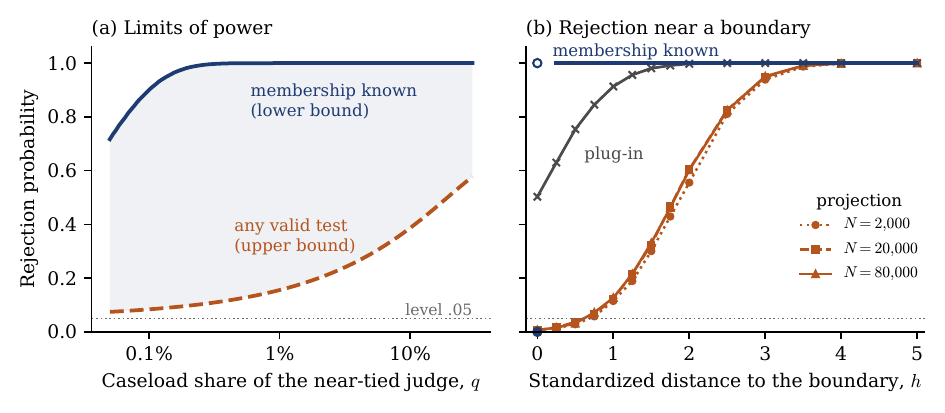}
\caption{Limits of power and rejection near a boundary}\label{fig:power}
\begin{minipage}{.96\textwidth}\footnotesize
Notes: Level .05. Panel (a) plots $\overline\omega$ and $\underline\omega$ from Theorem~\ref{thm:power} for $\rho=.0005$, with $c$ chosen at each $q$ to minimize $\overline\omega$. Panel (b) plots simulated rejection frequencies for two judges with equal expected caseloads, propensities $1/2\pm h/\sqrt N$, and treated-positive shares $.35$ (lower propensity) and $.15$ (higher propensity). The grouped null holds at $h=0$ and fails for $h>0$. The test with known membership rejects with frequency zero at $h=0$ and one at every $h>0$ shown. The plug-in curve is for $N=20{,}000$. Each point uses 10{,}000 assignments.
\end{minipage}
\end{figure}

\noindent According to this worst-case criterion, no valid test improves on rejecting at random with probability $\alpha$. The extreme case arises when $q\to0$, $c\to\infty$ and $c^2q\to0$. The judge with share $q$ then hears about $qN$ cases, and the standard error of the estimated propensity is of order $(qN)^{-1/2}$. The gap $c/\sqrt N$ between the two propensities is small relative to this error, so the order of the judges is essentially unknown. Yet the outcome contrast would be clear to someone who knew it. An example is a court with one dominant group of judges and a single small judge near a boundary. Figure~\ref{fig:power}(a) plots the two bounds as functions of $q$.

How much misclassification matters in a given court depends on where its judges are, which I turn to next.

\section{When boundary errors matter}\label{sec:generated}

Let $\widetilde p_j\in[0,1]$ be a perturbed propensity, such as an estimate. Let $I=[a,b]$ with $0\le a<b\le1$, and let $\xi_j$ be bounded weights, $|\xi_j|\le M$. The choice $\xi_j=1$ gives the exposure of a cell and $\xi_j=\mu_{dj}(\mathcal Y)$ gives its outcome mean. The quantity of interest is the change in the cell total,
\[
\Delta_N=\sum_j\pi_j\xi_j\bigl[\1\{\widetilde p_j\in I\}-\1\{p_j\in I\}\bigr].
\]
Let $r_N\downarrow0$ be the scale of the first-stage error and $\varrho_N=\max_j|\widetilde p_j-p_j|$. Let
\[
\mathcal E_N(u)=\sum_j\pi_j\1\{\operatorname{dist}(p_j,\{a,b\}\cap(0,1))\le u\}
\]
be the exposure within distance $u$ of an interior endpoint. The distance to an empty set is infinite. The endpoints zero and one can be ignored because propensities cannot cross them. All quantities may change with $N$.

\begin{theorem}[Boundary effects and the local distribution of judges]\label{thm:supportphase}
The following statements hold.
\begin{enumerate}[label=\textup{(\roman*)},leftmargin=2.4em]
\item \emph{Separation.} $|\Delta_N|\le M \mathcal E_N(\varrho_N)$. Suppose $\varrho_N=O_p(r_N)$. If the distance from the propensities to the interior endpoints, divided by $r_N$, diverges, then every membership is recovered with probability approaching one. If $\mathcal E_N(Cr_N)=o(r_N)$ for every $C>0$, then $\Delta_N=o_p(r_N)$.
\item \emph{Contact.} Let $\xi_j=1$ for all $j$. If with probability at least $\kappa>0$ one judge with exposure at least $\underline\pi>0$ changes membership and no other judge does, then $P(|\Delta_N|\ge\underline\pi)\ge\kappa$.
\item \emph{Local limit.} Let $\widetilde p_j=p_j+r_Nv_j+o(r_N)$ uniformly in $j$, with $v_j$ deterministic and bounded. For each interior endpoint $e\in\{a,b\}\cap(0,1)$ let
\[
\Lambda_{N,e}=r_N^{-1}\sum_j\pi_j\,\delta_{((p_j-e)/r_N,\ v_j,\ \xi_j)} ,
\]
where $\delta_x$ is a unit mass at $x$. Suppose $\Lambda_{N,e}$ converges vaguely to a locally finite measure $\Lambda_e$ that gives no mass to $\{u=0\}$ or $\{u+v=0\}$. Then
\[
\frac{\Delta_N}{r_N}\to F_a-F_b,\qquad
F_e=\int\xi\bigl[\1\{u+v\ge0\}-\1\{u\ge0\}\bigr]\,d\Lambda_e(u,v,\xi),
\]
with $F_e=0$ for $e\in\{0,1\}$. If $\Lambda_e=du\otimes Q_e(dv,d\xi)$, then $F_e=\int\xi v\,dQ_e$.
\end{enumerate}
\end{theorem}

In the situation of part (i), the estimated cells can be treated as known. If a single large judge is at a boundary, as in part (ii), the error in the cell total does not vanish. Part (iii) gives the limit when judges lie within a distance of order $r_N$ of an endpoint.

The last statement in part (iii) is the case of a density. If judges are spread smoothly around the endpoint and $\xi$ and $v$ are functions of the propensity, $F_e$ is the density at $e$ times $\xi(e)v(e)$. The first-stage correction in CHMW has this form, and its derivation uses the density of the propensity at the cell endpoints. With equal caseloads, a smooth limit requires many judges within $r_N$ of the boundary, that is, $Jr_N\to\infty$. For judge-specific rates $r_N$ is of order $\sqrt{J/N}$, so the requirement is $J^3/N\to\infty$. In the Philadelphia data, $J=8$ and $N=331{,}971$ give a value of $J^3/N$ of about $.0015$. For the simulated court with 100 judges in Section~\ref{sec:mc} the value is 10.

If $Jr_N$ converges to a finite positive constant, a limit exists but does not take the form of a density. With equally spaced judges it depends on how many of them cross, and hence on where the boundary lies between two neighboring judges. Appendix~\ref{app:support} contains an example with boundary $1/3$ in which the scaled change has limits $10/7$ and $5/7$ along two subsequences. In simulations of this example, a density correction with nominal size five percent rejects a true null in up to 39 percent of draws. The same correction works well when there are many judges.

The problem becomes more severe with finer grids. If the grid has endpoints $a/k$ for $k\le Q$, every interval of half-width $1/(2Q)$ or more contains an endpoint, wherever it is centered (Appendix~\ref{app:grid}). When the grid is fine relative to the first-stage error, the membership of every judge is therefore uncertain. This argues for coarse grids that are chosen before looking at the data.

\section{A pooled pairwise test}\label{sec:ua}

\subsection{Construction}

Splitting the sample makes the groups independent of the test data, but it does not put every judge on the right side of a boundary. The test below allows for such errors. Under the structural null, \eqref{eq:cellfree} implies that for any two judges, in either order,
\begin{equation}\label{eq:slack}
\mu_{dj}(\mathcal Y)-\mu_{dk}(\mathcal Y)\le(p_j-p_k)_+,\qquad d=0,1,
\end{equation}
where $(x)_+=\max\{x,0\}$. If $j$ is more lenient than $k$, the right-hand side is zero and \eqref{eq:slack} is the usual monotonicity restriction. If instead $j$ is the stricter judge, the left-hand side may be positive, but it cannot exceed the difference between the two propensities. This difference is small for judges who are likely to be ranked incorrectly. \citet{frandsenlefgrenleslie2023} use a similar property of average outcomes, which in a valid design lie on a function of the propensity with a bounded slope. Their test fits such a function to the averages of all judges. The pooled test instead compares the joint distribution of treatment and outcome within pairs of judges, and it remains valid when the pairs are formed from a wrong ranking. This matters for power. In the simulations of Section~\ref{sec:mc}, stricter judges detain fewer defendants with a positive outcome, which the structural null rules out. The judge means show only a small and smooth decline in the outcome, which a negative treatment effect could also explain.

The test averages \eqref{eq:slack} over pairs chosen in a training sample, as follows.
\begin{enumerate}[leftmargin=1.8em,itemsep=1pt]
\item Place each case in a training sample with probability $\tau$, independently. The other cases form the test sample. Let $B_j'$ be the number of test cases of judge $j$.
\item Rank judges by their propensities in the training sample. Form $\bar J=\lfloor J/2\rfloor$ disjoint pairs $(j_h,k_h)$ by matching the judge with rank $h$ to the judge with rank $h+\lceil J/2\rceil$. This keeps the two judges of each pair far apart, which matters for power (Section~\ref{subsec:pooledpower}). Choose weights $\varpi_h\ge0$ with $\sum_h\varpi_h=1$. I use $\varpi_h\propto(1/B_{j_h}'+1/B_{k_h}')^{-1}$.
\item From the test sample alone compute $\widehat p_j$ and $\widehat\mu_{dj}(\mathcal Y)$, the sample means under judge $j$. For each $(d,\mathcal Y)$ in a fixed list of $R$ restrictions form
\begin{equation}\label{eq:pooled}
T_{d,\mathcal Y}=\frac{1}{\widehat s_{d,\mathcal Y}}\sum_{h=1}^{\bar J}\varpi_h\bigl\{\widehat\mu_{dj_h}(\mathcal Y)-\widehat\mu_{dk_h}(\mathcal Y)-(\widehat p_{j_h}-\widehat p_{k_h})_+\bigr\}.
\end{equation}
\item Reject if $R\,\min_{d,\mathcal Y}\{1-\Phi(T_{d,\mathcal Y})\}\le\alpha$.
\end{enumerate}
With a binary outcome there are $R=4$ restrictions, one for each combination of $d\in\{0,1\}$ and the events $Y=1$ and $Y=0$. In general, each event should be included together with its complement, because both are needed to obtain \eqref{eq:cellfree}.

The standard error has to be valid for either order of a pair. For $\lambda\in\{0,1\}$ let $\widehat\sigma_{dj}^2(\lambda)$ be the sample variance, over the test cases of judge $j$, of the variable whose mean is $\widehat\mu_{dj}(\mathcal Y)-\lambda\widehat p_j$. Define $\mathcal O_h\subseteq\{0,1\}$ to be $\{0\}$ if $\widehat p_{k_h}-\widehat p_{j_h}$ exceeds $\sqrt{\log N}$ times its standard error, $\{1\}$ if $\widehat p_{j_h}-\widehat p_{k_h}$ does, and $\{0,1\}$ otherwise. Then
\begin{equation}\label{eq:pooledse}
\widehat s_{d,\mathcal Y}^{\,2}=\sum_{h=1}^{\bar J}\varpi_h^2\max_{\lambda\in\mathcal O_h}\sum_{j\in\{j_h,k_h\}}\frac{\max\{\widehat\sigma_{dj}^2(\lambda),\epsilon\}}{B_j'} .
\end{equation}
The constant $\epsilon>0$ bounds the variances from below, here and in the standard errors of the propensity differences. It matters only when a judge has almost no cases of a given kind. The floor can only make the test more conservative, and the proof uses it to keep the standard error away from zero. In the simulations I set $\epsilon=.01$ and $\tau=.2$; with $\epsilon=.001$ the rejection rates are the same up to simulation error.

\subsection{Validity}

\begin{theorem}[Validity without separation]\label{thm:pooled}
Let cases be assigned independently with common assignment probabilities. Fix $\tau$, $\epsilon$, $R$ and $\alpha\in(0,1/2)$. Let $\mathcal C_N$ be a set of schedules, each with its assignment probabilities, that satisfy $H_0^{\rm str}$. Suppose that for some $b_N\to\infty$,
\[
\inf_{\mathcal C_N}P\Bigl\{\min_{h\le\bar J}\min(B_{j_h}',B_{k_h}')\ge b_N\Bigr\}\to1 .
\]
Then the pooled pairwise test satisfies
\[
\limsup_{N\to\infty}\ \sup_{\mathcal C_N}P\Bigl[R\min_{d,\mathcal Y}\{1-\Phi(T_{d,\mathcal Y})\}\le\alpha\Bigr]\le\alpha .
\]
\end{theorem}

The number of judges may be fixed or grow with $N$, and the theorem places no condition on the distance between judges or between judges and a boundary.

To see why the test is valid, fix the training sample. The pairs are then fixed, and $H_0^{\rm str}$ still holds among the test cases. From here on $p_j$ and $\mu_{dj}$ are averages over the test cases. Let $\lambda_h=1$ if $p_{j_h}>p_{k_h}$ and $\lambda_h=0$ otherwise. Since $(x)_+\ge\lambda x$ for $\lambda\in\{0,1\}$, the sum in \eqref{eq:pooled} is at most
\[
\sum_h\varpi_h\bigl[\{\widehat\mu_{dj_h}(\mathcal Y)-\lambda_h\widehat p_{j_h}\}-\{\widehat\mu_{dk_h}(\mathcal Y)-\lambda_h\widehat p_{k_h}\}\bigr].
\]
This upper bound is linear in sample means, and by \eqref{eq:cellfree} its expectation is not positive. It follows that a wrong order cannot raise the rejection probability above its nominal level in large samples. The standard error in \eqref{eq:pooledse} accounts for the fact that $\lambda_h$ is unknown, except in a negligible fraction of pairs. The proof is in Appendix~\ref{app:pooledproof}.

Because the test is valid under the structural null, the bound in Theorem~\ref{thm:power} applies to it. In the designs of that theorem the violation is as large as the difference between the propensities. The data then cannot distinguish a violation from two judges in the wrong order, and because of the allowance $(p_j-p_k)_+$ the test has little power.

If there are several strata, pairs are formed within strata and the sum in \eqref{eq:pooled} runs over all of them. The theorem extends to any fixed number of strata. The p-value depends on the random split. To reduce this dependence one can use several splits and report twice the median p-value, which is also valid \citep{meinshausenmeierbuhlmann2009}.

Many courts assign whole batches of cases, such as all cases on a court date. The test then works with clusters in place of cases.

\begin{proposition}[Assignment of whole clusters]\label{prop:clusterpooled}
Suppose each cluster $C_g$ is assigned as a whole to one judge, independently across clusters and with common probabilities, and the training sample is drawn by clusters. Let $n$ be the number of test cases, $G'$ the number of test clusters and $H_j$ the number of test clusters of judge $j$. For a case-level variable $x_i$ define the scaled cluster total $\bar x_g=(G'/n)\sum_{i\in C_g}x_i$. In the pooled test replace $B_j'$ by $H_j$, each sample mean under judge $j$ by the average of $\bar x_g$ over the test clusters of judge $j$, and each sample variance by the sample variance of $\bar x_g$ over those clusters. Suppose $G'\max_{g}|C_g|/n\le M$ for a fixed $M$, where the maximum is over the test clusters, and the condition of Theorem~\ref{thm:pooled} holds with $H_j$ in place of $B_j'$. Then the conclusion of Theorem~\ref{thm:pooled} holds.
\end{proposition}

The proof, in Appendix~\ref{app:pooledproof}, applies the argument for Theorem~\ref{thm:pooled} to clusters. Ignoring the clusters can matter. In a simulation with 20 judges and 3{,}000 clusters of one to ten cases, with correlation 0.6 within clusters in the latent index, a binding restriction rejects at the nominal five percent level in 1.8 percent of draws with the cluster version and in 8.6 percent when the clusters are ignored. Courts with a fixed calendar do not assign at random. Under the arrival condition of Appendix~\ref{app:rosters}, which also justifies the test of all pairs in such courts, the pooled test can be applied with blocks of arrivals in place of clusters. I use this version in Section~\ref{sec:empirical}.

Splitting has a cost in power. Most of it comes from errors in the ranking, not from the smaller test sample. In the 100-judge design of Section~\ref{sec:mc}, consider an infeasible test that pairs judges by their true propensities and uses all cases. It detects a one-point violation in 99 percent of draws, against 95 and 88 percent for the pooled test. Cross-fitting recovers much of this. With five folds, the judges are ranked with four folds and the statistic is computed on the fifth, in turn, and numerators and variances are summed over folds. In simulations this version keeps its size in every valid design I tried and raises power to 98 and 96 percent (Appendix~\ref{app:simulation}). Theorem~\ref{thm:pooled} does not cover it, however, because the pairs used in one fold then depend on the test cases of the others. Combining the fold p-values in a way that is valid under any dependence avoids this problem but gives up most of the gain. Five times the smallest fold p-value detects the one-point violation in 68 and 34 percent of draws, and twice their average in at most 2 percent.

\subsection{Power}\label{subsec:pooledpower}

\begin{proposition}[Power]\label{prop:pooledpower}
Keep the assumptions of Theorem~\ref{thm:pooled} except $H_0^{\rm str}$. Given the pairs, let
\[
\delta_h=\mu_{dj_h}(\mathcal Y)-\mu_{dk_h}(\mathcal Y)-(p_{j_h}-p_{k_h})_+,\qquad
\zeta_h=\Bigl(\frac1{B_{j_h}'}+\frac1{B_{k_h}'}\Bigr)^{1/2},
\]
with means taken over the test sample. The test rejects with probability tending to one if, for some restriction,
\[
\frac{\sum_h\varpi_h\delta_h}{\bigl(\sum_h\varpi_h^2\zeta_h^2\bigr)^{1/2}+\sum_h\varpi_h\min\bigl\{\zeta_h,\ \zeta_h^2/|p_{j_h}-p_{k_h}|\bigr\}}\to\infty
\]
in probability.
\end{proposition}

The first term in the denominator is due to sampling error. With $n$ cases per judge it is of order $(\bar Jn)^{-1/2}$, so it falls as the number of pairs grows. The second term arises because the order of the judges is unknown. It is of order $n^{-1/2}$ for pairs with nearly equal propensities, but only of order $1/n$ for pairs whose propensities are a fixed distance apart. Matching rank $h$ to rank $h+\lceil J/2\rceil$ pairs each judge in the lenient half of the ranking with one in the strict half. Among all such matchings, it makes the smallest estimated gap within a pair as large as possible, so most pairs are kept well apart even if many judges are close to a boundary. Adjacent ranks would do the opposite: their order is the least certain, so the allowance would absorb most of a violation. Theorem~\ref{thm:pooled} holds for any set of disjoint pairs chosen from the training sample, so other rules, including data-driven ones, are also valid. A test of all pairs, by comparison, has to detect a violation in a single pair against an error of order $(\log J/n)^{1/2}$.

The pooled test is less suited to a violation that involves a single judge, because its contribution is multiplied by about $1/\bar J$. For such violations it is better to test all pairs. I therefore recommend carrying out both tests, each at level $\alpha/2$. The joint distribution of the two statistics is unknown, so a weighted combination would need its own calibration. The Bonferroni split costs little. In the 100-judge designs, halving the level lowers the power of the pooled test by three to seven points (Appendix~\ref{app:crossfit}).

\subsection{Projection for the grouped null}\label{subsec:projection}

The pooled test relies on the structural null. To test $H_0^{\rm grp}$ for given cells, or another hypothesis that is defined by estimated cutoffs, one can use projection. Let $\eta_N^0\in\Theta_N$ be a first-stage parameter and let $m_N(\eta)$ be a binary vector of finite length. In the leniency design $\eta=(p_1,\ldots,p_J)$ and $m_N(\eta)$ is the membership pattern. Let $\widehat\pi_N(m)$ be a p-value computed as if $m$ were the true pattern. Let $\widehat C_N$ be a confidence set for $\eta_N^0$ and let $\cM_N=\{m_N(\eta):\eta\in\widehat C_N\}$ be the finite set of attainable patterns. The projected p-value is
\begin{equation}\label{eq:ua}
\widehat\pi_N^{\rm proj}=\min\Bigl\{1,\ \beta_N+\max_{m\in\cM_N}\widehat\pi_N(m)\Bigr\},
\end{equation}
where $\beta_N\in(0,1)$ is the error allowance of the confidence set. Set $\widehat\pi_N^{\rm proj}=1$ if $\cM_N$ is empty. All of these objects are assumed measurable.

\begin{theorem}[Validity of projection]\label{thm:generalpartition}
Let $\cP_N$ be a class of null designs. Suppose that, uniformly over $\cP_N$,
\[
P\{\eta_N^0\in\widehat C_N\}\ge1-\beta_N-o(1),
\]
and that $\limsup_N\sup_{\cP_N}P\{\widehat\pi_N(m_N(\eta_N^0))\le u\}\le u$ for every $u\in(0,1)$. Then, for every $u\in(0,1)$,
\[
\limsup_{N\to\infty}\ \sup_{\cP_N}P\{\widehat\pi_N^{\rm proj}\le u\}\le u .
\]
\end{theorem}

This is the approach of \citet{bergerboos1994} and \citet{silvapulle1996}. I call a judge \emph{unresolved} if the confidence set allows more than one membership for that judge. If no judge is unresolved, projection costs only the allowance $\beta_N$. If there are unresolved judges, it can lose most of its power. The computation is simple. A judge whose confidence interval contains $k$ cell endpoints has at most $2k+1$ memberships, and the maximum in \eqref{eq:ua} runs over the product of these sets. The number of patterns grows exponentially only in the number of unresolved judges; in Miami-Dade it is at most 2{,}925. Appendix~\ref{app:projection} contains power bounds, details of implementation, and bounds on the p-value for cases in which there are too many patterns to enumerate.

Covariates can be treated in the same way. Following \citet{carrkitagawa2021}, CHMW suggest a propensity with a linear index and a transformed outcome $Y_i-X_i'\gamma_{D_i}$, where $\gamma_0$ and $\gamma_1$ are estimated coefficients. Both the propensity cells and the outcome cells are then estimated, and Theorem~\ref{thm:generalpartition} applies with $\eta$ equal to the vector of all coefficients. In Appendix~\ref{app:jointpartition} I show that the attainable patterns correspond to the faces of a hyperplane arrangement, and I give a joint confidence set.

\section{Simulations}\label{sec:mc}

\subsection{Two judges near a boundary}

In the first design, 20{,}000 cases are assigned to two judges with probability one half each. The cells are $[0,1/2]$ and $[1/2,1]$, and the restriction concerns treated cases with a positive outcome. I consider six schedules, which are described in Table~\ref{tab:cellbenchmark} by the two propensities and the two treated-positive shares. The CHMW test uses the published tuning values and 800 bootstrap draws, and the pooled test uses normal critical values and four restrictions. The remaining tests are based on exact binomial confidence intervals with a total error of five percent, so that differences among them come from the treatment of membership. The test of all pairs uses \eqref{eq:cellfree}.

\begin{table}[t]\centering\small
\caption{Rejection frequencies with two judges, nominal level .05}\label{tab:cellbenchmark}
\footnotesize\setlength{\tabcolsep}{2.5pt}
\begin{tabular}{llrrrrrr}\toprule
Schedule & Propensities; shares & Known & Plug-in & CHMW & Projection & All pairs & Pooled\\\midrule
\multicolumn{2}{l}{\emph{Grouped null holds}}\\
Valid, both near $1/2$ & $.499,.501$; $.000,.002$ & .000 & .409 & .373 & .004 & .006 & .000\\
Valid, one near $1/2$ & $.499,.650$; $.25,.25$ & .012 & .000 & .032 & .000 & .007 & .012\\
Tie, design invalid & $.500,.500$; $.40,.10$ & .000 & .501 & .502 & .007 & 1.000$^{\ast}$ & 1.000$^{\ast}$\\
\multicolumn{2}{l}{\emph{Grouped null fails}}\\
Resolved & $.400,.600$; $.35,.15$ & 1.000 & 1.000 & 1.000 & 1.000 & 1.000 & 1.000\\
Nearly resolved & $.476,.650$; $.35,.15$ & 1.000 & 1.000 & 1.000 & .992 & 1.000 & 1.000\\
Boundary & $.499,.501$; $.35,.15$ & 1.000 & .571 & .599 & .009 & 1.000 & 1.000\\\bottomrule
\end{tabular}
\par\smallskip\begin{minipage}{.97\textwidth}\footnotesize Notes: 10{,}000 assignments per schedule, and 20{,}000 in the first row. ``Known'' uses the true cells. ``Plug-in'' replaces the true propensities by their estimates. ``Shares'' are the shares of all cases that are treated with a positive outcome. Monte Carlo standard errors are at most .005. $^{\ast}$The structural null fails in this schedule, so these rejections are correct.\end{minipage}
\end{table}

The first schedule is the valid design discussed in the introduction. The plug-in test rejects it in 41 percent of draws and the CHMW test in 37 percent. If judges are grouped using one half of the cases and tested on the other half, the rejection rate is still 19 percent. The pooled test does not reject in any of the 20{,}000 draws.

In the third schedule the judges have the same propensity but different outcomes. The grouped null holds because both judges belong to both cells, yet the plug-in and CHMW tests reject half of the time. The structural null fails in this schedule, so here the rejections by the two cell-free tests are correct.

In the last schedule the propensities differ by only .002 and the violation is large. The test with known cells always rejects, while projection almost never does. The pooled test and the test of all pairs reject in every draw. The treated-positive shares of the two judges differ by 20 points while their propensities are nearly equal, which violates \eqref{eq:cellfree}. With only two judges these two tests are almost identical.

In Figure~\ref{fig:power}(b) the distance to the boundary, $h/\sqrt N$, varies. The power of projection depends on $h$ and very little on $N$, and it reaches one half near $h=1.8$ and 95 percent near $h=3$. The plug-in test appears to be more powerful for small $h$, but it also rejects in half of the draws at $h=0$, where the grouped null is true.

\subsection{Many small judges}

The second design has 100 judges with an expected caseload of 1{,}000 each, half of them with propensities below one half. The treated-positive share is .16 for judges in the lower half and $.16-\delta$ for those in the upper half, so both nulls fail when $\delta>0$. The grouped tests with known cells and with projection use four restrictions on the two halves. The test of all pairs applies \eqref{eq:cellfree} to each of the 4{,}950 pairs with a Bonferroni correction (Appendix~\ref{app:empiricaldetails}), whereas the pooled test averages over 50 pairs. Table~\ref{tab:many} reports the results.

\begin{table}[t]\centering\small
\caption{Rejection frequencies with 100 judges, nominal level .05}\label{tab:many}
\begin{tabular}{llrrrrrr}\toprule
& & \multicolumn{6}{c}{Size of violation $\delta$}\\\cmidrule(l){3-8}
Propensities & Test & 0 & .005 & .01 & .02 & .03 & .05\\\midrule
Away from boundary & Known cells & .007 & .490 & .983 & 1.000 & 1.000 & 1.000\\
$[.30,.42]\cup[.58,.70]$ & Projection & .004 & .381 & .966 & 1.000 & 1.000 & 1.000\\
& CHMW & .049 & .693 & .995 & 1.000 & 1.000 & 1.000\\
& All pairs & .008 & .020 & .066 & .361 & .862 & 1.000\\
& Pooled & .010 & .379 & .954 & 1.000 & 1.000 & 1.000\\
& Pooled and all pairs & .012 & .302 & .917 & 1.000 & 1.000 & 1.000\\\addlinespace
Near boundary & Known cells & .013 & .471 & .981 & 1.000 & 1.000 & 1.000\\
$[.36,.48]\cup[.52,.64]$ & Projection & .000 & .000 & .000 & .077 & .529 & .958\\
& CHMW & .064 & .731 & .997 & 1.000 & 1.000 & 1.000\\
& All pairs & .006 & .020 & .057 & .348 & .874 & 1.000\\
& Pooled & .011 & .281 & .879 & 1.000 & 1.000 & 1.000\\
& Pooled and all pairs & .008 & .203 & .811 & 1.000 & 1.000 & 1.000\\\bottomrule
\end{tabular}
\par\smallskip\begin{minipage}{.97\textwidth}\footnotesize Notes: 2{,}000 assignments per entry, 10{,}000 for the pooled test, and 10{,}000 for the CHMW test at $\delta=0$. In the last row of each panel the pooled test and the test of all pairs are each run at level $.025$, and the combination rejects if either rejects. Propensities are equally spaced in each interval. Projection uses $\beta=.005$. In the upper panel projection is computed by enumerating all attainable patterns. In the lower panel it uses a subset of attainable patterns, so the entries are upper bounds on its rejection frequency. The average number of unresolved judges is 1.1 in the upper panel and 36.6 in the lower panel. Monte Carlo standard errors are at most .012.\end{minipage}
\end{table}

When no judge is close to the boundary, projection and the pooled test detect a violation of one percentage point in 97 and 95 percent of draws. The corresponding figure for the test of all pairs is 7 percent, since each pair involves two small samples and the critical value has to allow for thousands of comparisons. When judges are concentrated near the boundary, 37 of them are unresolved on average. Projection then never detects this violation, but the pooled test still does in 88 percent of draws.

The CHMW test is the most powerful feasible test in this design, and its size is .05 away from the boundary and .06 near it. This is in line with Theorem~\ref{thm:supportphase}: with 100 small judges spread over an interval, each crossing moves little weight and the crossings nearly average out. The pooled test is less powerful than the CHMW test in Table~\ref{tab:many} but controls size in both designs, including the two-judge design of Table~\ref{tab:cellbenchmark}.

In this design half of the judges share the violation, which is favorable to pooling. Suppose instead that one judge in the lower half has a treated-positive share of .24 and all others have .16. The test of all pairs then rejects in 98 percent of draws, the CHMW test in 15 to 20 percent, and the pooled test in 4 percent. When the level is divided between the pooled test and the test of all pairs, the rejection rate is at least 97 percent. In Table~\ref{tab:many}, dividing the level lowers power against a one-point violation by 4 to 7 percentage points relative to the pooled test.

The rejection rate of the pooled test under the null is about one percent in Table~\ref{tab:many}. This is mainly due to the Bonferroni correction. When the treated-positive share is the same for all judges, only one of the four restrictions binds and its nominal level is 1.25 percent. With 2, 10 and 100 judges the test rejects in 1.2 to 1.4 percent of draws. These results are in Appendix~\ref{app:simulation}, together with other training shares and a design with 30 judges for projection.

Caseloads in real courts are unequal. In a second version of the 100-judge design, the judges' shares of cases are lognormal, so caseloads range from 27 to 5{,}423 and the ten largest judges hear 35 percent of the cases. All tests keep their size, the CHMW test rejecting a valid design in about 5 percent of draws. The pooled test loses some power, because the weights favor the pairs with the most cases. It detects the one-point violation in 82 percent of draws away from the boundary and in 63 percent near it. The test of all pairs detects it in 8 and 6 percent, and the CHMW test in more than 99 percent.

The test of \citet{frandsenlefgrenleslie2023} uses only the average outcome of each judge. I apply its fit component, which they recommend when there are many judges, with a quadratic spline in the estimated propensity. With equal caseloads it rejects the valid design in 3 to 4 percent of draws. Against the one-point violation it rejects in 3 to 6 percent, and against a two-point violation in about 10 percent. With unequal caseloads it rejects the valid design in about 6.5 percent of draws and the violations in 6 to 15 percent. The judge means fall by at most two points over a gap in propensities of at least .04, so their slope test would not reject either (Appendix~\ref{app:simulation}).

\section{Applications to bail decisions}\label{sec:empirical}

The two applications serve different purposes. With the Miami-Dade data I ask whether the groups of judges can be determined at all with the caseloads found in practice. With the Philadelphia data I compare grouped and cell-free tests in a court with few judges and large caseloads. In Miami-Dade cases are assigned by court date, which Proposition~\ref{prop:clusterpooled} covers if dates are assigned at random. The three comparable judges, however, form a single pair, so I report projection and the test of all pairs. Philadelphia uses a fixed calendar, and there I apply the pooled test under the arrival condition of Appendix~\ref{app:rosters}.

\subsection{Miami-Dade}

The replication data of \citet{chynfrandsenleslie2025} contain 91{,}282 bail cases heard by 146 judges on 1{,}831 court dates, after dropping judges with fewer than 200 cases. The treatment is pretrial release and the outcome is a guilty disposition. Because assignment is as good as random only among cases of the same court, weekday and period, I compare judges within strata. I use a coarse stratification with 36 strata, defined by year, weekday and court, and a fine one that also interacts month and has 432 strata.

\begin{table}[t]\centering\small
\caption{Miami-Dade: comparable judges under two stratifications}\label{tab:miamisupportmain}
\begin{tabular}{lrr}\toprule
& Coarse & Fine\\\midrule
Strata &36&432\\
Judge--stratum combinations observed &1{,}847&2{,}394\\
\quad with at least two court dates &357&114\\
\quad with at least five court dates &49&0\\
Sets of three comparable judges &859&0\\\bottomrule
\end{tabular}
\par\smallskip\begin{minipage}{.94\textwidth}\footnotesize Notes: Three judges are comparable if they share at least two strata in which each of them sat on at least two dates.\end{minipage}
\end{table}

Table~\ref{tab:miamisupportmain} shows that few judges sit repeatedly in the same stratum, and under the fine stratification no three judges are comparable. Under the coarse stratification I select the set of three judges with the best support, using only the caseloads. These judges heard 717 cases on 112 court dates in eight strata, and their release rates are .28, .16 and .24. If court dates are treated as independent, the simultaneous 99.5 percent intervals are $[.11,.44]$, $[.05,.28]$ and $[.08,.41]$. With cells of width one fifth or wider, all three judges are unresolved, and 405 groupings are consistent with the intervals.

In this sample the p-value is one whether the groups are estimated or projected. The projected p-value is also one for each of the 859 comparable sets, which together cover 22 percent of the cases. This outcome could have been predicted from the intervals: for every set they admit a common release rate for the three judges, and at a common rate all grouped contrasts are zero. The failure to reject therefore reflects a lack of information about the groups, not evidence in favor of the design. A researcher who reports only the plug-in p-value would not learn this, which is why I suggest also reporting the share of cases heard by unresolved judges.

\subsection{Philadelphia}

The Philadelphia data of \citet{stevenson2018} contain 331{,}971 cases heard by eight magistrates, as distributed by \citet{sloczynskirep2026} and analyzed in \citet{sloczynski2026}. The treatment is pretrial detention and the outcome is a conviction. To account for the rotation of magistrates, I average frequencies within days of the week with equal weights. Standard errors come from weekly scores with Bartlett weights at lags of zero, four and eight weeks. I consider all cases and four crime categories, with grid orders three, four and five.

In the 45 grouped specifications, the plug-in test never rejects at the five percent level, and the projected p-value is always one. At grid order five, the unresolved magistrates account for 49 to 83 percent of the cases, depending on the sample and the lag. Cell-free tests based on the same weekly scores point the other way. With four lags the p-values are $8\times10^{-7}$ for all cases, $.0013$ for drug sales and $3\times10^{-5}$ for drug possession, and they equal one in the other two categories. In the full sample the evidence comes mainly from one pair of magistrates, with detention rates of 40.2 and 41.3 percent. Between them, the shares of defendants who are detained and convicted differ by 4.5 points, and the shares who are detained and not convicted differ by 3.4 points in the opposite direction. Because most cells that contain one of these magistrates also contain the other, the grouped contrasts average the difference away.

With eight magistrates and large caseloads, the cell-free test detects differences that the grouped tests average away. It is also the safer choice, since by Proposition~\ref{prop:pluginsize} a grouped test with estimated cells need not control size in such a court. The results of CHMW differ from the grouped results above. They control for year, month and day-of-week effects, and their grouped test rejects for robbery and for both drug categories, but not for all cases together or for aggravated assault.

These differences reflect changes over time rather than a failure of the design. Every test of the design, grouped or cell-free, compares judges who are assumed to hear comparable cases, so a rejection is a rejection of exclusion and monotonicity together with this comparability. Magistrates 1 and 5 share a shift, and magistrate 5 took it over in March 2009. Their comparison is therefore between periods as well as between magistrates. Court-date fixed effects cannot separate the two, because each date has one magistrate per shift. I use three checks, reported in Appendix~\ref{app:empiricaldetails}.

The first check compares the two magistrates only in the weeks around the switch. With windows of 4, 8, 13 and 26 weeks on each side, the pair p-values are 1, .86, .062 and 1, against $2.9\times10^{-8}$ over the full periods. The second check subtracts the change between the same two periods among the four magistrates who sat in both. These magistrates show nearly the same change as the pair, 3.0 and $-4.2$ points in the two cells against 3.4 and $-4.5$. The difference in differences is 0.4 and $-0.3$ points, with standard errors of about 0.6, and its p-value is .65. For drug sales this p-value is .62, and for drug possession it is one. The second check assumes that time effects are common to all shifts.

The third check needs no such assumption. The roster changed twice, in February 2008 and in March 2009, and six magistrates sat in each of the three periods. I apply the test of all pairs within each period, with a Bonferroni correction over the 45 pairs that sat together. No pair rejects in any of the three samples or at any lag, and the smallest unadjusted pair p-value is .041. The pooled test, with judges ranked in the first fifth of each period's weeks, does not reject either: its largest statistic is 0.56, and every p-value is one. In 7 of the 27 pairs the order in the test weeks reverses the order in the training weeks, which is exactly the situation the allowance in \eqref{eq:slack} is designed for. The check is informative. Within the periods, the contrasts that involve magistrate 1 or 5 have standard errors between 0.4 and 1.0 points, against gaps of 3.4 and 4.5 points over the full periods.

The Philadelphia rejections therefore come from comparing magistrates who never sat at the same time. Projection accounts for uncertainty about the groups, but not for this lack of overlap. A test of all pairs should compare judges who heard cases in the same periods, either by stratifying by period, as here, or by using outcomes from which time effects have been removed (Appendix~\ref{app:jointpartition}).

The complete results, including specifications without averaging over days of the week, are in Appendix~\ref{app:empiricaldetails}.

\section{Conclusion}\label{sec:conclusion}

Grouping judges by estimated leniency is a natural way to test the design, but it can reject a valid design simply because some judges land in the wrong group. For judges close to a boundary, more data do not fix this. Every valid test pays for the uncertainty with power, and in the worst case none does better than rejecting at random.

The pooled test rests on a simple fact: in a valid design, judges with similar detention rates must have similar outcome distributions. It stays valid when the judges are ranked in the wrong order. For applied work the results suggest four steps. First, check that the judges being compared heard comparable cases in the same periods, since every test assumes this. The Philadelphia data show that a strong rejection can arise from comparing judges who sat at different times. Second, report the share of cases heard by judges whose confidence intervals contain a cell endpoint. Third, test the design with the pooled test and the test of all pairs, each at half the level. The first is sensitive to small violations shared by many judges, the second to large violations by a few. Fourth, add a grouped test such as CHMW only if the share in the second step is small. The CHMW test performs well when many judges are spread around each endpoint, but it can mislead when a few large judges are close to one. The ratio $J^3/N$ of Section~\ref{sec:generated} offers a rough guide: it is 10 in the 100-judge simulations, where the CHMW correction works, and .0015 in Philadelphia.

The pooled test is valid when cases or whole clusters of cases are assigned at random, and, under an arrival condition, in courts with fixed calendars. A proof for the cross-fitted version remains open. Estimated cutoffs also arise when firms are sorted by productivity, teachers by value added, or patients by predicted risk. Projection applies directly in these settings, whereas a pooled test would require a restriction similar to \eqref{eq:slack}, under which units with similar first-stage parameters have similar outcomes.

\bigskip
\noindent\textbf{Data availability.} The Miami-Dade data are in the replication archive of \citet{chynfrandsenleslie2025} (\url{https://doi.org/10.3886/E209883V1}). The Philadelphia data are in \citet{sloczynskirep2026}.

\clearpage
\appendix

\numberwithin{equation}{section}
\numberwithin{table}{section}
\numberwithin{figure}{section}
\let\theorem\relax\let\endtheorem\relax\let\proposition\relax\let\endproposition\relax
\let\corollary\relax\let\endcorollary\relax\let\lemma\relax\let\endlemma\relax
\let\assumption\relax\let\endassumption\relax
\newcounter{apx}[section]\renewcommand{\theapx}{\thesection.\arabic{apx}}
\newtheorem{theorem}[apx]{Theorem}
\newtheorem{proposition}[apx]{Proposition}
\newtheorem{corollary}[apx]{Corollary}
\newtheorem{assumption}[apx]{Assumption}
\section{Proofs of the main results}\label{app:proofs}

Throughout, $\1\{\cdot\}$ is an indicator, $\Phi$ and $\phi$ are the standard normal distribution and density functions, and $z_u=\Phi^{-1}(u)$. Probabilities are conditional on the schedule $\cF_N$ unless stated otherwise. For real $x$, $x_+=\max\{x,0\}$.

\subsection{Proposition \ref{prop:primitivenull}}\label{app:null}

\begin{proof}
Fix an outcome set $\mathcal Y$. Under exclusion,
\[
\mu_{1j}(\mathcal Y)=N^{-1}\sum_iD_i(j)\1\{Y_i(1)\in\mathcal Y\},\quad
\mu_{0j}(\mathcal Y)=-N^{-1}\sum_i\{1-D_i(j)\}\1\{Y_i(0)\in\mathcal Y\}.
\]
If $p_j\ge p_k$, monotonicity gives $D_i(j)\ge D_i(k)$ for every $i$, so $\mu_{dj}(\mathcal Y)\ge\mu_{dk}(\mathcal Y)$. Judges with equal propensities have equal means. Hence $\mu_{dj}(\mathcal Y)=f_d(p_j)$ for a nondecreasing function $f_d$ on the support of the propensities.

Let the random variable $P$ take the value $p_j$ with probability $\pi_j$. If $w(I)>0$, then $m_d(\mathcal Y,I)/w(I)=E\{f_d(P)\mid P\in I\}$. Let $I_2=[a_2,b_2]$ and $I_1=[a_1,b_1]$ with $a_2\le a_1$ and $b_2\le b_1$, and suppose both have positive exposure. I show that the law of $P$ given $P\in I_1$ first-order stochastically dominates its law given $P\in I_2$. If $a_1>b_2$ this is immediate. Suppose $a_1\le b_2$. For $t<a_1$ the first conditional distribution function is zero, and for $t\ge b_2$ the second is one. For $t\in[a_1,b_2)$ let $\ell,k,u_2,u_1$ be the probabilities that $P$ lies in $[a_2,a_1)$, $[a_1,t]$, $(t,b_2]$ and $(t,b_1]$. The two conditional distribution functions at $t$ are $(\ell+k)/(\ell+k+u_2)$ and $k/(k+u_1)$, and
\[
(\ell+k)(k+u_1)-k(\ell+k+u_2)=\ell u_1+k(u_1-u_2)\ge0,
\]
because $u_1\ge u_2$. This proves dominance. Since $f_d$ is nondecreasing, $m_d(\mathcal Y,I_2)/w(I_2)\le m_d(\mathcal Y,I_1)/w(I_1)$. Multiplying by $w(I_1)w(I_2)$ gives \eqref{eq:sharp}. If either exposure is zero, $\nu_d=0$.

With strata, the argument applies within each stratum. If the function $f_d$ is common to all strata, it applies to the pooled distribution that gives judge $j$ in stratum $s$ the mass $\pi_{sj}N_s/N$, where $N_s$ is the size of stratum $s$ and $\pi_{sj}$ the assignment probability.
\end{proof}

\subsection{The cell-free restrictions}\label{app:cellfree}

\paragraph{Necessity.} Suppose $H_0^{\rm str}$ holds and $p_j\ge p_k$. Only cases with $D_i(j)=1$ and $D_i(k)=0$ contribute to $\Delta_d$, and each contributes zero or $1/N$. Hence $0\le\Delta_d\le\Delta p$. If $p_j\le p_k$ the inequalities reverse. Both cases are equivalent to \eqref{eq:cellfree}, since $x(y-x)\ge0$ if and only if $\min(0,y)\le x\le\max(0,y)$.

\paragraph{Sufficiency.} Suppose \eqref{eq:cellfree} holds for all pairs of judges and all measurable outcome sets, and order the judges so that $p_1\le\cdots\le p_J$. Let $\mu_{1j}$ and $-\mu_{0j}$ be the subprobability measures of treated and untreated outcomes under judge $j$. Then $\mu_{1,j+1}-\mu_{1j}$ and $\mu_{0,j+1}-\mu_{0j}$ are nonnegative measures, each with total mass $p_{j+1}-p_j$. For every positive increment, assign that mass to defendants who are treated by judges $j+1,\ldots,J$ and by no one else. Draw their $Y(1)$ from the first normalized increment and their $Y(0)$ from the second, with any dependence between the two. Assign mass $p_1$ to defendants who are always treated, with $Y(1)$ distributed as $\mu_{11}/p_1$, and mass $1-p_J$ to defendants who are never treated, with $Y(0)$ distributed as $-\mu_{0J}/(1-p_J)$. Omit groups of zero mass. Adding the groups reproduces the measures of every judge, and every type satisfies exclusion and monotonicity. When the measures have integer counts, the same construction gives a schedule of $N$ cases, since the outcomes in each increment can be paired one by one. A finite list of outcome sets gives necessary conditions only.

\paragraph{Averaging across strata.} Suppose the judges have the same ordering in every stratum. Averaging the measures with nonnegative stratum weights that do not depend on the judge preserves the inequalities. A common ordering is needed. Take two strata with equal weight and two judges. In the first stratum judge 1 treats everyone, judge 2 treats no one, and $Y(0)=Y(1)=0$. In the second the decisions are reversed, $Y(0)=0$ and $Y(1)=1$. Exclusion and monotonicity hold within each stratum. After averaging, both propensities equal one half, but judge 1 has treated cases with outcome zero only and judge 2 has treated cases with outcome one only. The averaged data violate \eqref{eq:cellfree}. The Philadelphia tests average over days of the week and therefore test the structural null together with a common ordering.

\subsection{Proposition \ref{prop:minimax}}\label{app:minimaxgrid}

\begin{proof}
Let $p_\pm=b\pm h/\sqrt n$. The larger of the two error probabilities is at least their average. The average is minimized by the likelihood-ratio rule. The binomial family has a monotone likelihood ratio in $K_n$, so this rule takes the form $\1\{K_n\ge k_n\}$. The likelihood ratio equals one at
\[
k=\frac{n\log\{(1-p_-)/(1-p_+)\}}{\log\{p_+(1-p_-)/[p_-(1-p_+)]\}}=nb+O(1),
\]
so $k_n=nb+O(1)$. By the central limit theorem,
\[
\frac{k_n-np_+}{\sqrt{np_+(1-p_+)}}\to-\frac{h}{\sqrt{b(1-b)}},\qquad
\frac{k_n-np_-}{\sqrt{np_-(1-p_-)}}\to\frac{h}{\sqrt{b(1-b)}},
\]
and both error probabilities of the rule tend to $\Phi(-h/\sqrt{b(1-b)})$. This proves the lower bound. The plug-in threshold $nb$ differs from $k_n$ by $O(1)$, so the plug-in rule has the same limits.

For the last claim, the neighborhood contains $b\pm h/\sqrt n$ for every $h\in(0,\bar h]$. The worst-case error therefore has lower limit at least $\Phi(-h/\sqrt{b(1-b)})$ for every such $h$. Let $h\downarrow0$.
\end{proof}

\subsection{Theorem \ref{thm:power}, Corollary \ref{cor:sharp} and Proposition \ref{prop:pluginsize}}\label{app:powerproof}

\begin{proof}[Proof of Theorem \ref{thm:power}]
\emph{Step 1: the alternative.} Put $r_N=c/\sqrt N$ and $t_N=(1-3r_N)/2$, and take $N$ large enough that all probabilities below are positive. Each case is one of five types. Untreated outcomes are zero for all types.
\begin{center}\small
\begin{tabular}{lcccc}\toprule
Type & $D(L)$ & $D(H)$ & $Y(1)$ & Probability\\\midrule
Always treated, positive & 1 & 1 & 1 & $\rho t_N$\\
Always treated, zero & 1 & 1 & 0 & $(1-\rho)t_N$\\
Treated by $L$ only & 1 & 0 & 1 & $r_N$\\
Treated by $H$ only & 0 & 1 & 0 & $2r_N$\\
Never treated & 0 & 0 & -- & $1-t_N-3r_N$\\\bottomrule
\end{tabular}
\end{center}
Draw the type of each case independently. Every resulting schedule satisfies exclusion. Monotonicity fails when both the third and the fourth type are present. This gives a distribution $\mathbb M_N$ over schedules, which is used only in the proof.

A case assigned to a judge falls into one of three observable categories: treated with a positive outcome, treated with a zero outcome, or untreated. Let $u_{L}$ and $u_{H}$ be the category probabilities given assignment to $L$ and to $H$:
\[
u_L=(\rho t_N+r_N,\ (1-\rho)t_N,\ 1-t_N-r_N),\qquad
u_H=(\rho t_N,\ (1-\rho)t_N+2r_N,\ 1-t_N-2r_N).
\]
Both converge to $\bar u=(\rho/2,(1-\rho)/2,1/2)$, whose elements are positive, and
\[
\sqrt N(u_H-u_L)=\mathbf d:=c\,(-1,2,-1).
\]

\emph{Step 2: a structurally valid comparison.} Let $\mathbf d^0=(d^0_1,d^0_2,d^0_3)$ satisfy $\sum_kd^0_k=0$ with $d_1^0$ and $d_2^0$ both nonnegative or both nonpositive. Put $e=\mathbf d-\mathbf d^0$ and
\[
v_L=u_L+q\,e/\sqrt N,\qquad v_H=u_H-(1-q)\,e/\sqrt N .
\]
For large $N$ these are probability vectors, and $\sqrt N(v_H-v_L)=\mathbf d^0$. They are the category probabilities of a distribution over schedules that satisfy $H_0^{\rm str}$. To see this, suppose $d_1^0,d_2^0\ge0$. Let the types be always treated with positive outcome (probability $v_{L1}$), always treated with zero outcome ($v_{L2}$), treated by $H$ only with positive or with zero outcome ($v_{H1}-v_{L1}$ and $v_{H2}-v_{L2}$), and never treated ($1-v_{H1}-v_{H2}$). Independent draws of these types give schedules in which exclusion holds and $D_i(H)\ge D_i(L)$ for all $i$. If $d_1^0,d_2^0\le0$, exchange the roles of $L$ and $H$.

Let $P_{0,N}$ and $P_{1,N}$ be the distributions of the data when types are drawn from the null and the alternative mixtures and cases are then assigned. Under either distribution, cases are independent and identically distributed. The log likelihood ratio of one case is $O(N^{-1/2})$ uniformly, because the limiting category probabilities are positive. For a category whose probability moves by $x_N=O(N^{-1/2})$ from $v$, the Taylor expansion of $(v+x_N)\log(1+x_N/v)$ is $x_N+x_N^2/(2v)+O(|x_N|^3)$. Summing over categories and judges, the mean of the total log likelihood ratio tends to $\mathcal J/2$ under $P_{1,N}$ and to $-\mathcal J/2$ under $P_{0,N}$, and its variance tends to $\mathcal J$ under both, where
\[
\mathcal J=\{(1-q)q^2+q(1-q)^2\}\sum_{k=1}^3\frac{e_k^2}{\bar u_k}=q(1-q)\sum_{k=1}^3\frac{e_k^2}{\bar u_k}.
\]
By the Lindeberg theorem the log likelihood ratio is asymptotically $N(\mp\mathcal J/2,\mathcal J)$ under $P_{0,N}$ and $P_{1,N}$.

\emph{Step 3: the closest null.} Choose $\mathbf d^0$ to minimize $\mathcal J$.

\emph{Case 1: $d_1^0,d_2^0\le0$.} Then $e_2=2c-d_2^0\ge2c$. Since $e_1+e_3=-e_2$, the Cauchy--Schwarz inequality gives
\[
\sum_k\frac{e_k^2}{\bar u_k}\ge\frac{e_2^2}{\bar u_2}+\frac{e_2^2}{1-\bar u_2}=\frac{e_2^2}{\bar u_2(1-\bar u_2)}\ge\frac{16c^2}{1-\rho^2}.
\]
Equality holds at $e_2=2c$ and $e_k=-2c\,\bar u_k/(1-\bar u_2)$ for $k=1,3$. This choice gives $d_2^0=0$ and $d_1^0=-c+2c\rho/(1+\rho)=-c(1-\rho)/(1+\rho)\le0$, so it is admissible.

\emph{Case 2: $d_1^0,d_2^0\ge0$.} Then $e_1=-c-d_1^0\le-c$, and in the same way $\sum_ke_k^2/\bar u_k\ge c^2/\{\bar u_1(1-\bar u_1)\}=4c^2/\{\rho(2-\rho)\}$. Equality holds at $e_1=-c$ and $e_k=c\,\bar u_k/(1-\bar u_1)$ for $k=2,3$. This gives $d_1^0=0$ and $d_2^0=2c-c(1-\rho)/(2-\rho)>0$.

The smaller of the two values gives $\mathcal J=\mathcal I$ as defined in the text.

\emph{Step 4: power averaged over schedules.} By assumption, $E_{P_{0,N}}\varphi_N\le\alpha+o(1)$, because this expectation averages rejection probabilities over schedules in $H_0^{\rm str}$. By the Neyman--Pearson lemma and Step 2, the power of any such test against $P_{1,N}$ is at most that of the likelihood-ratio test. The limit distribution of the log likelihood ratio is continuous with a strictly increasing distribution function, so the critical value of a test of size $\alpha+o(1)$ converges to $-\mathcal I/2+\sqrt{\mathcal I}\,z_{1-\alpha}$. Therefore
\begin{equation}\label{eq:npbound}
E_{P_{1,N}}\varphi_N\le\Phi(\sqrt{\mathcal I}-z_{1-\alpha})+o(1).
\end{equation}

\emph{Step 5: restriction to schedules that straddle the boundary.} Under $\mathbb M_N$ let $M_+$, $M_R$ and $M_S$ be the numbers of cases that are always treated with a positive outcome, treated by $L$ only, and treated by $H$ only. Then $p_H-p_L=(M_S-M_R)/N$. By Chebyshev's inequality $M_R/\sqrt N\to c$ and $M_S/\sqrt N\to2c$ in probability, so $\sqrt N(p_H-p_L)\to c$ in probability. Also $Np_L$ is binomial with success probability $(1-r_N)/2$, so $\sqrt N(p_L-1/2)\toD N(-c/2,1/4)$. Hence
\[
\mathbb M_N\{p_L<1/2<p_H\}\to P\{-c<N(-c/2,1/4)<0\}=2\Phi(c)-1 .
\]
Let $\mathcal G_N$ be the set of schedules with $p_L<1/2<p_H$, $|M_R/\sqrt N-c|\le N^{-1/8}$, $|M_S/\sqrt N-2c|\le N^{-1/8}$ and $|M_+/N-\rho/2|\le N^{-1/8}$. The last three conditions hold with probability tending to one by Chebyshev's inequality, since the variances of $M_R/\sqrt N$ and $M_S/\sqrt N$ are $O(N^{-1/2})$ and that of $M_+/N$ is $O(N^{-1})$. So $\mathbb M_N(\mathcal G_N)\to2\Phi(c)-1>0$.

Rejection probabilities are nonnegative. By \eqref{eq:npbound}, the average of $E[\varphi_N\mid\cF_N]$ over $\mathcal G_N$ is therefore at most $\{\Phi(\sqrt{\mathcal I}-z_{1-\alpha})+o(1)\}/\mathbb M_N(\mathcal G_N)$. Choose for each $N$ a schedule in the finite set $\mathcal G_N$ whose rejection probability does not exceed this average. Together with the trivial bound one, this proves part (ii).

On $\mathcal G_N$ the lower cell contains only $L$ and the upper cell only $H$. With $s_L=(M_++M_R)/N$ and $s_H=M_+/N$ denoting the treated-positive shares of the two judges,
\[
\nu_{N,r}=(1-q)s_L\,q-q\,s_H(1-q)=q(1-q)M_R/N,
\]
so $\sqrt N\nu_{N,r}\to q(1-q)c$. For the variance, linearize the sample contrast $\widehat m_2\widehat w_1-\widehat m_1\widehat w_2$ at the design means, where the subscripts 2 and 1 refer to the lower and upper cell. Let $x_{iL}$ and $x_{iH}$ indicate whether case $i$ is treated with a positive outcome under each judge. The contribution of case $i$ is $q\,x_{iL}-q\,s_H$ if it is assigned to $L$ and $(1-q)s_L-(1-q)x_{iH}$ if it is assigned to $H$. The difference between the two is $q\,x_{iL}+(1-q)x_{iH}-\{(1-q)s_L+q\,s_H\}$. All but $M_R=O(\sqrt N)$ cases have $x_{iL}=x_{iH}$, and the mean of this common value tends to $\rho/2$. The variance of the normalized sum is $q(1-q)$ times the average squared difference, which tends to $q(1-q)(\rho/2)(1-\rho/2)$. This proves part (i).

\emph{Step 6: a test that knows the cells.} Let $\mathcal L$ and $\mathcal H$ be the judges in the lower and upper cell. If the true cells do not isolate two distinct judges, do not reject. Otherwise let $M_{\mathcal L}$ and $M_{\mathcal H}$ be the numbers of cases that are treated with a positive outcome under each, let $\pi_{\mathcal L}$ and $\pi_{\mathcal H}$ be the assignment probabilities, and let $C_{\mathcal L}$ and $C_{\mathcal H}$ be the observed counts. Then $C_{\mathcal L}\sim\operatorname{Bin}(M_{\mathcal L},\pi_{\mathcal L})$ and $C_{\mathcal H}\sim\operatorname{Bin}(M_{\mathcal H},\pi_{\mathcal H})$. The two counts need not be independent. Define the tail probabilities
\[
Q_{\mathcal L}(k)=P\{\operatorname{Bin}(k,\pi_{\mathcal L})\ge C_{\mathcal L}\},\qquad
Q_{\mathcal H}(k)=P\{\operatorname{Bin}(k,\pi_{\mathcal H})\le C_{\mathcal H}\},
\]
evaluated at the observed counts. Reject if $Q_{\mathcal L}(k)\le\alpha/2$ and $Q_{\mathcal H}(k+1)\le\alpha/2$ for some integer $k\in\{0,\ldots,N-1\}$.

\emph{Level.} Restriction $r$ implies $M_{\mathcal L}\le M_{\mathcal H}$. Suppose the test rejects at $k$. The function $Q_{\mathcal L}$ is nondecreasing and $Q_{\mathcal H}$ is nonincreasing. If $k\ge M_{\mathcal L}$, then $Q_{\mathcal L}(M_{\mathcal L})\le Q_{\mathcal L}(k)\le\alpha/2$. If $k<M_{\mathcal L}$, then $k+1\le M_{\mathcal L}\le M_{\mathcal H}$ and $Q_{\mathcal H}(M_{\mathcal H})\le Q_{\mathcal H}(k+1)\le\alpha/2$. Each of the events $\{Q_{\mathcal L}(M_{\mathcal L})\le\alpha/2\}$ and $\{Q_{\mathcal H}(M_{\mathcal H})\le\alpha/2\}$ has probability at most $\alpha/2$. The level is at most $\alpha$ for every $N$ and every schedule in the grouped null.

\emph{Power.} On the selected schedules $\mathcal L=L$, $\mathcal H=H$, $M_{\mathcal H}=M_+$ and $M_{\mathcal L}=M_++M_R$. Take $k=M_++\lfloor(1-q)M_R\rfloor$ and let $v=q(1-q)\rho/2$. Among the $M_+$ common cases, those assigned to $L$ and those assigned to $H$ add up to $M_+$, so their centered counts are exact opposites. The $M_R$ additional cases contribute $o_p(\sqrt N)$ to the centered count of $L$. Hence
\[
N^{-1/2}\bigl(C_{\mathcal L}-(1-q)M_{\mathcal L},\ C_{\mathcal H}-qM_{\mathcal H}\bigr)\toD(V,-V),\qquad V\sim N(0,v).
\]
Moreover $N^{-1/2}(1-q)(M_{\mathcal L}-k)$ and $N^{-1/2}q(k+1-M_{\mathcal H})$ both tend to $q(1-q)c$. The variances of the two reference binomials, divided by $N$, tend to $v$. Their standardized distribution functions converge uniformly to $\Phi$. Therefore $Q_{\mathcal L}(k)$ and $Q_{\mathcal H}(k+1)$ converge jointly in distribution to the same variable, $1-\Phi(\{V+q(1-q)c\}/\sqrt v)$. The probability that both are at most $\alpha/2$ converges to
\[
P\bigl\{V\ge z_{1-\alpha/2}\sqrt v-q(1-q)c\bigr\}=\Phi\!\left(\frac{q(1-q)c}{\sqrt v}-z_{1-\alpha/2}\right)=\underline\omega .
\]
The test rejects at least on this event. The convergence is uniform over $\mathcal G_N$, because the relevant counts are controlled uniformly there. This proves part (iii).
\end{proof}

\begin{proof}[Proof of Corollary \ref{cor:sharp}]
For $n\ge2$ set $c=n$ and $q=\rho=n^{-4}$. Then $\mathcal I\le16q(1-q)c^2/(1-\rho^2)\le16n^{-2}/(1-n^{-8})\to0$ and $2\Phi(n)-1\to1$, so $\overline\omega\to\Phi(-z_{1-\alpha})=\alpha$. Also $c\sqrt{2q(1-q)/\rho}=n\sqrt{2(1-n^{-4})}\to\infty$, so $\underline\omega\to1$. Given $\varepsilon$, choose $n$ large enough. Theorem~\ref{thm:power} then gives, for every uniformly valid sequence of tests, schedules along which the loss has lower limit at least $1-\alpha-2\varepsilon$. Since $\varepsilon$ is arbitrary, the supremum of the loss over designs is at least $1-\alpha$. The power of the oracle is at most one and the test that rejects with probability $\alpha$ has power $\alpha$, so its loss never exceeds $1-\alpha$.
\end{proof}

\paragraph{The CHMW test.} I state the version that applies to judge identities and a binary outcome, following their Algorithm 3.1. Let $n=N$. For $q_p=2,\ldots,Q$ and integers $0\le k_2<k_1<q_p$ let $\ell=(k_2/q_p,k_1/q_p,1/q_p)$ index the cells $I_2=[k_2/q_p,(k_2+1)/q_p]$ and $I_1=[k_1/q_p,(k_1+1)/q_p]$. Let $\widehat\nu_d(\ell)$ be the sample contrast for the event $Y=1$ with cells evaluated at $\widehat p_j$. Pairs with $k_1=k_2$ have a contrast of zero and are omitted. In bootstrap draw $b=1,\ldots,B$, cases receive independent weights with mean one and variance one. The weighted propensities $\widehat p_j^{\,b}$ and the weighted contrast $\widehat\nu_d^{\,b}(\ell)$ are computed from these. Let $\widehat\sigma_d^2(\ell)$ be $n$ times the variance of $\widehat\nu_d^{\,b}(\ell)$ over $b$, and $\widehat\sigma_{d,\epsilon_0}^2(\ell)=\max\{\widehat\sigma_d^2(\ell),\epsilon_0\}$. With positive weights $\Omega(\ell)$ the statistic and its bootstrap draws are
\begin{align*}
\widehat{\mathcal T}&=\sum_{d,\ell}\Bigl[\frac{\sqrt n\,\widehat\nu_d(\ell)}{\widehat\sigma_{d,\epsilon_0}(\ell)}\Bigr]_+^2\Omega(\ell),\\
\widehat{\mathcal T}^{\,b}&=\sum_{d,\ell}\Bigl[\frac{\sqrt n\{\widehat\nu_d^{\,b}(\ell)-\widehat\nu_d(\ell)\}}{\widehat\sigma_{d,\epsilon_0}(\ell)}+\widehat\psi_d(\ell)\Bigr]_+^2\Omega(\ell),
\end{align*}
where $\widehat\psi_d(\ell)\le0$ is the moment-selection term. The critical value is the empirical $1-\alpha+\varsigma$ quantile of $\widehat{\mathcal T}^{\,1},\ldots,\widehat{\mathcal T}^{\,B}$ plus $\varsigma$. The test rejects if $\widehat{\mathcal T}$ is at least as large as the critical value. CHMW set $Q=5$, $\epsilon_0=\varsigma=10^{-6}$ and $\Omega(\ell)=q_p^{-2}\{q_p(q_p-1)/2\}^{-1}$. I use these values and any fixed $B\ge1$. The argument holds for other constants if the lower bounds on $q$ and $cq^2$ are adjusted.

\begin{proof}[Proof of Proposition \ref{prop:pluginsize}]
\emph{The design.} Let the integers $M_N$ satisfy $M_N/\sqrt N\to c$, with $N-M_N$ even. There are $(N-M_N)/2$ cases that both $L$ and $H$ would treat, with $Y(0)=Y(1)=0$. There are $M_N$ marginal cases that $H$ would treat and $L$ would not, with $Y(0)=0$ and $Y(1)=1$. The remaining $(N-M_N)/2$ cases are treated by nobody and have zero outcomes. If $q<1/2$, judge $S$ treats $\lfloor.3N\rfloor$ of the cases that $L$ treats and no others. The sets of cases treated by $S$, $L$ and $H$ are nested, so exclusion and monotonicity hold. The propensities are $p_L=1/2-M_N/(2N)$, $p_H=1/2+M_N/(2N)$ and $p_S=\lfloor.3N\rfloor/N$. Judges $L$ and $S$ have no treated case with $Y=1$. No judge has an untreated case with $Y=1$.

\emph{The estimated order.} Let $\mathcal I_{ij}=\1\{Z_i=j\}$, $\mathcal S_L=\sum_i\mathcal I_{iL}\{2D_i(L)-1\}$ and $\mathcal S_H=\sum_i\mathcal I_{iH}\{2D_i(H)-1\}$. Suppose $B_L$ and $B_H$ are positive. Then $\widehat p_L>1/2$ exactly when $\mathcal S_L>0$, and $\widehat p_H<1/2$ exactly when $\mathcal S_H<0$. Since $\sum_i\{2D_i(L)-1\}=-M_N$ and $\sum_i\{2D_i(H)-1\}=M_N$, the means are $-qM_N$ and $qM_N$. Both variances equal $q(1-q)N$. For one case, $\mathcal I_{iL}$ and $\mathcal I_{iH}$ have covariance $-q^2$, and $\{2D_i(L)-1\}\{2D_i(H)-1\}=1$ except for the marginal cases. The covariance of $\mathcal S_L$ and $\mathcal S_H$ is therefore $-q^2N+O(\sqrt N)$. The summands are bounded and independent across cases, so
\[
\{q(1-q)N\}^{-1/2}(\mathcal S_L,-\mathcal S_H)\toD(V_1-c_q,\ V_2-c_q),\qquad c_q=c\sqrt{q/(1-q)} .
\]
Let $\mathcal A_N$ be the event that $\widehat p_L>1/2$ and $\widehat p_H<1/2$. Then $P(\mathcal A_N)\to P\{\min(V_1,V_2)>c_q\}$. For $q=1/2$ the correlation is one, $V_1=V_2$, and the limit is $\Phi(-c)$. The events $\widehat p_L=1/2$ and $\widehat p_H=1/2$ have vanishing probability.

\emph{Independent sampling.} Suppose cases are drawn independently from a population with the same proportions of types. Given the caseloads, $\widehat p_L$ and $\widehat p_H$ are independent binomial frequencies, and $B_L/N$ and $B_H/N$ converge to $q$ in probability. So $P(\widehat p_L>1/2)$ and $P(\widehat p_H<1/2)$ both tend to $\Phi(-c\sqrt q)$, and $P(\mathcal A_N)\to\Phi(-c\sqrt q)^2$. The rest of the proof covers both cases.

\emph{Contrasts that can differ from zero.} In the sample and in every bootstrap draw, the estimates for $L$ and $H$ converge to $1/2$ and the estimate for $S$ converges to $.3$, in probability. For $d=0$ all contrasts are zero, because no untreated case has $Y=1$. Let $C_H$ be the number of marginal cases assigned to $H$. Then $C_H/M_N\to q$ in probability. All treated cases with $Y=1$ are among these $C_H$ cases. For $q_p\in\{2,4\}$ the point $1/2$ is an endpoint, and the cell $[1/2-1/q_p,1/2]$ contains $.3$ in its interior. The only pair of cells with a nonzero contrast is $I_2=[1/2-1/q_p,1/2]$ and $I_1=[1/2,1/2+1/q_p]$, up to events of vanishing probability. Its contrast $\widehat\nu$ takes one of the following values, where $B_S=0$ if $q=1/2$.
\begin{center}\small
\begin{tabular}{lll}\toprule
Position of $(\widehat p_L,\widehat p_H)$ & Judges in $(I_2,I_1)$ & $N^2\,\widehat\nu$\\\midrule
$\widehat p_H<1/2<\widehat p_L$ (event $\mathcal A_N$) & $\{S,H\},\ \{L\}$ & $C_HB_L$\\
$\widehat p_L<1/2<\widehat p_H$ & $\{S,L\},\ \{H\}$ & $-C_H(B_S+B_L)$\\
Both below $1/2$ & $\{S,L,H\},\ \emptyset$ & $0$\\
Both above $1/2$ & $\{S\},\ \{L,H\}$ & $-C_HB_S$\\\bottomrule
\end{tabular}
\end{center}
For $q_p\in\{3,5\}$ the point $1/2$ is interior to a cell and $S$ lies in the cell below it. The only nonzero contrast is then $-C_HB_S/N^2$, whatever the order of $L$ and $H$. Put $a_N=C_HB_L/N^2$, so that $\sqrt N a_N\to cq^2$ in probability.

\emph{Rejection on $\mathcal A_N$.} In a bootstrap draw the same table applies with weighted counts. The numbers of cases behind $C_H$, $B_L$ and $B_S$ diverge and the weights have mean one and variance one. Each weighted count divided by the count therefore tends to one in probability. For $q_p\in\{2,4\}$ the bootstrap contrast is at most $a_N\{1+o_p(1)\}$. On $\mathcal A_N$ the sample contrast is $a_N$, so $\widehat\nu^{\,b}-\widehat\nu\le o_p(N^{-1/2})$. For $q_p\in\{3,5\}$ the difference $\widehat\nu^{\,b}-\widehat\nu$ is $o_p(N^{-1/2})$. Since $\widehat\sigma_{d,\epsilon_0}\ge\sqrt\epsilon_0$ and $\widehat\psi_d\le0$, $\max_b\widehat{\mathcal T}^{\,b}=o_p(1)$, and the critical value is at most $\varsigma+o_p(1)$. For $q_p=2$ the bootstrap contrasts lie in an interval of length $\{C_H(B_S+B_L)+C_HB_L\}N^{-2}\{1+o_p(1)\}=a_Nq^{-1}\{1+o_p(1)\}$. The standard deviation of numbers in an interval is at most half its length. So the standard error is at most $\sqrt N a_N\{1+o_p(1)\}/(2q)$. With $\Omega=1/4$ for this pair,
\[
\widehat{\mathcal T}\ \ge\ \tfrac14\min\Bigl\{4q^2,\ \frac{c^2q^4}{\epsilon_0}\Bigr\}-o_p(1)\quad\text{on }\mathcal A_N .
\]
Under $cq^2\ge10^{-5}$ we have $c^2q^4/(4\epsilon_0)\ge2.5\times10^{-5}>\varsigma$. Under $q\ge.01$ we have $q^2\ge10^{-4}>\varsigma$. The test therefore rejects with probability tending to one on $\mathcal A_N$.

\emph{No rejection off $\mathcal A_N$.} There every sample contrast is zero or negative with probability tending to one, so $\widehat{\mathcal T}=0$. The critical value is at least $\varsigma>0$ and the test does not reject.
\end{proof}

\paragraph{Simulated rejection rates.} Table~\ref{tab:chmwlimits} compares the limits with simulated rejection rates of the CHMW test. The two agree closely at $N=2\times10^6$ and to within .04 at $N=2\times10^4$. The exact binomial test of Step~6 in the proof of Theorem~\ref{thm:power} behaves in the same way when the true cells are replaced by estimated ones. In the two-judge design, on $\mathcal A_N$, it compares a count that diverges with a count of zero and rejects. Off $\mathcal A_N$ it does not reject. Its limit is therefore also $\Phi(-c)$ for every $\alpha$.

\begin{table}[htbp]\centering\small
\caption{Rejection rates of the CHMW test in valid designs, $\alpha=.05$}\label{tab:chmwlimits}
\begin{tabular}{llrrrrrr}\toprule
& & \multicolumn{3}{c}{Fixed schedule} & \multicolumn{3}{c}{Independent sampling}\\\cmidrule(lr){3-5}\cmidrule(l){6-8}
Judges & $c$ & $N=2\times10^4$ & $2\times10^6$ & Limit & $N=2\times10^4$ & $2\times10^6$ & Limit\\\midrule
Two, $q=1/2$ & $.1$ & .453 & .457 & .460 & .215 & .216 & .223\\
 & $.25$ & .390 & .393 & .401 & .184 & .183 & .185\\
 & $.5$ & .298 & .303 & .309 & .142 & .125 & .131\\
 & $1$ & .145 & .149 & .159 & .055 & .056 & .057\\\addlinespace
Three, $q=.45$ & $.1$ & .359 & .362 & .367 & .220 & .211 & .224\\
 & $.3$ & .300 & .302 & .299 & .169 & .180 & .177\\
 & $1$ & .119 & .111 & .119 & .060 & .065 & .063\\\addlinespace
Three, $q=1/3$ & $.1$ & .288 & .299 & .306 & .195 & .230 & .227\\
 & $.3$ & .265 & .244 & .253 & .185 & .182 & .186\\
 & $1$ & .115 & .110 & .113 & .076 & .085 & .079\\
\bottomrule
\end{tabular}
\par\smallskip\begin{minipage}{.95\textwidth}\footnotesize Notes: Valid designs from the proof of Proposition~\ref{prop:pluginsize}. With three judges, the third has propensity $.3$. The number of marginal cases is $c\sqrt N$ rounded to an even integer, and the limits use the rounded value at $N=2\times10^6$. Each entry uses 5{,}000 draws and 800 bootstrap draws with $N(1,1)$ weights. Monte Carlo standard errors are at most .007.\end{minipage}
\end{table}

\paragraph{Accuracy in finite samples.} Table~\ref{tab:finite} compares the limits with simulated values. The first column of results is the size-corrected power of the likelihood-ratio test between the two mixtures divided by the simulated probability that a schedule straddles the boundary. It estimates the bound in Step 5. The second is the power of the test in Step 6 on schedules that straddle the boundary. The feasible bound is accurate at $N=10^6$. The power of the oracle test approaches its limit more slowly when the judge near the boundary has few treated positives.

\begin{table}[htbp]\centering\small
\caption{Theorem~\ref{thm:power} in finite samples, $\alpha=.05$}\label{tab:finite}
\begin{tabular}{rrrrrr}\toprule
$q$ & $c$ & $\rho$ & $N$ & Valid tests (bound) & Known cells\\\midrule
.1 & .5 & .005 & $10^{6}$ & .370 & .808\\
.1 & .5 & .005 & $10^{7}$ & .374 & .848\\
.1 & .5 & .005 & $10^{8}$ & .390 & .843\\
 & & & limit & .387 & .851\\
.02 & 1 & .002 & $10^{6}$ & .202 & .947\\
.02 & 1 & .002 & $10^{7}$ & .221 & .982\\
.02 & 1 & .002 & $10^{8}$ & .219 & .989\\
 & & & limit & .204 & .993\\
.005 & 2 & .002 & $10^{6}$ & .138 & .871\\
.005 & 2 & .002 & $10^{7}$ & .143 & .971\\
.005 & 2 & .002 & $10^{8}$ & .143 & .988\\
 & & & limit & .147 & .994\\
\bottomrule
\end{tabular}
\par\smallskip\begin{minipage}{.9\textwidth}\footnotesize Notes: 10{,}000 draws of schedules and assignments per row. Rows labelled ``limit'' give $\overline\omega$ and $\underline\omega$. Monte Carlo standard errors are at most $.01$.\end{minipage}
\end{table}

\subsection{Theorem \ref{thm:supportphase}}\label{app:supportproof}

\begin{proof}
\emph{(i)} If $|\widetilde p_j-p_j|\le \varrho_N$ and the membership of judge $j$ changes, then $p_j$ lies within $\varrho_N$ of an interior endpoint, because $\widetilde p_j\in[0,1]$ cannot cross zero or one. Summing absolute changes gives $|\Delta_N|\le M\mathcal E_N(\varrho_N)$. Let $\epsilon>0$ and choose $C$ with $P(\varrho_N>Cr_N)\le\epsilon$ for all large $N$. If the minimum distance divided by $r_N$ diverges, it exceeds $C$ eventually, and no membership changes on $\{\varrho_N\le Cr_N\}$. If $\mathcal E_N(Cr_N)=o(r_N)$, then $|\Delta_N|\le M\mathcal E_N(Cr_N)=o(r_N)$ on the same event. Since $\epsilon$ is arbitrary, both claims follow.

\emph{(ii)} On the stated event $|\Delta_N|$ equals the exposure of the judge that changes membership.

\emph{(iii)} Write $\widetilde p_j=p_j+r_N\widetilde v_j$ with $\sup_j|\widetilde v_j-v_j|\to0$, and let $|v_j|\le\overline v$. Use $\1\{a\le p\le b\}=\1\{p\ge a\}-\1\{p>b\}$. If $a$ is interior, the first term contributes to $\Delta_N/r_N$ the amount
\[
r_N^{-1}\sum_j\pi_j\xi_j\bigl[\1\{u_j+\widetilde v_j\ge0\}-\1\{u_j\ge0\}\bigr],\qquad u_j=(p_j-a)/r_N .
\]
If $a=0$ the contribution is zero. Let $K(u,v,\xi)=\xi[\1\{u+v\ge0\}-\1\{u\ge0\}]$. It vanishes for $|u|>\overline v$, and it is continuous outside $\mathcal D=\{u=0\}\cup\{u+v=0\}$. By assumption $\Lambda_a(\mathcal D)=0$. Since $v$ and $\xi$ are bounded, $K$ is bounded with compact support, and vague convergence gives $\int K\,d\Lambda_{N,a}\to\int K\,d\Lambda_a=F_a$. Replacing $v_j$ by $\widetilde v_j$ changes the summand only if $|u_j+v_j|\le\epsilon$ for any fixed $\epsilon>0$ and large $N$. The resulting error is at most $M\Lambda_{N,a}\{|u|\le\overline v+\epsilon,\ |u+v|\le\epsilon\}$, whose upper limit is at most $M\Lambda_a$ of the same closed set. As $\epsilon\downarrow0$ this tends to $M\Lambda_a\{|u|\le\overline v,\ u+v=0\}=0$.

For an interior upper endpoint $b$, the term $-\1\{p>b\}$ gives the same expression with strict inequalities and a minus sign. Strict and weak inequalities differ only on $\mathcal D$, so the contribution tends to $-F_b$. If $\Lambda_e=du\otimes Q_e$, integrating over $u$ gives $\int[\1\{u+v\ge0\}-\1\{u\ge0\}]du=v$, hence $F_e=\int\xi v\,dQ_e$.
\end{proof}

\subsection{Theorem \ref{thm:pooled} and Proposition \ref{prop:pooledpower}}\label{app:pooledproof}

\emph{Notation.} Let $\mathcal T$ be the set of test cases, $n$ their number, and $B_j'$ the number assigned to judge $j$. Let $\mathcal G$ contain the split, the assignment of the training cases and the counts $(B_j')$. The pairs $(j_h,k_h)$ and the weights $\varpi_h$ are functions of $\mathcal G$. Fix one restriction $(d,\mathcal Y)$. For test case $i$ let $u_{ij}$ be $D_i(j)\1\{Y_i(j)\in\mathcal Y\}$ if $d=1$ and $-\{1-D_i(j)\}\1\{Y_i(j)\in\mathcal Y\}$ if $d=0$. Let $\mu_j$ and $p_j$ denote the averages of $u_{ij}$ and $D_i(j)$ over $i\in\mathcal T$, and let $\widehat\mu_j$ and $\widehat p_j$ be their sample counterparts. For $\lambda\in\{0,1\}$ let $S_j^2(\lambda)$ be the variance of $u_{ij}-\lambda D_i(j)$ over $i\in\mathcal T$ with divisor $n-1$. Put $\sigma^2_{j,\epsilon}(\lambda)=\max\{S_j^2(\lambda),\epsilon\}$ and
\[
\zeta_h^2=\frac1{B_{j_h}'}+\frac1{B_{k_h}'},\qquad \mathcal Q=\sum_h\varpi_h^2\zeta_h^2 .
\]
The variable $u_{ij}-\lambda D_i(j)$ takes only two values that differ by one, for either $d$ and either $\lambda$. Constants $K$ depend only on $\epsilon$ and may change between lines. I work on the event that all paired judges have $B_j'\ge b_N$, with $b_N\ge2$.

\emph{The experiment given $\mathcal G$.} Assignment is independent across cases with common probabilities, and the split is independent of assignment. Given $\mathcal G$, the assignment of the test cases is therefore uniform over all assignments with the counts $(B_j')$. Each judge's test cases are a simple random sample from $\mathcal T$, so sample means and variances are unbiased for the averages and variances over $\mathcal T$.

\begin{proof}[Proof of Theorem \ref{thm:pooled}]
\emph{Step 1: a linear bound.} Under $H_0^{\rm str}$ outcomes do not depend on the judge given treatment, and for any two judges one treats every case that the other treats. Both properties hold for every subset of cases, so \eqref{eq:cellfree} holds for the averages over $\mathcal T$. Let $\lambda_h=\1\{p_{j_h}>p_{k_h}\}$. Then \eqref{eq:cellfree} gives $\mu_{j_h}-\mu_{k_h}\le\lambda_h(p_{j_h}-p_{k_h})$. Since $(x)_+\ge\lambda_hx$ for every $x$,
\[
\sum_h\varpi_h\{\widehat\mu_{j_h}-\widehat\mu_{k_h}-(\widehat p_{j_h}-\widehat p_{k_h})_+\}\le
\mathcal L:=\sum_h\varpi_h\bigl\{(\widehat\mu_{j_h}-\lambda_h\widehat p_{j_h})-(\widehat\mu_{k_h}-\lambda_h\widehat p_{k_h})\bigr\},
\]
and $E(\mathcal L\mid\mathcal G)\le0$.

\emph{Step 2: the variance of $\mathcal L$.} Write $\mathcal L=\sum_ja_j\overline g_j$, where $\overline g_j$ is the sample mean of $g_{ij}=u_{ij}-\lambda D_i(j)$ with the value of $\lambda$ for the pair of $j$, $a_{j_h}=\varpi_h$, $a_{k_h}=-\varpi_h$, and $a_j=0$ for judges without a pair. The pairs are disjoint, so this is well defined. The variance formula for a completely randomized experiment gives
\begin{multline*}
\V(\mathcal L\mid\mathcal G)=\sum_j\frac{a_j^2S_j^2}{B_j'}-\frac1{n(n-1)}\sum_{i\in\mathcal T}\Bigl\{\sum_ja_j(g_{ij}-g_j)\Bigr\}^2\\
\le s_*^2:=\sum_h\varpi_h^2\sum_{j\in\{j_h,k_h\}}\frac{\sigma^2_{j,\epsilon}(\lambda_h)}{B_j'},
\end{multline*}
where $g_j$ is the average of $g_{ij}$ over $\mathcal T$ and $S_j^2$ is $S_j^2(\lambda_h)$. Moreover $\epsilon\mathcal Q\le s_*^2\le K\mathcal Q$.

\emph{Step 3: the standard error.} I show that for every $\vartheta\in(0,1)$, $P\{\widehat s^{\,2}<(1-\vartheta)s_*^2\}\to0$ uniformly. The sample variances of bounded variables satisfy $E\{|\widehat\sigma_j^2(\lambda)-S_j^2(\lambda)|\mid\mathcal G\}\le Kb_N^{-1/2}$, and taking the maximum with $\epsilon$ does not increase the difference. Hence replacing $\widehat\sigma_j^2$ by $S_j^2$ in \eqref{eq:pooledse} changes $\widehat s^{\,2}$ by at most $O_p(b_N^{-1/2})\mathcal Q$. After this replacement, the term for pair $h$ is at least its counterpart in $s_*^2$ whenever $\lambda_h\in\mathcal O_h$. It remains to bound the pairs with $\lambda_h\notin\mathcal O_h$. For such a pair $\widehat p_{j_h}-\widehat p_{k_h}$ has the wrong sign, or $p_{j_h}=p_{k_h}$, and its distance from the truth exceeds $\sqrt{\log N}$ times an estimated standard error that is at least $(\epsilon\zeta_h^2)^{1/2}$. The variance of $\widehat p_{j_h}-\widehat p_{k_h}$ is at most $K\zeta_h^2$. By Chebyshev's inequality the probability of $\lambda_h\notin\mathcal O_h$ is at most $K/(\epsilon\log N)$. The expected contribution of these pairs to $s_*^2$ is thus at most $K\mathcal Q/\log N$. Since $s_*^2\ge\epsilon\mathcal Q$, the claim follows.

\emph{Step 4: the tail.} Let $z=z_{1-\alpha/R}>0$ and $z'=z\sqrt{1-\vartheta}$. By Steps 1 and 3,
\[
P(T\ge z\mid\mathcal G)\le P\{\mathcal L-E(\mathcal L\mid\mathcal G)\ge z's_*\mid\mathcal G\}+o_p(1).
\]
Let $\sigma^2=\V(\mathcal L\mid\mathcal G)\le s_*^2$ and fix $\theta\in(0,1)$. If $\sigma<\theta s_*$, Chebyshev's inequality bounds the probability on the right by $\theta^2/z'^2$. If $\sigma\ge\theta s_*$, the probability is at most $P\{\mathcal L-E(\mathcal L\mid\mathcal G)\ge z'\sigma\mid\mathcal G\}$. Given $\mathcal G$, $\mathcal L$ has the form $\sum_{i}c_{i\chi(i)}$ for a uniform random permutation $\chi$ of $n$ positions, of which $B_j'$ belong to judge $j$, with $c_{i\ell}=a_jg_{ij}/B_j'$ when position $\ell$ belongs to $j$. The bound of \citet{bolthausen1984} for such sums gives
\[
\sup_x\bigl|P\{\mathcal L-E(\mathcal L\mid\mathcal G)\le x\sigma\mid\mathcal G\}-\Phi(x)\bigr|\le\frac{K}{n\sigma^3}\sum_{i\in\mathcal T}\sum_jB_j'\frac{|a_j|^3}{B_j'^3}
=\frac K{\sigma^3}\sum_j\frac{|a_j|^3}{B_j'^2} .
\]
Centering the array in both directions changes its cubic sum only by a constant factor. Since $\sum_ja_j^2/B_j'=\mathcal Q$ and $|a_j|/B_j'\le(b_N^{-1}a_j^2/B_j')^{1/2}\le(b_N^{-1}\mathcal Q)^{1/2}$, the last expression is at most $K\theta^{-3}\epsilon^{-3/2}b_N^{-1/2}$, which tends to zero. The conditional rejection probability for one restriction is therefore at most $\max\{\theta^2/z'^2,\,1-\Phi(z')\}+o_p(1)$, uniformly. Let $N\to\infty$, then $\theta\to0$ and $\vartheta\to0$. The limit is $1-\Phi(z)=\alpha/R$. Adding over the $R$ restrictions and averaging over $\mathcal G$ proves the theorem.
\end{proof}

With a fixed number of strata, assignments are independent across strata given $\mathcal G$. Steps 1 to 3 hold for the sum over strata. In Step 4 the standardized contribution of each stratum either has small variance or is approximately normal, so the same bound holds for the sum.

\begin{proof}[Proof of Proposition \ref{prop:clusterpooled}]
Apply the proof of Theorem \ref{thm:pooled} with test clusters as units. Let $\mathcal G$ contain the split, the assignment of the training clusters and the counts $(H_j)$. Given $\mathcal G$, the assignment of the $G'$ test clusters is uniform over all assignments with these counts. For judge $j$ and test cluster $g$ let $w_{gj}=(G'/n)\sum_{i\in C_g}x_i(j)$, where $x_i(j)$ is the case-level variable under judge $j$. The estimator in the proposition is the sample mean of $w_{gj}$ over the $H_j$ clusters of judge $j$. The average of $w_{gj}$ over all test clusters equals the average of $x_i(j)$ over the test cases. Hence the estimators are unbiased for averages over test cases, and Step 1 holds as before.

In Steps 2 to 4 replace cases by clusters, $n$ by $G'$, $B_j'$ by $H_j$ and $g_{ij}$ by the scaled totals of $u_{ij}-\lambda D_i(j)$. These totals are bounded by $M$ in absolute value; they no longer take two values one apart. This changes only the constants, which now depend on $\epsilon$ and $M$. In Step 2, $S_j^2\le M^2$, so $\epsilon\mathcal Q\le s_*^2\le(M^2+\epsilon)\mathcal Q$. In Step 3, $E\{|\widehat\sigma_j^2(\lambda)-S_j^2(\lambda)|\mid\mathcal G\}\le KM^2b_N^{-1/2}$, and the variance of $\widehat p_{j_h}-\widehat p_{k_h}$ is at most $KM^2\zeta_h^2$, so a pair falls outside $\mathcal O_h$ with probability at most $KM^2/(\epsilon\log N)$. In Step 4, $c_{g\ell}=a_jw_{gj}/H_j$ and the bound of \citet{bolthausen1984} becomes $KM^3\theta^{-3}\epsilon^{-3/2}b_N^{-1/2}$. All three bounds tend to zero, and the rest of the proof is unchanged.
\end{proof}

\begin{proof}[Proof of Proposition \ref{prop:pooledpower}]
Let $x_h=p_{j_h}-p_{k_h}$ and $\widehat x_h=\widehat p_{j_h}-\widehat p_{k_h}$. Considering the cases $x_h>0$ and $x_h\le0$ separately,
\[
(\widehat x_h)_+-(x_h)_+\le(\widehat x_h-x_h)\1\{x_h>0\}+|\widehat x_h-x_h|\,\1\{|\widehat x_h-x_h|\ge|x_h|\} .
\]
The numerator of $T$ is therefore at least $\sum_h\varpi_h\delta_h+\mathcal L_1-\mathcal R$. Here $\mathcal L_1$ is a linear combination of centered sample means with mean zero and variance at most $K\mathcal Q$, as in Step 2 above, and $\mathcal R=\sum_h\varpi_h|\widehat x_h-x_h|\1\{|\widehat x_h-x_h|\ge|x_h|\}$. Since $E\{(\widehat x_h-x_h)^2\mid\mathcal G\}\le K\zeta_h^2$, the mean of the $h$th summand is at most $K\varpi_h\min\{\zeta_h,\zeta_h^2/|x_h|\}$. Also $\widehat s^{\,2}\le K\mathcal Q$, because the variables are bounded. Under the stated condition $\sum_h\varpi_h\delta_h$ dominates $\mathcal L_1$, $\mathcal R$ and $\widehat s$ in probability, so $T\to\infty$ in probability and the test rejects.
\end{proof}

\subsection{Theorem \ref{thm:generalpartition}}\label{app:conditionalprojection}

\begin{proof}
Write $\widehat\pi_N^0=\widehat\pi_N(m_N(\eta_N^0))$. I first show that
\[
\epsilon_N:=\sup_{\cP_N}\ \sup_{0\le v\le1}\bigl[P(\widehat\pi_N^0\le v)-v\bigr]_+\to0 .
\]
Fix an integer $k$. For $v\in[(i-1)/k,i/k]$, monotonicity gives $P(\widehat\pi_N^0\le v)-v\le P(\widehat\pi_N^0\le i/k)-i/k+1/k$. Hence $\limsup_N\epsilon_N\le1/k$, and $k$ is arbitrary.

On $E_N=\{\eta_N^0\in\widehat C_N\}$ the true pattern is attainable, so $\widehat\pi_N^{\rm proj}\ge\min\{1,\beta_N+\widehat\pi_N^0\}$. Fix $u\in(0,1)$. If $u<\beta_N$, then $P(\widehat\pi_N^{\rm proj}\le u)=0$. If $u\ge\beta_N$,
\[
P(\widehat\pi_N^{\rm proj}\le u)\le P(E_N^c)+P(\widehat\pi_N^0\le u-\beta_N)\le\beta_N+o(1)+(u-\beta_N)+\epsilon_N=u+o(1),
\]
uniformly over $\cP_N$.
\end{proof}

\subsection{Projection: power, computation and implementation}\label{app:projection}

\paragraph{Power.} Let $\widehat\pi_N^0=\widehat\pi_N(m_N(\eta_N^0))$ be the oracle p-value, $E_N=\{\eta_N^0\in\widehat C_N\}$ the coverage event, and $D_N$ the difference between the largest and smallest p-value over attainable patterns, with $D_N=1$ if there are none.

\begin{proposition}[Power relative to the oracle]\label{prop:genericadapt}
Let $\beta_N<\alpha<1$. Under any design, null or alternative, and for every $t\in[0,\alpha-\beta_N]$,
\begin{multline}\label{eq:genericpowercost}
-P(E_N^c)\le P(\widehat\pi_N^0\le\alpha)-P(\widehat\pi_N^{\rm proj}\le\alpha)\\
\le P(E_N^c)+P(D_N>t)+P(\alpha-\beta_N-t<\widehat\pi_N^0\le\alpha).
\end{multline}
If $\cM_N$ contains a single pattern and $E_N$ holds, then $\widehat\pi_N^{\rm proj}=\min\{1,\beta_N+\widehat\pi_N^0\}$. If both events have probability approaching one, $\beta_N\to0$, and $\lim_{\varepsilon\downarrow0}\limsup_NP(\alpha-\varepsilon<\widehat\pi_N^0\le\alpha)=0$, the difference between the two rejection probabilities tends to zero.
\end{proposition}

Thus projection loses little power when the groups are resolved, and otherwise the loss depends on how much the p-value varies across the attainable groupings. By Theorem~\ref{thm:power} some loss is unavoidable, but projection need not attain the best possible power near a boundary.

\paragraph{Computation.} For judge-specific intervals the search is finite and exact. Collect the endpoints of all cells together with zero and one. These points, and the open intervals between adjacent points, partition $[0,1]$ into atoms on which membership is constant. Suppose the confidence set is a product of intervals, one for each judge. Each judge then has a short list of attainable memberships, one for each atom the interval meets, and $\cM_N$ is the product of these lists.

The product can be long. A relaxation avoids it when $\widehat\pi_N(m)$ is a Bonferroni p-value. Let $\widehat\pi_r(m)$ be a one-sided p-value for restriction $r$ under pattern $m$. Let $\cR(m)$ be the restrictions that are not identically zero under $m$, which excludes pairs with an empty cell and pairs of cells with the same judges. Put $\widehat\pi_r(m)=1$ for $r\notin\cR(m)$ and
\begin{equation}\label{eq:bonfpattern}
\widehat\pi_N(m)=\min\Bigl\{1,\ |\cR(m)|\min_{r\in\cR_N}\widehat\pi_r(m)\Bigr\},
\end{equation}
with value one if $\cR(m)$ is empty. Let $K_N^+\ge1$ be an upper bound on $|\cR(m)|$ over $\cM_N$, and for a nonempty subset $W\subseteq\cM_N$ define
\[
\overline\pi_N=\min\Bigl\{1,\ \beta_N+K_N^+\min_{r\in\cR_N}\max_{m\in\cM_N}\widehat\pi_r(m)\Bigr\},\qquad
\underline\pi_N=\min\Bigl\{1,\ \beta_N+\max_{m\in W}\widehat\pi_N(m)\Bigr\}.
\]

\begin{proposition}[Computable bounds]\label{prop:coordrelax}
If $\cM_N$ is nonempty, $\underline\pi_N\le\widehat\pi_N^{\rm proj}\le\overline\pi_N$. A test that rejects when $\overline\pi_N\le\alpha$ is valid whenever projection is valid. Projection does not reject if $\underline\pi_N>\alpha$.
\end{proposition}

If $\widehat\pi_r(m)$ depends on $m$ only through the two cells in restriction $r$, the inner maximum in $\overline\pi_N$ involves only judges whose intervals reach an endpoint of those cells. The lower bound needs only a few patterns, for example the plug-in pattern when it is attainable and the maximizers found in computing $\overline\pi_N$. When the two bounds fall on the same side of $\alpha$, the decision is known without enumeration. In particular, one attainable pattern with p-value one settles the matter.

\paragraph{Implementation.}\phantomsection\label{subsec:implementation} The procedure has four steps.
\begin{enumerate}[leftmargin=1.8em,itemsep=1pt]
\item Fix the outcome sets, the cells and $\beta_N$ before looking at the results. Identify the assignment clusters.
\item Construct a simultaneous confidence set for the propensities with error at most $\beta_N$.
\item For each attainable pattern compute $\widehat\pi_N(m)$, or compute the bounds in Proposition~\ref{prop:coordrelax}. Use a p-value of one wherever a calibration is not justified.
\item Report $\widehat\pi_N^{\rm proj}$, the number of unresolved judges and their share of cases.
\end{enumerate}

For step 2, Appendix~\ref{app:bands} provides three bands. When cases are assigned independently with known probabilities, inverting Bernstein's inequality gives finite-sample coverage with variance-sensitive width. For arbitrary independent clusters, Hoeffding's inequality gives the finite-sample interval $\widehat p_j\pm B_j^{-1}\{\tfrac12\sum_g|C_g|^2\log(2J/\beta_N)\}^{1/2}$. A studentized band is narrower and is valid asymptotically.

For step 3, let $T_r(m)$ be the studentized sample analogue of $\nu_{N,r}$ under pattern $m$. The baseline uses $\widehat\pi_r(m)=1-\Phi(T_r(m))$ if $T_r(m)>0$ and $\widehat\pi_r(m)=1$ otherwise. The usual cluster variance estimator can exceed the assignment variance on average, because cluster means differ. The baseline remains valid in that case. Appendix~\ref{app:oracle} states the conditions on cluster leverage and on the number of restrictions. The count $|\cR(m)|$ may replace $|\cR_N|$ because the true pattern is fixed given the schedule. If the true pattern depended on the assignment, the full count would be needed.

\begin{proof}[Proof of Proposition \ref{prop:genericadapt}]
On $E_N$ we have $\widehat\pi_N^0\le\widehat\pi_N^{\rm proj}\le\min\{1,\beta_N+\widehat\pi_N^0+D_N\}$. The first inequality shows that, on $E_N$, projection rejects only if the oracle does. This gives the lower bound in \eqref{eq:genericpowercost}. If the oracle rejects, projection does not, $E_N$ holds and $D_N\le t$, then $\alpha<\widehat\pi_N^{\rm proj}\le\beta_N+\widehat\pi_N^0+t$ and $\widehat\pi_N^0\le\alpha$. Hence $\alpha-\beta_N-t<\widehat\pi_N^0\le\alpha$, which gives the upper bound.

If $E_N$ holds and there is one attainable pattern, that pattern is the true one, $D_N=0$, and \eqref{eq:ua} reduces to the stated expression. Apply \eqref{eq:genericpowercost} with $t=0$. The right side is at most $P(E_N^c)+P(D_N>0)+P(\alpha-\beta_N<\widehat\pi_N^0\le\alpha)$, which tends to zero under the stated conditions, since for every $\varepsilon>0$ the last term is eventually at most $P(\alpha-\varepsilon<\widehat\pi_N^0\le\alpha)$.
\end{proof}

\begin{proof}[Proof of Proposition \ref{prop:coordrelax}]
The lower bound holds because $W\subseteq\cM_N$. For the upper bound, fix $m\in\cM_N$. If $\cR(m)$ is empty, every $\widehat\pi_r(m)$ equals one and $\widehat\pi_N(m)=1\le\min\{1,K_N^+\min_r\max_{m'}\widehat\pi_r(m')\}$, because $K_N^+\ge1$ and the inner maximum is one. If $\cR(m)$ is not empty,
\[
\widehat\pi_N(m)\le\min\Bigl\{1,K_N^+\min_r\widehat\pi_r(m)\Bigr\}\le\min\Bigl\{1,K_N^+\min_r\max_{m'\in\cM_N}\widehat\pi_r(m')\Bigr\}.
\]
Take the maximum over $m$, add $\beta_N$ and truncate at one. The statements about tests follow.
\end{proof}

\section{Confidence sets for the propensities}\label{app:bands}

In this section assignment probabilities may differ across cases. For judge $j$ and assignment cluster $g$ let
\[
A_{gj}=\sum_{i\in C_g}D_i\1\{Z_i=j\},\qquad B_{gj}=\sum_{i\in C_g}\1\{Z_i=j\},\quad A_j=\sum_gA_{gj},\quad B_j=\sum_gB_{gj},
\]
and let $b_{j,N}=E[B_j\mid\cF_N]>0$. The target is $p_j=E[A_j\mid\cF_N]/b_{j,N}$, which equals the propensity in the main text when assignment probabilities are common across cases. Put
\[
U_{gj}=A_{gj}-p_jB_{gj},\qquad V_{j,N}=\sum_g\V(U_{gj}\mid\cF_N).
\]
The means of $U_{gj}$ sum to zero over $g$, and on $\{B_j>0\}$
\begin{equation}\label{eq:ratio}
\widehat p_j-p_j=B_j^{-1}\sum_gU_{gj}.
\end{equation}

\subsection{Uniform concentration}
Define $W_{j,N}=\sum_g\V(B_{gj}\mid\cF_N)$ and $L_{j,N}=\max_g\|B_{gj}-E[B_{gj}\mid\cF_N]\|_\infty$, and let $H_{j,N}$ bound $|U_{gj}-E[U_{gj}\mid\cF_N]|$. Here and below $\|\cdot\|_\infty$ is the essential supremum given $\cF_N$.

\begin{theorem}[Uniform concentration]\label{thm:conc}
Suppose assignment clusters are conditionally independent and, uniformly over judges,
\[
\max_{j\le J}
\left\{
\frac{\sqrt{W_{j,N}\log(J\vee2)}}{b_{j,N}}
+
\frac{L_{j,N}\log(J\vee2)}{b_{j,N}}
\right\}\to0.
\tag{C-D}
\label{eq:denomconc}
\]
Then \(\min_j B_j/b_{j,N}\ge1/2\) with probability approaching one.  Moreover,
\[
\max_{j\le J}|\widehat p_j-p_j|
=O_p\!\left[
\max_{j\le J}
\left\{
\frac{\sqrt{V_{j,N}\log(J\vee2)}}{b_{j,N}}
+
\frac{H_{j,N}\log(J\vee2)}{b_{j,N}}
\right\}
\right].
\]
\end{theorem}
\begin{proof}
All probabilities are conditional on $\cF_N$. For each judge, Bernstein's inequality applied to $B_j-b_{j,N}$ gives, for a universal $C>0$ and every $x>0$,
\[
P\left\{|B_j-b_{j,N}|>C(\sqrt{W_{j,N}x}+L_{j,N}x)\right\}\le2e^{-x}.
\]
Choose $x=c_N\log(J\vee2)$, where $c_N\to\infty$ sufficiently slowly that Condition~\eqref{eq:denomconc} still makes the right-hand threshold $o(b_{j,N})$ uniformly in $j$. By the union bound, the probability that this fails for some judge is at most $2J\exp(-x)=o(1)$. Hence
\[
P\left\{\min_{j\le J}B_j/b_{j,N}\ge1/2\right\}\longrightarrow1.
\]
Next let $\widetilde U_{gj}=U_{gj}-E(U_{gj}\mid\cF_N)$. Their sum equals $\sum_gU_{gj}$ because the design means sum to zero. For every $x>0$, Bernstein gives
\[
 P\left\{\left|\sum_gU_{gj}\right|>C\{\sqrt{V_{j,N}x}+H_{j,N}x\}\right\}\le2e^{-x}.
\]
With $x=M\log(J\vee2)$ the bound holds for all judges at once, except on an event of probability at most $2J(J\vee2)^{-M}$, which is small for large $M$. On the event that $B_j\ge b_{j,N}/2$ for every $j$, dividing by $B_j$ gives the stated rate.
\end{proof}

The precision of the estimate thus depends on the number and size of the assignment clusters as well as on the caseload. The propensity of a judge with many cases can be estimated imprecisely if these cases come from a few assignment draws.

\subsection{Finite-sample bands}

Suppose first that cases are assigned independently. Inverting Bernstein's inequality then gives a band whose width reflects the variance. Let predetermined strata be indexed by $s=1,\ldots,S_N$. Stratum $s$ contains $N_s$ cases and $J_s$ eligible judges, with independent case assignments satisfying $P(Z_i=j\mid\cF_N,s)=\pi_{sj}$, known from the design and common across cases in that stratum. Let $A_{sj}$ and $B_{sj}$ be the treated and total assigned counts and let $p_{sj}=N_s^{-1}\sum_{i\in s}D_i(j)$. Choose allowances $\beta_s>0$ with $\sum_s\beta_s\le\beta$ and put
\begin{align*}
L_s&=\log(2J_s/\beta_s),\\
V_{sj}(p)&=\pi_{sj}(1-\pi_{sj})N_sp(1-p),\\
b_{sj}(p)&=\max\{\pi_{sj},1-\pi_{sj}\}\max\{p,1-p\},\\
t_{sj}(p)&=\frac{b_{sj}(p)L_s}{3}
+\left\{\frac{b_{sj}(p)^2L_s^2}{9}+2V_{sj}(p)L_s\right\}^{1/2}.
\end{align*}
Define
\[
\cP^B_{sj}=\bigl\{p\in[0,1]:|A_{sj}-pB_{sj}|\le t_{sj}(p)\bigr\}.
\]
Replacing $\cP^B_{sj}$ by the smallest closed interval that contains it preserves coverage.

\begin{theorem}[Bernstein band]\label{thm:bernstein}
Under independent case assignment with known probabilities $\pi_{sj}$,
\[
P\left\{p_{sj}\in\cP^B_{sj}\ \text{for every }(s,j)\mid\cF_N\right\}\ge1-\sum_s\beta_s\ge1-\beta.
\]
No variance is estimated, since $V_{sj}(p_{sj})$ is the variance of $A_{sj}-p_{sj}B_{sj}$.
\end{theorem}
\begin{proof}
Fix a stratum $s$ and judge $j$, and write $I_{ij}=\1\{Z_i=j\}$. Then
\[
A_{sj}-p_{sj}B_{sj}=\sum_{i\in s} I_{ij}\{D_i(j)-p_{sj}\}.
\]
Because $p_{sj}=N_s^{-1}\sum_{i\in s}D_i(j)$ and $E(I_{ij}\mid\cF_N)=\pi_{sj}$, this equals the mean-zero sum
\[
\sum_{i\in s}(I_{ij}-\pi_{sj})\{D_i(j)-p_{sj}\}.
\]
Its conditional variance is exactly
\[
\pi_{sj}(1-\pi_{sj})\sum_{i\in s}\{D_i(j)-p_{sj}\}^2
=\pi_{sj}(1-\pi_{sj})N_sp_{sj}(1-p_{sj})=V_{sj}(p_{sj}),
\]
where binary treatment gives the middle equality. Each summand is bounded in absolute value by
$b_{sj}(p_{sj})=\max\{\pi_{sj},1-\pi_{sj}\}\max\{p_{sj},1-p_{sj}\}$.
Thus the two-sided Bernstein inequality gives
\[
P\{|A_{sj}-p_{sj}B_{sj}|>t\mid\cF_N\}
\le2\exp\left[-\frac{t^2}{2\{V_{sj}(p_{sj})+b_{sj}(p_{sj})t/3\}}\right].
\]
With $L_s=\log(2J_s/\beta_s)$, the positive solution of
$t^2=2L_s\{V_{sj}(p)+b_{sj}(p)t/3\}$ is $t_{sj}(p)$. Hence one $(s,j)$ fails coverage with probability at most $\beta_s/J_s$. A union bound over judges costs at most $\beta_s$ in stratum $s$; summing over strata costs at most $\sum_s\beta_s\le\beta$. The union bound does not require independence across judges.

For computation, suppress the indices $(s,j)$ and put $x(p)=|A-pB|$ and $c(p)=b(p)L/3$. Since $x(p),c(p),V(p)\geq0$, the inequality $x(p)\leq c(p)+\sqrt{c(p)^2+2LV(p)}$ is equivalent to $x(p)^2-2c(p)x(p)-2LV(p)\leq0$. If $B>0$, splitting $[0,1]$ at $A/B$ and $1/2$ makes $x$ and $c$ affine on each segment, and the last inequality quadratic. Splitting further at any interior stationary point gives monotone segments; endpoint signs and bracketed roots identify all feasible components, including isolated points. The outward-rounded hull of these components contains the original confidence set, whether or not it is connected. When $B=0$, $A=0$ and the full interval is feasible. Replacing $L$ by an upper bound preserves coverage because $t(p)$ is nondecreasing in $L$ for each $p$.
\end{proof}

For general independent clusters I use Hoeffding's inequality. Let \(m_g=|C_g|\) and \(M_{G,N}^2=\sum_gm_g^2\). For $\beta\in(0,1)$ define
\[
t_N(\beta)=
\left\{\frac{M_{G,N}^2}{2}\log\left(\frac{2J}{\beta}\right)\right\}^{1/2}
\]
and, for \(B_j>0\),
\begin{equation}
\cP^H_{j,N}(\beta)
=
\left[\widehat p_j-\frac{t_N(\beta)}{B_j},
\widehat p_j+\frac{t_N(\beta)}{B_j}\right]\cap[0,1].
\label{eq:hoeffband}
\end{equation}
When \(B_j=0\), set \(\cP^H_{j,N}(\beta)=[0,1]\), and let \(\cC^H_N(\beta)=\prod_j\cP^H_{j,N}(\beta)\).

\begin{theorem}[Hoeffding band]\label{thm:hoeff}
Under Assumption~\ref{as:assign}, if every judge has a positive expected caseload,
\[
P\{(p_1,\ldots,p_J)\in\cC^H_N(\beta)\mid\cF_N\}\ge1-\beta
\]
for every \(N\), \(J\), and \(0<\beta<1\).
\end{theorem}
\begin{proof}
For each judge, $\sum_gE[U_{gj}\mid\cF_N]=0$. Conditional on $\cF_N$, the $U_{gj}$'s are independent across $g$, and the range length of $U_{gj}$ is no larger than $m_g$. Hoeffding's inequality therefore gives
\[
P\left(\left|\sum_gU_{gj}\right|>t\mid\cF_N\right)
\le2\exp\{-2t^2/M_{G,N}^2\}.
\]
Set $t=t_N(\beta)$ and take a union bound over judges. On the resulting event, equation~\eqref{eq:ratio} implies simultaneous coverage.
\end{proof}

\subsection{A studentized band}\phantomsection\label{sec:bands}

The Hoeffding band can be wide. A sharper band is available when each cluster is assigned to a single judge with known probability. Let $Z_g$ be the judge assigned to cluster $g$.
Let \(R_{gj}=\1\{Z_g=j\}\) and \(\pi_{gj}=P(Z_g=j\mid\cF_N)\). If cluster \(g\) were assigned to judge \(j\), let \(A_g(j)\) and \(B_g(j)\) denote its treatment and exposure counts, and define
\[
r_{gj}=A_g(j)-p_jB_g(j).
\]
Then
\begin{equation}
A_j-p_jB_j
=
\sum_g(R_{gj}-\pi_{gj})r_{gj},
\label{eq:singlelabel}
\end{equation}
with mean-zero independent summands. Let
\[
V_{j,N}=\sum_g\pi_{gj}(1-\pi_{gj})r_{gj}^2.
\]
Under single-label cluster assignment $U_{gj}=\1\{Z_g=j\}r_{gj}$ before centering, so this expression agrees with the definition of $V_{j,N}$ above.
An observable variance estimate is
\begin{equation}
\widehat V_{j,N}
=
\sum_gR_{gj}(1-\pi_{gj})
\{A_g(j)-\widehat p_jB_g(j)\}^2.
\label{eq:vhatp}
\end{equation}
For $B_j>0$,
\[
\left|
\frac{\widehat p_j-p_j}{\sqrt{\widehat V_{j,N}}/B_j}
\right|\le z
\quad\Longleftrightarrow\quad
|A_j-p_jB_j|\le z\sqrt{\widehat V_{j,N}},
\]
so the random denominator \(B_j\) needs no separate approximation.

Set
\[
z_N=\Phi^{-1}\!\left(1-\frac{\beta_N^S}{2J}\right),
\qquad
\rho_N=
\max_{j:V_{j,N}>0}
\frac{\sum_gE|X_{gj}|^3}
{V_{j,N}^{3/2}},
\quad
X_{gj}=(R_{gj}-\pi_{gj})r_{gj},
\]
where $0<\beta_N^S\le\overline\beta<1$.  Let
\(V^{SN}_{j,N}=\sum_gX_{gj}^2\).

\begin{assumption}[Self-normalization]\label{as:md}
For the positive-variance judges,
\[
z_N^3\rho_N\to0,
\qquad
z_N^2\max_{j:V_{j,N}>0}
\left|\frac{\widehat V_{j,N}}{V^{SN}_{j,N}}-1\right|\toP0.
\tag{MD}
\label{eq:md}
\]
A maximum over an empty set is zero, and the ratio is $+\infty$ if $V^{SN}_{j,N}=0$ for a judge with $V_{j,N}>0$. The first condition keeps the Bonferroni quantile within the range of the self-normalized moderate deviation theorem of \citet{jsw2003}. The second makes the estimated variance close enough to the self-normalizer for the normal tail approximation to hold at $z_N$.
\end{assumption}

\begin{theorem}[Studentized band]\label{thm:studentband}
Let \(\mathcal J^+=\{j:V_{j,N}>0,\ b_{j,N}>0\}\).  Suppose single-label assignments are independent across clusters and Assumption~\ref{as:md} holds uniformly over the design class.  Define
\[
\cP^S_{j,N}(\beta_N^S)
=
\begin{cases}
\left[\widehat p_j\pm z_N\sqrt{\widehat V_{j,N}}/B_j\right]\cap[0,1],
& B_j>0,\ \widehat V_{j,N}>0,\\
[0,1],&\text{otherwise}.
\end{cases}
\]
Then
\[
P\!\left\{
p_j\in\cP^S_{j,N}(\beta_N^S)
\ \text{for all }j\in\mathcal J^+
\right\}
\ge1-\beta_N^S-o(1).
\]
\end{theorem}
\begin{proof}
For $j\in\mathcal J^+$, equation~\eqref{eq:singlelabel} gives a sum of independent mean-zero variables $X_{gj}$ with variance sum $V_{j,N}$. Summands with zero variance vanish almost surely and can be dropped. Write $d_{j,N}=V_{j,N}^{1/2}/(\sum_g E|X_{gj}|^3)^{1/3}$. The self-normalized bound of \citet{jsw2003} (see also Theorem 4.1 of \citealp{shaozhou2017review}) has relative error at most $C(1+x)^3/d_{j,N}^3$ for $0\le x\le d_{j,N}$, with an absolute constant $C$. Since $z_N$ is bounded away from zero, Assumption~\ref{as:md} makes this bound $o(1)$ uniformly for $0\le x\le z_N$. Hence
\[
P\left\{\sum_gX_{gj}>z_N\sqrt{V^{SN}_{j,N}},\ V^{SN}_{j,N}>0\right\}
\le\{1-\Phi(z_N)\}\{1+o(1)\},
\]
and likewise for the lower tail. Define
\[
\varepsilon_N:=\max_{j:V_{j,N}>0}\left|\frac{\widehat V_{j,N}}{V^{SN}_{j,N}}-1\right|,
\]
with zero for an empty family and infinity if a positive-variance coordinate has zero self-normalizer, as in Assumption~\ref{as:md}. That assumption gives $z_N^2\varepsilon_N=o_p(1)$ uniformly. For a judge with zero variance the centered numerator is zero almost surely. If such a judge has cases, its estimate equals its propensity, so it cannot cause noncoverage.
Choose a deterministic $a_N\downarrow0$ with $z_N^2a_N\to0$ such that $P(\varepsilon_N>a_N)=o(1)$ uniformly. On its complement, feasible noncoverage implies a self-normalized tail beyond $z_N\sqrt{1-a_N}$. This threshold lies in the stated moderate-deviation range, and the normal-tail ratio tends to one. The exceptional event is counted once, after the union bound, and its probability is $o(1)$. Since $2\{1-\Phi(z_N)\}=\beta_N^S/J$, a union bound gives simultaneous noncoverage at most $\beta_N^S+o(1)$. If $B_j=0$ or $\widehat V_{j,N}=0$, the interval is $[0,1]$ and cannot cause noncoverage. 
\end{proof}

When $\widehat V_{j,N}=0$ or $B_j=0$ the interval $[0,1]$ can be replaced by the Hoeffding interval. Split the allowance as $\beta_N=\beta_N^S+\beta_N^H$ and use $\beta_N^H$ in the Hoeffding interval. The combined set covers all propensities with probability at least $1-\beta_N-o(1)$ by the union bound. If $V_{j,N}=0$, the numerator in \eqref{eq:ratio} is zero almost surely, so $\widehat p_j=p_j$ whenever $B_j>0$.

\paragraph{Sufficient conditions.} Define
\[
Q_{j,N}=\sum_g\pi_{gj}(1-\pi_{gj})B_g(j)^2,
\qquad
b_{j,N}=\sum_g\pi_{gj}B_g(j),
\]
and, over judges with \(V_{j,N}>0\) and \(Q_{j,N}>0\),
\begin{equation}
\kappa_{r,N}=\max_{j,g}\frac{r_{gj}^2}{V_{j,N}},
\qquad
\kappa_{B,N}=\max_{j,g}\frac{B_g(j)^2}{Q_{j,N}},
\qquad
d_N=\max_j\frac{\sqrt{Q_{j,N}}}{b_{j,N}}.
\label{eq:primitivelev}
\end{equation}
Let \(x_N=1+\log(2J/\beta_N^S)\).
Judges with $V_{j,N}=0$ or $Q_{j,N}=0$ use the Hoeffding interval.

\begin{proposition}[Sufficient conditions for the studentized band]\label{prop:primitiveband}
Suppose \(0<\pi_{gj}<1\) on every eligible judge--cluster pair, assignments are independent across clusters, and \(0\le A_g(j)\le B_g(j)\le |C_g|\).  If
\begin{align}
 z_N^3\sqrt{\kappa_{r,N}}&\longrightarrow0,\label{eq:prim1}\\
 z_N^3d_N&\longrightarrow0,\label{eq:prim2}\\
 \kappa_{B,N}x_N&\longrightarrow0,\label{eq:prim3}
\end{align}
then Assumption~\ref{as:md} holds for the positive-variance judges.  Consequently the combined set has coverage at least \(1-\beta_N-o(1)\).
\end{proposition}

\begin{proof}
All probabilities below are conditional on \(\cF_N\).  First,
\[
E X_{gj}=0,\qquad
\sum_gE X_{gj}^2=V_{j,N}.
\]
Since \(|R_{gj}-\pi_{gj}|\le1\),
\[
\sum_gE|X_{gj}|^3
\le \max_g|r_{gj}|\sum_gE X_{gj}^2,
\]
and therefore
\[
\rho_N\le\sqrt{\kappa_{r,N}}.
\]
Condition~\eqref{eq:prim1} gives the first part of \eqref{eq:md}.  By the \(\delta=1\) case of the self-normalized Cram\'er moderate-deviation theorem of \citet{jsw2003}, uniformly in \(j\) and for \(0\le x\le z_N\),
\[
P\!\left(\sum_gX_{gj}\ge x\sqrt{V^{SN}_{j,N}}\right)
=
\{1-\Phi(x)\}\{1+o(1)\},
\]
and the same statement holds after replacing \(X_{gj}\) by \(-X_{gj}\).

It remains to verify the feasible studentizer.  At the true propensity set
\[
\widehat V^0_{j,N}=\sum_gR_{gj}(1-\pi_{gj})r_{gj}^2.
\]
The exact identity
\begin{equation}
\widehat V^0_{j,N}-V^{SN}_{j,N}
=\sum_g\pi_{gj}(R_{gj}-\pi_{gj})r_{gj}^2
\label{eq:vexactdiff}
\end{equation}
holds term by term.  Moreover,
\[
V^{SN}_{j,N}-V_{j,N}
=
\sum_g\big\{(R_{gj}-\pi_{gj})^2-\pi_{gj}(1-\pi_{gj})\big\}r_{gj}^2.
\]
For either centered sum, every summand is bounded in absolute value by
\(\kappa_{r,N}V_{j,N}\), and the sum of its variances is at most
\(\kappa_{r,N}V_{j,N}^2\).  Bernstein's inequality therefore implies, uniformly over judges,
\[
\max_j\left|
\frac{\widehat V^0_{j,N}}{V_{j,N}}-1
\right|
+
\max_j\left|
\frac{V^{SN}_{j,N}}{V_{j,N}}-1
\right|
=O_p\!\left(\sqrt{\kappa_{r,N}x_N}+\kappa_{r,N}x_N\right).
\tag{V1}
\label{eq:vrates}
\]
To make the Bernstein bounds hold for all judges with probability tending to one, apply them with $a_Nx_N$ in place of $x_N$, where $a_N\to\infty$ slowly enough that the products in \eqref{eq:prim1}--\eqref{eq:prim3} still tend to zero. The same choice is used below.

For the random denominator,
\[
B_j-b_{j,N}=\sum_g(R_{gj}-\pi_{gj})B_g(j),
\qquad
\V(B_j\mid\cF_N)=Q_{j,N}.
\]
Bernstein's inequality gives
\begin{equation}
\max_j\left|\frac{B_j}{b_{j,N}}-1\right|
=O_p\!\left(
 d_N\sqrt{x_N}+d_N\sqrt{\kappa_{B,N}}\,x_N
\right)=o_p(1).
\label{eq:denrate}
\end{equation}
Likewise, for
\(\widehat Q_{j,N}=\sum_gR_{gj}(1-\pi_{gj})B_g(j)^2\),
\begin{equation}
\max_j\left|\frac{\widehat Q_{j,N}}{Q_{j,N}}-1\right|
=O_p\!\left(\sqrt{\kappa_{B,N}x_N}+\kappa_{B,N}x_N\right)=o_p(1).
\label{eq:qrate}
\end{equation}
Conditions~\eqref{eq:prim2}--\eqref{eq:prim3} imply the last equalities.

Next let \(\delta_j=\widehat p_j-p_j\).  A Bernstein bound for \(\sum_gX_{gj}\), together with \eqref{eq:denrate}, yields
\[
\max_j\frac{|\delta_j|b_{j,N}}{\sqrt{V_{j,N}}}
=O_p(\sqrt{x_N}).
\tag{V2}
\label{eq:deltarate}
\]
Expanding the feasible variance estimator around the true propensity gives the exact identity
\begin{align*}
\widehat V_{j,N}(\widehat p_j)-\widehat V^0_{j,N}
&=-2\delta_j\sum_gR_{gj}(1-\pi_{gj})r_{gj}B_g(j)\\
&\quad+\delta_j^2\widehat Q_{j,N}.
\end{align*}
By Cauchy--Schwarz,
\[
\left|\sum_gR_{gj}(1-\pi_{gj})r_{gj}B_g(j)\right|
\le\sqrt{\widehat V^0_{j,N}\widehat Q_{j,N}}.
\]
Combining \eqref{eq:vrates}--\eqref{eq:deltarate},
\[
\max_j
\frac{|\widehat V_{j,N}(\widehat p_j)-\widehat V^0_{j,N}|}{V_{j,N}}
=O_p\!\left(\sqrt{x_N}\,d_N+x_Nd_N^2\right).
\tag{V3}
\label{eq:plugvrate}
\]
Since \(x_N\asymp1+z_N^2\) by the standard normal Mills bounds, \eqref{eq:prim1} implies
\[
z_N^2\{\sqrt{\kappa_{r,N}x_N}+\kappa_{r,N}x_N\}\to0,
\]
and \eqref{eq:prim2} implies
\[
z_N^2\{\sqrt{x_N}d_N+x_Nd_N^2\}\to0.
\]
Equations \eqref{eq:vrates} and \eqref{eq:plugvrate} therefore give
\[
z_N^2\max_j
\left|\frac{\widehat V_{j,N}}{V^{SN}_{j,N}}-1\right|\toP0,
\]
which is the second part of \eqref{eq:md}.

Finally, on any event where the last display is bounded by \(\varepsilon_N\) with
\(z_N^2\varepsilon_N\to0\), the studentized noncoverage event is contained in the two-sided inclusive self-normalized tail at \(z_N\sqrt{1-\varepsilon_N}\).  Mills' ratio implies
\[
\frac{1-\Phi\{z_N\sqrt{1-\varepsilon_N}\}}
     {1-\Phi(z_N)}\to1.
\]
The two one-sided Jing--Shao--Wang expansions and a union bound over judges therefore give total studentized noncoverage at most \(\beta_N^S+o(1)\).  Adding the failure probability \(\beta_N^H\) of the Hoeffding interval proves coverage \(1-\beta_N-o(1)\) for the combined set.
\end{proof}

The condition on $\kappa_{r,N}$ prevents one assignment draw from dominating the variation of a judge's estimate. The other two conditions control the random caseload. With about $G/J$ comparable clusters per judge, all three require many independent draws per judge, up to logarithmic factors.

\section{Calibration at known cells}\label{app:oracle}

\subsection{Cluster expansion}
Fix the true pattern. For restriction $r=(d,\mathcal Y,I_2,I_1)$ and cluster $g$ let
\[
H_{dkr,g}=\sum_{i\in C_g}h_{di}\1\{p_{Z_i}\in I_k\},\qquad Q_{kr,g}=\sum_{i\in C_g}\1\{p_{Z_i}\in I_k\},\qquad k=1,2,
\]
with $h_{1i}=D_i\1\{Y_i\in\mathcal Y\}$ and $h_{0i}=-(1-D_i)\1\{Y_i\in\mathcal Y\}$. Let $\widehat m_{dkr}=N^{-1}\sum_gH_{dkr,g}$ and $\widehat w_{kr}=N^{-1}\sum_gQ_{kr,g}$, with design means $m_{dkr,N}$ and $w_{kr,N}$. Then
\[
\nu_{N,r}=m_{d2r,N}w_{1r,N}-m_{d1r,N}w_{2r,N},\qquad
\widehat\nu_r=\widehat m_{d2r}\widehat w_{1r}-\widehat m_{d1r}\widehat w_{2r}.
\]
With common assignment probabilities these are the quantities in \eqref{eq:sharp}. I suppress $r$ where possible. Algebra gives the exact expansion
\begin{align}
N(\widehat\nu_r-\nu_{N,r})&=\sum_gS_{gr}+\mathcal R_{Nr},\label{eq:lin}\\
S_{gr}&=w_{1,N}\{H_{d2,g}-EH_{d2,g}\}+m_{d2,N}\{Q_{1,g}-EQ_{1,g}\}\notag\\
&\quad-w_{2,N}\{H_{d1,g}-EH_{d1,g}\}-m_{d1,N}\{Q_{2,g}-EQ_{2,g}\},\label{eq:directscore}\\
\mathcal R_{Nr}&=N\bigl[(\widehat m_{d2}-m_{d2,N})(\widehat w_1-w_{1,N})\notag\\
&\qquad-(\widehat m_{d1}-m_{d1,N})(\widehat w_2-w_{2,N})\bigr].\label{eq:exactproductexp}
\end{align}
Under Assumption~\ref{as:assign} the vectors $S_g=(S_{gr})_r$ are independent with mean zero, so the variance of their sum is the sum of their variances, however dependent cases are within clusters.

Let $\sigma_{Nr}^2=\sum_g\V(S_{gr}\mid\cF_N)$, $\cR_N^+=\{r\in\cR_N:\sigma_{Nr}^2>0\}$ and $p_N^+=|\cR_N^+|$. Coordinates with $\sigma_{Nr}=0$ need not be deterministic, because the quadratic term $\mathcal R_{Nr}$ remains. They receive a p-value of one unless they are identically zero. Define the leverage
\[
\ell_N=\max_{g,\,r\in\cR_N^+}\left\|S_{gr}/\sigma_{Nr}\right\|_{\infty},\qquad
\bar B_N=\max\{1,\sqrt G\,\ell_N\},
\]
\[
\Delta_N^{\rm HD}=\left\{\frac{\bar B_N^2\log^5(p_N^+G\vee3)}{G}\right\}^{1/4}.
\]

\subsection{Gaussian approximation}

\begin{theorem}[Approximation at known cells]\label{thm:oracle}
Suppose Assumption~\ref{as:assign} holds, $p_N^+\ge1$, $\Delta_N^{\rm HD}\to0$, and
\begin{equation}\label{eq:rem}
\max_{r\in\cR_N^+}|\mathcal R_{Nr}|/\sigma_{Nr}=o_p\{(\log(p_N^+\vee2))^{-1/2}\}.
\end{equation}
Conditional on $\cF_N$, the distribution function of
\[
T_N^{\mathrm{or},0}=\max_{r\in\cR_N^+}N(\widehat\nu_r-\nu_{N,r})/\sigma_{Nr}
\]
is uniformly approximated by that of the maximum of a centered Gaussian vector with the covariance matrix of $(\sum_gS_{gr}/\sigma_{Nr})_{r\in\cR_N^+}$. Let $\bar S_r=G^{-1}\sum_gS_{gr}$ and let $e_g$ be independent standard normal variables. Given the data, the distribution of $\max_r\sum_ge_g(S_{gr}-\bar S_r)/\sigma_{Nr}$ has the same approximation, in probability. Both statements hold uniformly over classes of designs on which the conditions hold uniformly.
\end{theorem}
\begin{proof}
Condition on $\cF_N$ throughout. For each active restriction define
\[
X_{gr}=\sqrt G\,S_{gr}/\sigma_{Nr}.
\]
The vectors $X_g$ are independent and centered by Assumption~\ref{as:assign}, and for every $r\in\cR_N^+$,
\[
G^{-1}\sum_gE X_{gr}^2=1.
\]
Moreover $|X_{gr}|\le\bar B_N$. Set $B_N^\dagger=\max\{1,\bar B_N/\log2\}$. Then
\[
E\exp\{|X_{gr}|/B_N^\dagger\}\le2,
\qquad
G^{-1}\sum_gE X_{gr}^4
\le \bar B_N^2G^{-1}\sum_gE X_{gr}^2
\le (B_N^\dagger)^2.
\]
Thus Conditions E and M of \citet{cckk2022oa} hold with $b_1=b_2=1$ and envelope $B_N^\dagger$, fixed conditional on the schedule. Apply Theorem 2.1 of that paper with sample size $G$ and dimension $p_N^+$. For $p_N^+=1$ duplicate the sole coordinate, leaving the maximum and all bounds unchanged up to constants. The resulting hyperrectangle error is
\[
O\!\left[\left\{\frac{(B_N^\dagger)^2\log^5(p_N^+G\vee3)}{G}\right\}^{1/4}\right]
=O(\Delta_N^{\rm HD})=o(1).
\]
A lower orthant is a hyperrectangle, which gives the approximation for the linear maximum. For the Gaussian multiplier comparison let $L_N=\log(p_N^+G\vee3)$, $\overline X=G^{-1}\sum_gX_g$, $\Sigma=G^{-1}\sum_g E(X_gX_g')$, and $\widehat\Sigma=G^{-1}\sum_g(X_g-\overline X)(X_g-\overline X)'$. Conditional on the oracle array the multiplier vector is exactly $N(0,\widehat\Sigma)$. For each pair $r,s$, $G^{-1}\sum_g E(X_{gr}^2X_{gs}^2)\le\bar B_N^2$ and the centered products are bounded by $2\bar B_N^2$. Bernstein's inequality and a union bound over all pairs give a covariance error of order $O_p(\bar B_N\sqrt{L_N/G}+\bar B_N^2 L_N/G)$ before empirical centering. The centering error is at most $\max_r|\overline X_r|^2=O_p(L_N/G+\bar B_N^2 L_N^2/G^2)$ by another Bernstein bound. Consequently $\|\widehat\Sigma-\Sigma\|_{\max}L_N^2=o_p(1)$ under $\bar B_N^2 L_N^5/G\to0$, where $\|\cdot\|_{\max}$ is the largest absolute matrix entry. Proposition 2.1 of \citet{cckk2022oa} applies because the target marginal variances are one, even if its correlation matrix is singular. Its Gaussian comparison bound is $O_p(\{\|\widehat\Sigma-\Sigma\|_{\max}L_N^2\}^{1/2})=O_p(\Delta_N^{\rm HD})$. The comparison holds uniformly over lower orthants, and hence for maxima over deterministic subsets. When $p_N^+=1$, duplicate the coordinate to apply the same inequality. The approximation therefore holds in probability, conditional on the schedule.

It remains to transfer from the linear score to $T_N^{\mathrm{or},0}$. Put
\[
\eta_N=\max_{r\in\cR_N^+}|\mathcal R_{Nr}|/\sigma_{Nr}.
\]
Equation~\eqref{eq:lin} implies that the two maxima differ by at most $\eta_N$. By \eqref{eq:rem}, choose a deterministic $\epsilon_N\downarrow0$ such that $P(\eta_N\sqrt{\log(p_N^+\vee2)}>\epsilon_N\mid\cF_N)=o(1)$ (uniformly, if the remainder condition is uniform). Let $a_N=\epsilon_N/\sqrt{\log(p_N^+\vee2)}$ and let $M_N$ be the maximum of the target Gaussian vector. Sandwiching the two distribution functions at thresholds $t\pm a_N$ bounds their difference by the linear Gaussian approximation error plus the exceptional probability and
\[
 \sup_t P(t-a_N<M_N\le t+a_N\mid\cF_N)
 \le C a_N\sqrt{\log(p_N^+\vee2)}=o(1).
\]
Here the Gaussian anti-concentration inequality uses unit marginal variances and does not require nonsingularity. The triangle inequality now transfers the multiplier approximation to the centered oracle statistic. The rate $\Delta_N^{\rm HD}$ applies to the linear part only. The restriction to $\cR_N^+$ matters. When $\sigma_{Nr}=0$, the quadratic remainder in \eqref{eq:exactproductexp} can be the leading random term, and the first-order Gaussian argument fails.
\end{proof}

If clusters are bounded, $\sigma_{Nr}^2/G$ is bounded away from zero, and the two cells of each restriction have exposure bounded away from zero, then $\ell_N=O(G^{-1/2})$ and the rate condition reduces to $\log^5(p_N^+G)/G\to0$.

\subsection{The baseline Bonferroni p-value}\label{app:bonf}

The infeasible score $S_g$ is centered at its design mean. Let $A_g=S_g+\mu_g$ be the corresponding score without centering, where $\mu_g=E[A_g\mid\cF_N]$. Subtracting the same constant from every cluster changes neither $S_g$ nor any statistic below that centers across clusters, so I take $\sum_g\mu_g=0$. The individual means need not vanish, and
\begin{equation}\label{eq:secondmoment}
\sum_gE[A_gA_g'\mid\cF_N]=\sum_g\V(A_g\mid\cF_N)+\sum_g\mu_g\mu_g' .
\end{equation}
The usual sum of squared scores therefore estimates a quantity at least as large as the variance. For a one-sided test of $\nu_{N,r}\le0$ at levels below one half this is conservative. The convention
\[
p^\dagger(T)=1-\Phi(T)\ \text{ if }T>0,\qquad p^\dagger(T)=1\ \text{ if }T\le0
\]
extends the property to all levels. If $T\sim N(\mu,\lambda^2)$ with $\mu\le0$ and $0<\lambda\le1$, then $P\{p^\dagger(T)\le u\}=P\{T\ge z_{1-u}\}\le u$ for $u<1/2$, and $P\{p^\dagger(T)\le u\}=P(T>0)\le1/2\le u$ for $1/2\le u<1$.

\begin{proposition}[Bonferroni p-value]\label{prop:bonf}
Let $\mathcal I_N$ be a family of restrictions that is fixed given $\cF_N$, let $K=|\mathcal I_N|$, and let $\pi_{Nr}$ be a p-value for restriction $r\in\mathcal I_N$, equal to one if no calibration is justified. For $K\ge1$, suppose a deterministic $\varepsilon_N\downarrow0$ satisfies, uniformly over null designs and restrictions,
\begin{equation}
\sup_{0\le u\le1/K}[P\{\pi_{Nr}\le u\}-u]_+\le\varepsilon_N,
\qquad K\varepsilon_N\to0.
\label{eq:bonftail}
\end{equation}
Then $\pi_N^{\rm Bonf}=\min\{1,K\min_{r\in\mathcal I_N}\pi_{Nr}\}$ is uniformly asymptotically super-uniform, with value one for $K=0$.
\end{proposition}
\begin{proof}
For $K=0$, the p-value is one. For $K\ge1$ and $0\le t<1$, truncation at one gives
\[
 P\{\pi_N^{\rm Bonf}\le t\}=P\{\min_{r\in\mathcal I_N}\pi_{Nr}\le t/K\}
 \le\sum_{r\in\mathcal I_N}P\{\pi_{Nr}\le t/K\}\le t+K\varepsilon_N.
\]
At $t=1$ there is nothing to show. The error is $o(1)$ uniformly by \eqref{eq:bonftail}, and independence is not used.
\end{proof}

For fixed $K$ condition \eqref{eq:bonftail} follows from a central limit theorem and the convention above. For growing $K$ it requires accuracy in the tail, for which a uniform relative error in the normal approximation at the relevant thresholds suffices.

\begin{proposition}[Counting only active restrictions]\label{prop:patternactive}
Let $\cR(m)$ be the restrictions that are not identically zero under pattern $m$. If the true pattern is fixed given $\cF_N$ and \eqref{eq:bonftail} holds for the family $\cR(m_N^0)$, then the p-value \eqref{eq:bonfpattern} at the true pattern is uniformly asymptotically super-uniform.
\end{proposition}
\begin{proof}
A restriction outside $\cR(m_N^0)$ has sample contrast identically zero: both terms of $\widehat\nu_r$ vanish if a cell is empty, and they are equal if the two cells contain the same judges. The remaining family is deterministic given $\cF_N$, and Proposition~\ref{prop:bonf} applies to it.
\end{proof}

The active family has to be fixed. To see this, let $\mathcal U$ be uniform on $[0,1]$ and consider the valid p-values $\mathcal U$ and $1-\mathcal U$. A rule that keeps the smaller one and counts a single test rejects with probability $2\alpha$. In the judge design the true pattern depends only on the propensities and is therefore fixed. In designs where it depends on the assignment, the full count $|\cR_N|$ should be used.

\begin{proposition}[Consistency of projection]\label{prop:projectedpower}
Fix $0<\beta<\alpha<1$ and $K_N=\max\{1,|\cR_N|\}$. Let $T_{r}(m)$ be the studentized statistic of restriction $r$ under pattern $m$ and $\tau_r(m)$ a deterministic signal. Suppose $\cM_N$ is nonempty with probability approaching one and there is a deterministic $d_N\to\infty$ such that, with probability approaching one, every $m\in\cM_N$ has a restriction $r\in\cR(m)$ with
\[
\tau_r(m)\ge z_{1-(\alpha-\beta)/K_N}+2d_N\quad\text{and}\quad |T_r(m)-\tau_r(m)|\le d_N .
\]
Then the projected Bonferroni test rejects with probability approaching one.
\end{proposition}
\begin{proof}
On the stated event $T_r(m)\ge z_{1-(\alpha-\beta)/K_N}+d_N$, which is positive for large $N$. The p-value of that restriction is at most $(\alpha-\beta)/K_N$, and $\widehat\pi_N(m)\le\alpha-\beta$ for every attainable pattern. Adding $\beta$ gives a projected p-value of at most $\alpha$.
\end{proof}

\clearpage
\setcounter{section}{0}\renewcommand{\thesection}{S\arabic{section}}
\section{Further results on boundaries}\label{app:further}

\subsection{How many cases are needed to classify a judge}\label{app:classification}

Consider independent Bernoulli observations with success probability $1/2-\Delta$ or $1/2+\Delta$ for a known $\Delta\in(0,1/2)$. Let $K$ be the number of successes in $n$ observations. Among randomized classifiers, the smallest possible value of the larger error probability is
\[
R_n(\Delta)=P\{K>n/2\}+\tfrac12P\{K=n/2\},\qquad K\sim\operatorname{Bin}(n,1/2-\Delta).
\]
Indeed, the likelihood ratio is increasing in $K$ and equals one at $K=n/2$. The rule that chooses the larger probability when $K>n/2$ and flips a fair coin at equality minimizes the average error. By symmetry its two error probabilities are equal, so it also minimizes the larger one. The risk does not increase with $n$, because an observation can be ignored. Evaluating the binomial tail gives $R_{27054}(.005)>.05>R_{27055}(.005)$, which is the figure quoted in the text.

\subsection{Classification in a finite population}

Proposition~\ref{prop:minimax} concerns independent draws. The next result is the analogue when a judge sees a random sample of a fixed population.

\begin{proposition}[Classification from a finite population]\label{prop:hypergeomOA}
Fix $c\in(0,1)$, $h>0$, and $f\in(0,1)$. Let $B_N=\lfloor fN\rfloor$ and
\[
M_{N,-}=\left\lfloor N\left(c-\frac{h}{\sqrt{B_N}}\right)\right\rfloor,
\quad
M_{N,+}=\left\lceil N\left(c+\frac{h}{\sqrt{B_N}}\right)\right\rceil,
\quad p_{N,\pm}=M_{N,\pm}/N.
\]
Let $P_-$ and $P_+$ denote the distributions of
\[
K_N\sim\mathrm{Hypergeom}(N,M_{N,-},B_N)
\quad\text{and}\quad
K_N\sim\mathrm{Hypergeom}(N,M_{N,+},B_N).
\]
If the task is to classify whether $p<c$ or $p\ge c$, every classifier $\widehat g_N(K_N)$ satisfies
\[
\liminf_N\max\{P_-(\widehat g_N=1),P_+(\widehat g_N=0)\}
\ge\Phi\!\left[-\frac{h}{\sqrt{c(1-c)(1-f)}}\right],
\]
and $\1\{K_N/B_N\ge c\}$ attains the bound.
\end{proposition}
\begin{proof}
The floor and ceiling put the local alternatives on the actual integer support and give $p_{N,\pm}=c\pm h/\sqrt{B_N}+O(N^{-1})$. The hypergeometric family has a monotone likelihood ratio in $K_N$, so the equal-prior Bayes rule is a threshold rule; its crossing is $B_Nc+o(\sqrt{B_N})$. To see this, write $M$ for the integer population success count and $k=B_Nc+x\sqrt{B_N}+O(1)$ for fixed $x$. The derivative in $M$ of the log hypergeometric mass, using gamma functions to interpolate, is $\log\{M/(M-k)\}-\log\{(N-M)/(N-M-B_N+k)\}+O(N^{-1})$. For $M=N(c+t/\sqrt{B_N})$ with $t$ in the bounded interpolation interval, put $f_N=B_N/N$. Expanding the two logarithms about $k/M=f_N$ and $(B_N-k)/(N-M)=f_N$ gives, uniformly in $t$,
\[
 \partial_M\log P_M(K_N=k)
 =\frac{f_N(x-t)}{\sqrt{B_N}\,c(1-c)(1-f_N)}+O(N^{-1}).
\]
The bound is uniform because $c$ and $f$ are fixed interior points. Integrate using $dM=N\,dt/\sqrt{B_N}$ and endpoints $t=\pm h+O(\sqrt{B_N}/N)$. The integrated remainder is $O(B_N^{-1/2})$, and the integral of $x-t$ tends to $2hx$. The log likelihood ratio thus converges to $2hx/[c(1-c)(1-f)]$. Its sign at any fixed nonzero $x$ and monotonicity locate the crossing. The finite-population CLT gives
\[
\frac{K_N-B_Np_{N,\pm}}
{\sqrt{B_Np_{N,\pm}(1-p_{N,\pm})(N-B_N)/(N-1)}}\Rightarrow N(0,1).
\]
Thus the standardized threshold under $p_{N,+}$ tends to $-h/\sqrt{c(1-c)(1-f)}$, with the symmetric limit under $p_{N,-}$. The equal-prior Bayes error supplies the lower bound, and the threshold at $B_Nc$ differs from the Bayes crossing by $o(\sqrt{B_N})$ and attains the same limit. See \citet{liding2017} for finite-population CLTs of this type. 
\end{proof}

\subsection{Plug-in errors can go either way}\label{app:twosign}

The following example shows that plug-in inference can reject too often or too rarely, depending on the slope of the outcome share near the boundary. Consider two judges with samples of size $n$ and equal weights, and a boundary $b\in(0,1)$. Let $p_A=b+hs_p/\sqrt n$ and $p_B=b-hs_p/\sqrt n$ for fixed $h,s_p>0$. Let $F(p)$ be the probability that a case is treated with a positive outcome when the propensity is $p$. Suppose $F$ is nondecreasing, so the null holds, and differentiable at $b$. Put $\bar\pi=F(b)/b$. Let $\widehat F_A$ and $\widehat F_B$ be the sample analogues of $F(p_A)$ and $F(p_B)$.

\begin{proposition}[Sign of the distortion]\label{prop:localsign}
Suppose that, for $j\in\{A,B\}$,
\[
\sqrt n(\widehat p_j-p_j)=s_p\upsilon_j+o_p(1),\qquad
\sqrt n\{\widehat F_j-F(p_j)\}=\bar\pi s_p\upsilon_j+\iota_j+o_p(1),
\]
where $\upsilon_A,\upsilon_B$ are independent standard normal and $E(\iota_j\mid\upsilon_A,\upsilon_B)=0$. Let $\mathcal W=\{\upsilon_A<-h,\ \upsilon_B>h\}$ be the event that both judges are misclassified. Given $(\upsilon_A,\upsilon_B)$, the limiting grouped contrast with reversed cells has conditional mean proportional to
\[
2hs_pF'(b)+\bar\pi s_p(\upsilon_A-\upsilon_B).
\]
It is nonpositive on $\mathcal W$ if $F'(b)\le\bar\pi$. If $F'(b)>\bar\pi$ it is positive on a subset of $\mathcal W$ with positive probability.
\end{proposition}
\begin{proof}
On $\mathcal W$ the estimated lower cell contains $A$ and the estimated upper cell contains $B$, so the sample contrast is a positive multiple of $\widehat F_A-\widehat F_B$. Differentiability gives $\sqrt n\{F(p_A)-F(p_B)\}\to2hs_pF'(b)$. Adding the expansions and using the mean-zero property of $\iota_j$ gives the display. On $\mathcal W$, $\upsilon_A-\upsilon_B<-2h$, so the display is at most $2hs_p\{F'(b)-\bar\pi\}$, which is nonpositive if $F'(b)\le\bar\pi$. If $F'(b)>\bar\pi$, the display is positive for $\upsilon_A$ slightly below $-h$ and $\upsilon_B$ slightly above $h$, and such pairs have positive probability.
\end{proof}

The expansion holds for threshold-crossing treatment by the joint central limit theorem, because $\Cov(D\1\{Y\in\mathcal Y\},D)/\V(D)=F(b)/b$ at propensity $b$. The function $F(p)=p^2$ satisfies $F'(b)>\bar\pi$. Table~\ref{tab:sign} reports a simulation with $b=1/2$, $s_p=1/2$ and $n=2{,}000$. In the steep design, where $F$ rises quickly near the boundary, the plug-in test over-rejects for $h>0$. It under-rejects in the flat design, and in both designs at $h=0$.

\begin{table}[htbp]\centering\small
\caption{Plug-in distortion near a boundary under the null, nominal level .05}\label{tab:sign}
\begin{tabular}{lrrrrrr}\toprule
& \multicolumn{3}{c}{Steep} & \multicolumn{3}{c}{Flat}\\\cmidrule(lr){2-4}\cmidrule(l){5-7}
$h$ & Known & Plug-in & $P(\mathcal W)$ & Known & Plug-in & $P(\mathcal W)$\\\midrule
0.00 & .050 & .006 & .237 & .048 & .006 & .241\\
0.25 & .022 & .045 & .154 & .027 & .005 & .150\\
0.50 & .020 & .089 & .086 & .019 & .006 & .088\\
0.75 & .014 & .052 & .046 & .015 & .006 & .047\\
1.00 & .011 & .029 & .024 & .010 & .005 & .023\\
1.50 & .001 & .005 & .004 & .007 & .005 & .004\\\bottomrule
\end{tabular}
\par\smallskip\begin{minipage}{.9\textwidth}\footnotesize Notes: 10{,}000 draws per entry. Treatment is $D=\1\{V\le p_Z\}$ with $V$ uniform on $[0,1]$, so monotonicity holds. In the steep design treated outcomes are positive for $V\in(.49,.51]$. In the flat design the success rate is constant near the boundary. ``Known'' uses the true cells. Monte Carlo standard errors are below .0032.\end{minipage}
\end{table}

\subsection{Smoothing the cells}

Replacing the indicator of a cell by a smooth weight $K\{(b-V)/h\}$ does not remove the problem. Suppose a judge's propensity equals the boundary $b$, no other judge lies within $h_0$ of it, and $K$ equals the indicator outside $[b-h,b+h]$ with $K(0)=K_0\in(0,1)$. Then for every $h<h_0$ the smoothed contrast differs from the true one by $(K_0-1)$ times that judge's contribution, however small $h$ is.

\subsection{Grid resolution}\label{app:grid}

For an integer $Q\ge1$ let $\cB(Q)=\{a/k:\ 1\le k\le Q,\ 0\le a\le k\}$ be the set of endpoints of the cells $[a/k,(a+1)/k]$ with $k\le Q$.

\begin{proposition}[Grid resolution]\label{prop:gridfrontier}
\textup{(i)} $\sup_{p\in[0,1]}\operatorname{dist}\{p,\cB(Q)\}=1/(2Q)$. Hence $[x-u,x+u]$ intersects $\cB(Q)$ for every $x\in[0,1]$ and $u\ge1/(2Q)$. \textup{(ii)} For intervals $C_j\subset[0,1]$ and weights $\pi_j\ge0$, $\sum_j\pi_j\1\{C_j\cap\cB(Q)\ne\varnothing\}$ is nondecreasing in $Q$. \textup{(iii)} With Euler's totient function $\varphi$, $|\cB(Q)|=1+\sum_{k=1}^Q\varphi(k)=3Q^2/\pi^2+O(Q\log Q)$. If $0<u\le1/(2Q^2)$, the set of points of $[0,1]$ within $u$ of $\cB(Q)$ has Lebesgue measure $2u\{|\cB(Q)|-1\}$.
\end{proposition}
\begin{proof}
(i) For $p\in[0,1]$ let $a$ be an integer in $\{0,\ldots,Q\}$ nearest to $Qp$. Then $|p-a/Q|\le1/(2Q)$. The smallest positive element of $\cB(Q)$ is $1/Q$, so $p=1/(2Q)$ is at distance exactly $1/(2Q)$. (ii) $\cB(Q)\subseteq\cB(Q+1)$. (iii) The elements of $\cB(Q)$ are the Farey fractions of order $Q$, and the asymptotic formula is classical \citep{hardywright2008}. Adjacent fractions $a/k<a'/k'$ in lowest terms satisfy $a'k-ak'=1$, so their distance $1/(kk')$ is at least $1/Q^2$. The neighborhoods do not overlap for $u\le1/(2Q^2)$. The two at zero and one have length $u$ inside $[0,1]$ and the others have length $2u$.
\end{proof}

A judge whose confidence interval does not meet an endpoint is resolved. The converse is not true, since a closed interval can touch an endpoint at its own end. If judges have a bounded density, part (iii) implies that the expected exposure within $u$ of a boundary is $O(Q^2u)$.

\subsection{Intermediate numbers of judges}\label{app:support}

The next result shows that a density approximation can fail even when the number of judges diverges.

\begin{proposition}[Two limits at a fixed boundary]\label{prop:criticalphase}
Let $r_N=N^{-1/2}$, $J=\lfloor\kappa\sqrt N\rfloor$ for a fixed non-integer $\kappa>0$, $p_j=(j-1/2)/J$ and $\pi_j=1/J$. Fix an interior boundary $e$ and suppose that judges within a fixed distance of $e$ move by $+r_N$. Let $\mathcal K_N=(Jr_N)^{-1}\sum_j[\1\{p_j+r_N\ge e\}-\1\{p_j\ge e\}]$ and write $\{x\}$ for the fractional part of $x$. Let $\delta=\kappa-\lfloor\kappa\rfloor$. Along any subsequence with $\{Je+1/2\}\to\gamma\in(0,1)$, $\gamma\ne\delta$,
\[
\mathcal K_N\to\kappa^{-1}\bigl(\lfloor\kappa\rfloor+\1\{\gamma<\delta\}\bigr).
\]
For $e=1/3$ and $\kappa=7/5$ the limit is $10/7$ along $J\equiv2\pmod3$ and $5/7$ along $J\equiv0\pmod3$. Both occur infinitely often.
\end{proposition}
\begin{proof}
Put $x_N=Je+1/2$ and $\ell_N=Jr_N\to\kappa$. The judges that cross are those with $x_N-\ell_N\le j<x_N$, and their number is $\lceil x_N\rceil-\lceil x_N-\ell_N\rceil$. Write $x_N=n+\{x_N\}$ with $n$ an integer. If $\{x_N\}\to\gamma\in(0,1)\setminus\{\delta\}$, this number equals $\lfloor\kappa\rfloor+\1\{\gamma<\delta\}$ for large $N$. Division by $\ell_N$ gives the limit. For $e=1/3$ the fractional part of $J/3+1/2$ is $1/2$, $5/6$ or $1/6$ when $J$ is congruent to $0$, $1$ or $2$ modulo $3$. Here $\delta=2/5$ and $\lfloor\kappa\rfloor=1$. As $N$ increases, $\lfloor\kappa\sqrt N\rfloor$ eventually takes every large integer value.
\end{proof}

The smooth case requires $Jr_N\to\infty$. With equal caseloads every judge within $r_N$ of the boundary contributes mass $1/(Jr_N)$ to $\Lambda_{N,e}$. If $Jr_N$ is bounded along a subsequence, this mass does not vanish, and any nonzero limit of $\Lambda_{N,e}$ has atoms. The condition that $\Lambda_e$ gives no mass to $\{u=0\}\cup\{u+v=0\}$ cannot be dropped either. Let one judge have exposure $r_N$, velocity one, and propensity $e+r_N(-1+\epsilon_N)$ or $e+r_N(-1-\epsilon_N)$ with $\epsilon_N\downarrow0$. The two limiting measures coincide, but the judge crosses in the first case only.

Table~\ref{tab:supportdensitymc} reports a simulation. The tested cell is $[.0517,.5513]$ and judge $j$ has propensity $p_j+\theta p_j(1-p_j)$ with $\widehat\theta=\mathcal Z/\sqrt N$ and $\mathcal Z$ standard normal. The columns compare a test that ignores the first stage, a bootstrap that re-estimates the cells, a correction based on the density of judges at the endpoints, and an infeasible test that uses the exact local distribution. The density correction works with many judges and fails in the intermediate design. At exact contact neither of the two standard procedures is valid.

\begin{table}[htbp]\centering\small
\caption{Number of judges and null rejection, nominal level .05}\label{tab:supportdensitymc}
\begin{tabular}{rlrrrrr}\toprule
$N$ & Design & $J/\sqrt N$ & Ignored & Bootstrap & Density & Exact\\\midrule
1000 & few judges & .190 & .052 & .048 & .033 & .046\\
1000 & intermediate & 1.012 & .187 & .056 & .146 & .047\\
1000 & many judges & 5.629 & .075 & .054 & .056 & .052\\
1000 & contact & .253 & .525 & .162 & -- & .047\\\addlinespace
4000 & few judges & .126 & .047 & .033 & .034 & .042\\
4000 & intermediate & .996 & .130 & .039 & .111 & .048\\
4000 & many judges & 7.953 & .072 & .049 & .052 & .047\\
4000 & contact & .126 & .535 & .171 & -- & .055\\\addlinespace
16000 & few judges & .087 & .050 & .049 & .034 & .050\\
16000 & intermediate & .996 & .448 & .278 & .394 & .053\\
16000 & many judges & 11.250 & .065 & .047 & .046 & .044\\
16000 & contact & .063 & .533 & .170 & -- & .052\\\bottomrule
\end{tabular}
\par\smallskip\begin{minipage}{.93\textwidth}\footnotesize Notes: 5{,}000 draws per entry. The number of judges grows as $N^{1/4}$, $N^{1/2}$ and $N^{3/4}$ in the first three designs. The contact design has eight judges, one of them exactly at the upper endpoint. The density correction is not defined at contact. In the intermediate design rejection is not monotone in $N$ because the position of the boundary between two judges changes, as in Proposition~\ref{prop:criticalphase}.\end{minipage}
\end{table}

\section{Covariates and transformed outcomes}\label{app:jointpartition}

\subsection{Attainable patterns}

Let $\Lambda:\R\to(0,1)$ be continuous, strictly increasing and onto, as for logit or probit, and write
\[
\eta=(\theta',\gamma_0',\gamma_1')',\qquad P_i(\eta)=\Lambda(a_i'\eta),\qquad \widetilde Y_i(\eta)=Y_i-s_i'\eta .
\]
The vector $a_i$ contains the regressors of the propensity index in the positions of $\theta$. The vector $s_i$ contains $(1-D_i)X_i$ and $D_iX_i$ in the positions of $\gamma_0$ and $\gamma_1$. Let $d_\eta$ be the dimension of $\eta$.

\begin{proposition}[Attainable patterns inside an ellipsoid]\label{prop:jointarrangement}
Let $\mathcal E=\{\eta:(\eta-\widehat\eta)'\widehat V^{-1}(\eta-\widehat\eta)\le c^2\}$ with $c\ge0$ and $\widehat V$ positive definite.
\begin{enumerate}[label=\textup{(\roman*)},leftmargin=2.4em]
\item The image of $\mathcal E$ under $P_i$ is $[\Lambda(a_i'\widehat\eta-c(a_i'\widehat Va_i)^{1/2}),\ \Lambda(a_i'\widehat\eta+c(a_i'\widehat Va_i)^{1/2})]$, and its image under $\widetilde Y_i$ is $[Y_i-s_i'\widehat\eta\pm c(s_i'\widehat Vs_i)^{1/2}]$.
\item Every interior propensity endpoint $b$ and every outcome endpoint $y$ defines an affine equation, $a_i'\eta=\Lambda^{-1}(b)$ or $s_i'\eta=Y_i-y$. Let $\mathcal H$ be the number of distinct hyperplanes among them that meet $\mathcal E$. The vector of all propensity and outcome memberships is constant on the relative interior of each face of the arrangement they form.
\item The number of faces is at most $\sum_{k=0}^{d_\eta}\binom{\mathcal H}{d_\eta-k}\sum_{j=0}^k\binom{\mathcal H-d_\eta+k}{j}$, with undefined binomial coefficients equal to zero. This is $O((1+\mathcal H)^{d_\eta})$ for fixed $d_\eta$.
\end{enumerate}
\end{proposition}
\begin{proof}
(i) Write $x=\eta-\widehat\eta$. For any vector $a$, the Cauchy--Schwarz inequality gives $|a'x|=|(\widehat V^{1/2}a)'(\widehat V^{-1/2}x)|\le c(a'\widehat Va)^{1/2}$ on $\mathcal E$. If $a\ne0$, the bounds are attained at $x=\pm c\widehat Va/(a'\widehat Va)^{1/2}$. If $a=0$ the image is a point. Since $\mathcal E$ is convex, the image under $a'\eta$ is the whole interval. Apply $\Lambda$, or subtract from $Y_i$.

(ii) On the relative interior of a face, the sign of each affine form, negative, zero or positive, is constant. These signs determine all memberships, including those at endpoints. Forms that are identically constant have a fixed sign and need no hyperplane.

(iii) Let $R(\mathcal H,d)$ be the largest number of regions of full dimension that $\mathcal H$ hyperplanes create in $\R^d$. Adding a hyperplane creates at most as many new regions as the others cut out on it, so $R(\mathcal H,d)\le R(\mathcal H-1,d)+R(\mathcal H-1,d-1)$ with $R(0,d)=R(\mathcal H,0)=1$. Induction gives $R(\mathcal H,d)\le\sum_{j=0}^d\binom{\mathcal H}j$. The affine hull of a face of dimension $k$ is the intersection of $d-k$ of the hyperplanes with linearly independent normals. There are at most $\binom{\mathcal H}{d-k}$ ways to choose them. On this $k$-dimensional flat, the other $\mathcal H-d+k$ hyperplanes create at most $\sum_{j=0}^k\binom{\mathcal H-d+k}j$ regions. Sum over $k$. Intersecting a face with the convex set $\mathcal E$ does not split it, so restricting attention to $\mathcal E$ can only reduce the number of faces. See also \citet{zaslavsky1975}.
\end{proof}

Since all propensities and outcomes are determined by one coefficient vector, the intervals in part (i) should not be varied separately across cases. Doing so would admit patterns that no $\eta$ generates.

\begin{corollary}[Validity with generated outcomes]\label{cor:twolayer}
Theorem~\ref{thm:generalpartition} applies with $\eta_N^0$ the vector of true coefficients, $\widehat C_N$ any confidence set for it with error $\beta_N+o(1)$ uniformly, and $\cM_N$ the image of this set under the map of part \textup{(ii)}, provided the p-value at the true pattern is uniformly asymptotically super-uniform.
\end{corollary}

When outcomes are transformed, the true pattern can depend on the assignment through $D_i$. The full count $|\cR_N|$ should then be used in \eqref{eq:bonfpattern}.

\subsection{A joint confidence set}

Suppose the coefficients solve a finite system of estimating equations. Let $\zeta_N^0\in\R^{q_\zeta}$ collect all coefficients of the first stage, and let $\eta_N^0=L\zeta_N^0$ for a fixed matrix $L$ of full row rank. Write $U_{g,N}(\zeta)$ for the estimating function of cluster $g$ and define
\[
 \mu_{g,N}=E\{U_{g,N}(\zeta_N^0)\mid\cF_N\},\qquad
 \widetilde U_{g,N}=U_{g,N}(\zeta_N^0)-\mu_{g,N},
\]
\[
 A_{\zeta,N}
 =-\frac1N\sum_gE\{\partial_\zeta U_{g,N}(\zeta_N^0)\mid\cF_N\},
\]
\[
 B^c_{\zeta,N}
 =\frac{G}{N^2}\sum_gE(\widetilde U_{g,N}\widetilde U_{g,N}'\mid\cF_N),\qquad
 B^m_{\zeta,N}
 =\frac{G}{N^2}\sum_gE\{U_{g,N}(\zeta_N^0)U_{g,N}(\zeta_N^0)'\mid\cF_N\}.
\]
The superscripts distinguish the centered covariance from the raw second moment. Since $\zeta_N^0$ solves the aggregate equation, $\sum_g\mu_{g,N}=0$, and therefore
\begin{equation}
 B^m_{\zeta,N}-B^c_{\zeta,N}
 =\frac{G}{N^2}\sum_g\mu_{g,N}\mu_{g,N}'\succeq0.
 \label{eq:nuisancemeatgap}
\end{equation}
Define
\[
 \Omega^c_{\eta,N}=L A_{\zeta,N}^{-1}B^c_{\zeta,N}A_{\zeta,N}^{-1\prime}L',\qquad
 \Omega^m_{\eta,N}=L A_{\zeta,N}^{-1}B^m_{\zeta,N}A_{\zeta,N}^{-1\prime}L'.
\]

\begin{assumption}[Regularity of the first stage]\label{as:jointnuisance}
Uniformly over a class $\cP_N^{\rm joint}$, conditional on $\cF_N$: (i) assignment clusters are independent, the dimension $q_\zeta$ is fixed, $0<c\le N/G\le C$, and $\max_g|C_g|\le C$; (ii) a ball of fixed radius about $\zeta_N^0$ lies in the interior of a fixed compact set, the regressors and outcomes are uniformly bounded, and the propensity index stays in a compact region on which $\Lambda$ is strictly increasing and three times continuously differentiable; (iii) the expected estimating equation has a unique root with uniform separation, and its first two derivatives are uniformly bounded in a neighborhood of that root; and (iv) $A_{\zeta,N}$ is uniformly nonsingular, the eigenvalues of $\Omega^c_{\eta,N}$ are bounded above and away from zero, and the eigenvalues of $\Omega^m_{\eta,N}$ are uniformly bounded above.
\end{assumption}

\begin{proposition}[Joint Wald confidence set]\label{prop:jointwald}
Assume that the cluster equations and their first two derivatives are uniformly bounded on a fixed ball about $\zeta_N^0$ inside the parameter space. Let $\widehat\zeta_N$ be the root within $O_p(G^{-1/2})$ of $\zeta_N^0$, whose existence is shown in the proof, of
\[
 N^{-1}\sum_gU_{g,N}(\widehat\zeta_N)=0,
\]
and set $\widehat\eta_N=L\widehat\zeta_N$. If estimation or inversion fails, the confidence set is the whole parameter space. Let $\widehat A_{\zeta,N}$ be the negative sample Jacobian and let
\[
 \widehat B^m_{\zeta,N}=\frac{G}{N^2}\sum_g
 U_{g,N}(\widehat\zeta_N)U_{g,N}(\widehat\zeta_N)',
\]
\[
 \widehat\Omega^m_{\eta,N}
 =L\widehat A_{\zeta,N}^{-1}\widehat B^m_{\zeta,N}
 \widehat A_{\zeta,N}^{-1\prime}L',
 \qquad
 \widehat V^m_{\eta,N}=\widehat\Omega^m_{\eta,N}/G.
\]
Under Assumptions~\ref{as:assign} and~\ref{as:jointnuisance}, for every fixed $\beta\in(0,1)$,
\begin{equation}
 \liminf_{N\to\infty}\inf_{\mathbb P\in\cP_N^{\rm joint}}
 P_{\mathbb P}\!\left
 \{(\eta_N^0-\widehat\eta_N)'
 (\widehat V^m_{\eta,N})^{-1}
 (\eta_N^0-\widehat\eta_N)
 \le\chi^2_{d_\eta,1-\beta}\right\}
 \ge 1-\beta,
 \label{eq:rawwaldcoverage}
\end{equation}
where $d_\eta=\operatorname{rank}(L)$.  The usual cluster-robust ellipsoid is therefore valid, though possibly conservative, when cluster means differ from zero.  If, in addition,
\begin{equation}
 \Delta^{\rm nuis}_{\eta,N}
 =\left\|(\Omega^c_{\eta,N})^{-1/2}
 (\Omega^m_{\eta,N}-\Omega^c_{\eta,N})
 (\Omega^c_{\eta,N})^{-1/2}\right\|_{\rm op}\longrightarrow0
 \label{eq:nuisancecoveq}
\end{equation}
uniformly over the class, then the coverage error in \eqref{eq:rawwaldcoverage} converges to zero uniformly.
\end{proposition}
\begin{proof}
Condition on $\cF_N$. Recall that $\sum_g\mu_{g,N}=0$. Bounded independent cluster scores give $N^{-1}\sum_gU_{g,N}(\zeta_N^0)=O_p(G^{-1/2})$ and the sample negative Jacobian at $\zeta_N^0$ differs from $A_{\zeta,N}$ by $O_p(G^{-1/2})$. The bounded sample second derivatives, uniform interior neighborhood and nonsingularity imply existence and uniqueness of a local root within $O_p(G^{-1/2})$ by the contraction argument below. At the selected root a Taylor expansion yields
\[
 \sqrt G(\widehat\eta_N-\eta_N^0)=L A_{\zeta,N}^{-1}\frac{\sqrt G}{N}\sum_g\widetilde U_{g,N}+o_p(1),
\]
with conditional covariance $\Omega^c_{\eta,N}$. The feasible matrix $\widehat\Omega^m_{\eta,N}$ converges to $\Omega^m_{\eta,N}$, and \eqref{eq:nuisancemeatgap} gives $\Omega^m_{\eta,N}-\Omega^c_{\eta,N}\succeq0$. Assumption~\ref{as:jointnuisance}(iv) gives $\Omega^c_{\eta,N}\succeq cI$ uniformly for some $c>0$, so $\Omega^m_{\eta,N}$ is also uniformly positive definite and the feasible inverse exists with probability approaching one. Hence
\[
 M_N=(\Omega^c_{\eta,N})^{1/2}(\Omega^m_{\eta,N})^{-1}(\Omega^c_{\eta,N})^{1/2}
\]
satisfies $0\preceq M_N\preceq I$, so $Z'M_NZ\le Z'Z$ for $Z\sim N(0,I)$. Slutsky's lemma yields conservative $\chi^2_{d_\eta}$ coverage in \eqref{eq:rawwaldcoverage}. Under \eqref{eq:nuisancecoveq}, $M_N\to I$ and the slack vanishes uniformly. 
The contraction argument applies the map $\mathcal T_N(\zeta)=\zeta+A_{\zeta,N}^{-1}N^{-1}\sum_gU_{g,N}(\zeta)$ on a ball of radius $C\,G^{-1/2}$ about $\zeta_N^0$. With probability at least $1-\epsilon$, for $C$ large enough, its displacement at the center is below half the radius. Its derivative has norm $O_p(G^{-1/2})$ on the ball. It therefore has a unique fixed point in the ball, which is the local root.
\end{proof}

\section{Rosters and calendars}\label{app:rosters}

\subsection{Randomized rosters}
Let $\mathcal G_1,\ldots,\mathcal G_{B_N}$ partition observed shifts and let $Z_{\mathcal G_b}$ be the vector of judges assigned in block $b$.

\begin{assumption}[Independent randomized schedule blocks]\label{as:scheduleblockOA}
Conditional on $\cF_N$, the schedule vectors $Z_{\mathcal G_1},\ldots,Z_{\mathcal G_{B_N}}$ are mutually independent. Dependence within a block is unrestricted. For example, judges may be drawn without replacement or by a random permutation of the eligible judges.
\end{assumption}

For an observable first-order shift contribution $A_{gr}$, define
\[
S^{\mathrm{blk}}_{br}=\sum_{g\in\mathcal G_b}A_{gr}
-E\!\left[\sum_{g\in\mathcal G_b}A_{gr}\mid\cF_N\right],
\qquad
\sigma_{Nr}^2=\sum_{b=1}^{B_N}\V(S^{\mathrm{blk}}_{br}\mid\cF_N).
\]

\begin{proposition}[Schedule-block reduction]\label{prop:scheduleblockOA}
Suppose Assumption~\ref{as:scheduleblockOA} holds and
\[
N(\widehat\nu_r-\nu_{N,r})=\sum_{b=1}^{B_N}S^{\mathrm{blk}}_{br}+\mathcal R_{Nr}.
\]
If the block sums satisfy the conditions of Theorem~\ref{thm:oracle} with $B_N$ in place of $G$, the conclusions of that theorem hold with schedule blocks as the independent units. Theorem~\ref{thm:conc} extends in the same way under the corresponding conditions at the block level. For the first stage the block contribution must be centered:
\[
\widetilde U^{\mathrm{blk}}_{bj}
=\sum_{g\in\mathcal G_b}(A_{gj}-p_jB_{gj})
-E\!\left[\sum_{g\in\mathcal G_b}(A_{gj}-p_jB_{gj})\mid\cF_N\right].
\]
\end{proposition}
\begin{proof}
Regroup the sums in the proofs of Theorems~\ref{thm:oracle} and~\ref{thm:conc} by schedule block. The block totals are independent and centered, and the stated conditions are those used there.
\end{proof}

If one annual roster is the only randomized object, the number of independent assignment draws is the number of years and not the number of shifts.

\subsection{Fixed calendars}
Let $s=1,\ldots,S_N$ index calendar shifts, $j(s)$ the scheduled judge, $\mathcal W_s$ the random batch of cases arriving to shift $s$, and $\mathcal K_N$ the fixed calendar and predetermined strata.

\begin{assumption}[Calendar-exchangeable arrival batches]\label{as:arrivalOA}
Conditional on $\mathcal K_N$, arrival batches are independent across shifts or after grouping shifts into a growing number of arrival blocks. Within a predetermined stratum of court and time, the distribution of the case variables that enter the restrictions does not depend on the judge $j(s)$ named on the calendar. Batch sizes may be random and dependence within a shift is unrestricted.
\end{assumption}

For a fixed true propensity partition, let $A^{\mathrm{arr}}_{sr}$ be the first-order contribution of cases arriving in shift $s$ and set
\[
T_{sr}=A^{\mathrm{arr}}_{sr}-E[A^{\mathrm{arr}}_{sr}\mid\mathcal K_N].
\]
If shifts are grouped into arrival blocks $\mathcal H_1,\ldots,\mathcal H_{L_N}$, write $T^{\mathrm{blk}}_{br}=\sum_{s\in\mathcal H_b}T_{sr}$.

\begin{proposition}[Fixed-calendar arrival reduction]\label{prop:arrivalOA}
Suppose Assumption~\ref{as:arrivalOA} holds and
\[
N(\widehat\nu_r-\nu^{\mathrm{arr}}_{N,r})
=\sum_{b=1}^{L_N}T^{\mathrm{blk}}_{br}+\mathcal R^{\mathrm{arr}}_{Nr},
\]
where the block vectors are conditionally independent given $\mathcal K_N$. If the conditions of Theorem~\ref{thm:oracle} hold with $L_N$ arrival blocks in place of $G$ clusters, its conclusions hold for the statistic centered at $\nu^{\mathrm{arr}}_{N,r}$. Theorem~\ref{thm:generalpartition} then applies once a simultaneous confidence set for the propensities and a valid p-value at the true pattern are available.
\end{proposition}
\begin{proof}
The proof is the same with arrival blocks in place of assignment clusters and $\mathcal K_N$ in place of $\cF_N$.
\end{proof}

\paragraph{The pooled test.} Under Assumption~\ref{as:arrivalOA}, rank the judges in the first $\lceil\tau L_N\rceil$ arrival blocks and use the remaining blocks as the test sample. Given the training blocks, the pairs and weights are fixed. As in Step 1 of the proof of Theorem~\ref{thm:pooled}, each numerator is at most a fixed linear contrast of the judges' frequencies. Under $H_0^{\rm str}$ its centering value $\nu^{\mathrm{arr}}_{N}$ is not positive, because \eqref{eq:cellfree} holds for the arrival distribution in each stratum. Proposition~\ref{prop:arrivalOA} applies to this contrast. Because judge means are correlated through shared days, the variance of the contrast is computed from block scores, and the maximum is taken jointly over $\lambda_h\in\mathcal O_h$.

This assumption does not follow from the use of a rotating calendar. Its plausibility depends on when the calendar is set, on covariate balance, and on whether the timing of arrivals can be manipulated.

\section{Simulation details}\label{app:simulation}

\subsection{Two judges}
In Table~\ref{tab:cellbenchmark} and Figure~\ref{fig:power}(b) the schedules are fixed. Cases are ordered. Under each judge the first cases are treated with a positive outcome, the next are treated with a zero outcome, and the rest are untreated with a zero outcome. Population counts are rounded to integers. The first schedule in the table is an exception. There 9{,}980 cases are treated by both judges with a zero outcome, 40 cases are treated only by the stricter judge with a positive outcome, and 9{,}980 cases are never treated. Exclusion and monotonicity hold. With 2{,}000{,}000 cases in place of 20{,}000 and the same 40 marginal cases, the plug-in test rejects in 50 percent of 4{,}000 draws. Only the assignment is random.

The CHMW test follows their Algorithm 3.1 for judge identities. The settings are those in their Table~1: grid orders up to five, variance floor and infinitesimal constant $10^{-6}$, moment-selection constants $.15\ln n$ and $.85\ln n/\ln\ln n$, and 800 bootstrap draws with $N(1,1)$ weights. The propensities are re-estimated in every draw. With a binary outcome the only event used is $Y=1$, as CHMW recommend. If the event $Y=0$ is added, the rejection rate in the first schedule falls from 37 to 31 percent.

Let $\mathcal S$ be the number of cases with a given potential binary score equal to one, for example treated cases under judge $j$. If cases are assigned independently with known probability $\pi_j$, the observed number is $\operatorname{Bin}(\mathcal S,\pi_j)$. The confidence interval for $\mathcal S$ with error $\gamma$ retains the integers $k$ for which both binomial tails at the observed count exceed $\gamma/2$. The tails are monotone in $k$, so the retained set is an interval, and it covers $\mathcal S$ with probability at least $1-\gamma$. Intervals for several scores are combined by the union bound, which does not require them to be independent.

Projection uses four intervals with error $.05/4$ each, for the two propensities and the two treated-positive shares. It rejects if every attainable pattern violates the restriction at every value in the intervals for the shares. The tests with known and with estimated cells use two intervals with error $.05/2$ each for the shares. The split test classifies judges in a random half and uses the counts in the other half, which are binomial with probability $\pi_j/2$. The test of all pairs uses intervals for the treated-positive and treated-zero shares of both judges with error $.05/4$ each. It rejects if the two differences have strictly opposite signs at every value in the intervals. Because \eqref{eq:cellfree} for the positive outcome requires both treated shares to move in the same direction, this event has probability at most five percent under the structural null.

Projecting over a random split can also be made valid, by using training counts for the propensities and test counts for the shares. This procedure uses less information. In the nearly resolved schedule it rejects in 64 percent of draws, against 99 percent for projection with all cases. In the boundary schedule both reject in less than one percent.

\subsection{One hundred judges}
In Table~\ref{tab:many} each of $100{,}000$ cases is assigned to one of 100 judges with equal probability. The treated-positive share is $.16$ for judges in the lower half and $.16-\delta$ in the upper half. All untreated cases have a zero outcome. Given the caseload, the counts of the three observable categories are drawn from a multinomial distribution, which represents sampling from a large population. The propensity band is $\widehat p_j\pm z_{1-.005/200}\{\widehat p_j(1-\widehat p_j)/B_j\}^{1/2}$. The grouped p-value is \eqref{eq:bonfpattern} with four restrictions, two treatment states and two outcomes, and normal p-values based on the estimated influence function of the difference between cell means. One of the four restrictions is identically zero, because no untreated case has a positive outcome, but it is kept in the count. The cell-free p-value is \eqref{eq:cfp} with $\binom{100}2$ pairs.

The CHMW test is applied to draws from the same design, with the cells of grid orders two to five and the event $Y=1$ for both treatment states.

In the upper panel at most seven judges are unresolved in every draw, and all attainable patterns are enumerated. In the lower panel I evaluate the plug-in pattern and the patterns that assign unresolved judges to the two cells in the order of their treated-positive shares. These patterns are attainable. If one of them has a p-value above $\alpha-\beta$, projection does not reject. The reported frequency counts all other draws as rejections and is therefore an upper bound.

\subsection{The pooled test}
The pooled test uses $\tau=.2$, $\epsilon=.01$, weights $\varpi_h\propto(1/B_{j_h}'+1/B_{k_h}')^{-1}$ and four restrictions. In Table~\ref{tab:cellbenchmark} each case of the fixed schedule enters the training sample with probability $\tau$. In Table~\ref{tab:many} the split is applied to the simulated counts. The design with an isolated violation changes the treated-positive share of the judge with the 25th lowest propensity from .16 to .24.

Table~\ref{tab:pooledextra} reports further results. Training shares between .1 and .3 give similar power, and one half gives less. The lower panel uses valid designs in which the treated-positive share is $(p_j-1/2)_+$ and the propensities are equally spaced within a small distance of one half. In these designs the order of the judges is difficult to learn. The pooled test almost never rejects, whereas the CHMW test rejects in up to 13 percent of draws at the five percent level. The over-rejection becomes smaller as the spread of the propensities increases or the number of judges becomes large.

\begin{table}[htbp]\centering\small
\caption{Further results for the pooled test, nominal level .05}\label{tab:pooledextra}
\begin{tabular}{lrrrr}\toprule
\multicolumn{5}{l}{\emph{Power against a one-point violation, 100 judges}}\\
Training share $\tau$ & .1 & .2 & .3 & .5\\\midrule
Away from boundary & .963 & .956 & .917 & .795\\
Near boundary & .785 & .866 & .872 & .752\\\addlinespace
\multicolumn{5}{l}{\emph{Equal treated-positive shares, propensities in $[.3,.7]$}}\\
Judges & 2 & 10 & 100 & \\\midrule
Rejection rate & .014 & .012 & .012 & \\\addlinespace
\multicolumn{5}{l}{\emph{Valid designs near one half}}\\
& \multicolumn{2}{c}{Distance up to .002} & \multicolumn{2}{c}{Distance up to .01}\\
Judges, cases per judge & Pooled & CHMW & Pooled & CHMW\\\midrule
2, 1{,}000 & .000 & .120 & .001 & .077\\
2, 10{,}000 & .000 & .116 & .000 & .000\\
4, 1{,}000 & .000 & .102 & .000 & .093\\
4, 10{,}000 & .000 & .126 & .000 & .009\\
10, 1{,}000 & .000 & .111 & .000 & .051\\
10, 10{,}000 & .000 & .094 & .000 & .002\\
20, 1{,}000 & .000 & .109 & .000 & .021\\
20, 10{,}000 & .000 & .071 & .000 & .000\\
100, 1{,}000 & .000 & .065 & .000 & .001\\
100, 10{,}000 & .000 & .010 & .000 & .000\\
\bottomrule
\end{tabular}
\par\smallskip\begin{minipage}{.9\textwidth}\footnotesize Notes: 4{,}000 draws per entry in the first panel, 20{,}000 in the second and 2{,}000 in the third. In the second panel expected caseloads are 10{,}000, 2{,}000 and 1{,}000 per judge, and the share is $.3$. Monte Carlo standard errors are at most .008.\end{minipage}
\end{table}

Table~\ref{tab:skewed} repeats the 100-judge design of Table~\ref{tab:many} with unequal caseloads. The judges' assignment probabilities are proportional to independent lognormal draws with unit log-variance, placed at random over the judges and held fixed across draws. The total number of cases is 100{,}000, so caseloads range from 27 to 5{,}423 and the ten largest judges hear 35 percent of the cases. All tests keep their size. Power is lower than with equal caseloads for the pooled test, because the weights $\varpi_h$ favor the pairs with the most cases. The middle panel shows that a variance floor of $\epsilon=.001$ gives the same results as $\epsilon=.01$. The last panel is a balance test with two judges and 20{,}000 cases. The outcome is a characteristic fixed before assignment, equal to one for the 40 defendants whom only the stricter judge would detain and zero for everyone else. Exclusion and monotonicity hold, yet the CHMW test rejects in 38 percent of draws.

\begin{table}[htbp]\centering\small
\caption{Unequal caseloads, variance floor and a balance test, nominal level .05}\label{tab:skewed}
\begin{tabular}{llrrrr}\toprule
&& \multicolumn{4}{c}{Violation $\delta$}\\
Propensities & Test & 0 & .005 & .01 & .02\\\midrule
\multicolumn{6}{l}{\emph{Unequal caseloads, 100 judges}}\\
Separated & Pooled & .014 & .252 & .824 & 1.000\\
& All pairs & .017 & .033 & .082 & .475\\
& Pooled and all pairs & .019 & .185 & .768 & 1.000\\
& CHMW & .056 & .686 & .995 & 1.000\\\addlinespace
Near boundary & Pooled & .004 & .139 & .627 & .999\\
& All pairs & .012 & .027 & .056 & .493\\
& Pooled and all pairs & .010 & .088 & .540 & .999\\
& CHMW & .047 & .689 & .997 & 1.000\\\midrule
\multicolumn{6}{l}{\emph{Pooled test with $\epsilon=.01$ and $\epsilon=.001$, equal caseloads}}\\
Separated & $\epsilon=.01$ & .013 & .397 & .947 & \\
& $\epsilon=.001$ & .013 & .384 & .949 & \\
Near boundary & $\epsilon=.01$ & .014 & .280 & .875 & \\
& $\epsilon=.001$ & .012 & .280 & .878 & \\\midrule
\multicolumn{6}{l}{\emph{Balance test, two judges, 20{,}000 cases}}\\
& Pooled & .000 &&&\\
& CHMW & .381 &&&\\\bottomrule
\end{tabular}
\par\smallskip\begin{minipage}{.9\textwidth}\footnotesize Notes: In the first panel, 4{,}000 draws per entry for the pooled test, 2{,}000 for the test of all pairs and the combination, and 1{,}000 for the CHMW test. 4{,}000 draws per entry in the second panel and 5{,}000 in the third. With unequal caseloads and $\epsilon=.001$ the pooled test rejects at rates within .01 of those in the first panel. In the designs with equal treated-positive shares of the previous table the two floors give rates within .001 of each other.\end{minipage}
\end{table}

\subsection{Cross-fitting}\label{app:crossfit}
Table~\ref{tab:crossfit} reports the cost of splitting and a cross-fitted version of the pooled test. The infeasible test ranks the judges by their true propensities and uses all cases as test cases. Any scheme that reuses the cases can do no better than this. In the cross-fitted version the cases are divided at random into five folds. For each fold the judges are ranked and paired with the other four, and the numerators and variances of the four restrictions are computed with the cases of the fold, as in the pooled test. Numerators and variances are summed over the folds, each restriction is studentized by the root of the summed variance, and the four p-values are combined by the Bonferroni rule. The valid designs are those of Tables~\ref{tab:cellbenchmark} and~\ref{tab:pooledextra}. Five times the smallest fold p-value and twice their average are valid under any dependence. At $\delta=.01$ they reject in 68 and 1 percent of draws (separated) and 34 and 0 percent (near). At level .025 one split rejects in 93 and 81 percent, against 96 and 88 at .05 in the same draws.

\begin{table}[htbp]\centering\small
\caption{The cost of splitting and a cross-fitted pooled test, nominal level .05}\label{tab:crossfit}
\begin{tabular}{llrrr}\toprule
Design & $\delta$ & One split & Five folds & Infeasible\\\midrule
100 judges, separated & 0 & .011 & .012 & .014\\
& .005 & .382 & .459 & .473\\
& .01 & .960 & .984 & .986\\\addlinespace
100 judges, near boundary & 0 & .010 & .005 & .012\\
& .005 & .284 & .310 & .485\\
& .01 & .887 & .956 & .986\\\addlinespace
Two judges, first schedule of Table~\ref{tab:cellbenchmark} & 0 & .000 & .000 & \\
Valid designs near one half, 2 to 100 judges & 0 & .000 & .000 & \\
Equal treated-positive shares, 2 to 100 judges & 0 & .012--.014 & .012--.014 & \\\bottomrule
\end{tabular}
\par\smallskip\begin{minipage}{.93\textwidth}\footnotesize Notes: 4{,}000 draws per entry in the 100-judge designs, 20{,}000 in the two-judge design, 4{,}000 in each of the six valid designs near one half (2, 10 and 100 judges with 1{,}000 cases each, spreads .002 and .01), and 10{,}000 in each design with equal shares. The infeasible test uses separate draws from the same designs. One split uses $\tau=.2$.\end{minipage}
\end{table}

\subsection{A test based on average outcomes}\label{app:fll}
Table~\ref{tab:fll} applies the fit component of the test of \citet{frandsenlefgrenleslie2023} to the designs of Tables~\ref{tab:many} and~\ref{tab:skewed}. This is their test with weight one on the fit component, which they recommend when there are many judges. The average outcome of each judge is fitted by weighted least squares on a quadratic B-spline in the estimated propensity, with interior knots at quantiles of the estimated propensities. The weight of judge $j$ is $B_j/\{\bar y_j(1-\bar y_j)\}$, where $\bar y_j$ is the judge's average outcome. The minimized weighted sum of squares is compared with the chi-squared distribution whose degrees of freedom are the number of judges minus the number of spline coefficients. Their slope component bounds the slope of the fitted function by one in absolute value. In these designs the judge means differ by at most .02 between propensities at least .04 apart, so the slope component cannot add power.

\begin{table}[htbp]\centering\small
\caption{A test based on average outcomes, 100 judges, nominal level .05}\label{tab:fll}
\begin{tabular}{llrrrr}\toprule
&& \multicolumn{4}{c}{Violation $\delta$}\\
Caseloads, propensities & Interior knots & 0 & .005 & .01 & .02\\\midrule
Equal, separated & 5 & .032 & .033 & .034 & .029\\
& 10 & .038 & .041 & .041 & .038\\
Equal, near boundary & 5 & .038 & .041 & .060 & .101\\
& 10 & .039 & .045 & .058 & .104\\\addlinespace
Unequal, separated & 5 & .066 & .058 & .069 & .081\\
& 10 & .065 & .062 & .065 & .088\\
Unequal, near boundary & 5 & .061 & .072 & .098 & .145\\
& 10 & .061 & .069 & .097 & .147\\\bottomrule
\end{tabular}
\par\smallskip\begin{minipage}{.9\textwidth}\footnotesize Notes: 2{,}000 draws per entry. The designs and caseloads are those of Tables~\ref{tab:many} and~\ref{tab:skewed}. For comparison, the pooled test rejects in .954 and .879 of draws at $\delta=.01$ with equal caseloads, and in .824 and .627 with unequal caseloads.\end{minipage}
\end{table}

\subsection{Thirty judges and finer grids}\label{app:mc-dgp}
There are $N=360{,}000$ fixed cases and $J=30$ judges. Each case is assigned independently with probability $1/30$ to each judge. Judge $j$ has an integer treatment total $M_j$ and potential treatment
\[
D_i(j)=\1\{i\le M_j\},\qquad p_j=M_j/N.
\]
The propensities are the following values, rounded to integer totals. The values
\[
.225,
\quad .291\overline6,
\quad .366\overline6,
\quad .45,
\quad .55,
\quad .633\overline3,
\quad .708\overline3,
\quad .775
\]
are shared by 27 judges. The other three judges have propensities $.397$, $.4005$ and $.403$. The first group is far from every endpoint of the grid of order five. The last three are close to the endpoint $.4$.

Under the null, exclusion holds with
\[
Y_i(1)=\1\{i\le .15N\}.
\]
Untreated outcomes are zero. Because $.15<\min_jp_j$, the treated-positive share is $.15$ for every judge, and the restrictions for treated cases bind. Two alternatives change the outcomes of a single judge, for whom $Y_i(1,j)=\1\{i\le.205N\}$. In the interior alternative this judge has propensity $.3667$. In the boundary alternative the propensity is $.4005$. Both violate exclusion and leave the propensities unchanged.

For each assignment I record the caseload, the treated count and the count of treated cases with a positive outcome. The restrictions use every ordered pair of cells $[a/k,(a+1)/k]$ with $k\le Q$. P-values follow Section~\ref{subsec:implementation}, with the count of active restrictions for each pattern. The propensity band is the Bernstein band of Theorem~\ref{thm:bernstein} with $\beta=.005$. Interval endpoints are rounded outward, and intersections with the atoms are computed in exact rational arithmetic. Projection enumerates all attainable patterns. The relaxation is the upper bound in Proposition~\ref{prop:coordrelax}.

\begin{table}[htbp]\centering\small
\caption{Thirty judges: rejection frequencies, nominal level .05}\label{tab:mccompact}
\begin{tabular}{llrrrrrr}\toprule
& & \multicolumn{3}{c}{Nominal} & \multicolumn{3}{c}{Size-corrected}\\\cmidrule(lr){3-5}\cmidrule(l){6-8}
$Q$ & Test & Null & Interior & Boundary & Null & Interior & Boundary\\\midrule
3 & Known cells & .037 & .720 & .717 & .051 & .758 & .767\\
3 & Plug-in & .037 & .720 & .717 & .051 & .758 & .767\\
3 & Projection & .035 & .705 & .697 & .051 & .758 & .766\\
3 & Relaxation & .035 & .705 & .697 & .051 & .758 & .766\\\addlinespace
5 & Known cells & .030 & .869 & .963 & .046 & .906 & .977\\
5 & Plug-in & .029 & .820 & .894 & .047 & .873 & .921\\
5 & Projection & .021 & .754 & .730 & .046 & .854 & .835\\
5 & Relaxation & .021 & .754 & .680 & .045 & .854 & .783\\\bottomrule
\end{tabular}
\par\smallskip\begin{minipage}{.95\textwidth}\footnotesize Notes: 5{,}000 assignments under the null and 2{,}000 under each alternative. ``Boundary'' changes the outcomes of the judge with propensity $.4005$, which is near a boundary at $Q=5$ only. Size-corrected columns use each test's fifth percentile from 1{,}000 separate null draws. Monte Carlo standard errors are at most $.003$ under the null and $.011$ otherwise.\end{minipage}
\end{table}

At $Q=3$ nearly every draw has a single attainable pattern. At $Q=5$ an average of 3.2 of the 30 judges are unresolved, with 10.6 percent of cases. The median number of patterns is 27 and the maximum is 729. After size correction the difference in power between known cells and projection at the boundary alternative is $.142$. A simultaneous 95 percent interval that accounts for simulation error in both the critical values and the powers is $[.039,.257]$. The corresponding interval for the interior alternative is $[-.107,.190]$. The relaxation costs five points of power relative to exact projection at the boundary alternative.

\section{Details on the applications}\label{app:empiricaldetails}

\subsection{The cell-free p-value}

Let $\widehat{\boldsymbol\mu}_j$ be the vector of estimated probabilities of $(D,Y)=(0,0),(0,1),(1,0),(1,1)$ for judge $j$, with the first two entries negated. Under the structural null, for each pair $j<k$ either all four entries of $\boldsymbol\mu_j-\boldsymbol\mu_k$ are nonpositive or all are nonnegative. Let $\widehat\pi_{jk}^+$ and $\widehat\pi_{jk}^-$ be Bonferroni p-values over the four entries for these two hypotheses. The cell-free p-value is
\begin{equation}\label{eq:cfp}
\widehat\pi^{\rm CF}=\min\Bigl\{1,\tbinom J2\min_{j<k}\max(\widehat\pi_{jk}^+,\widehat\pi_{jk}^-)\Bigr\}.
\end{equation}
At least one of the two hypotheses is true for each pair, so the maximum is a valid p-value for the pair if each component is valid. The union bound over pairs gives validity overall. No ordering of the judges is estimated.

\subsection{Miami-Dade}

The archive contains 94{,}210 cases. Dropping judges with fewer than 200 cases leaves 91{,}282 cases and 146 judges. Only 1{,}847 of the 5{,}256 possible judge--stratum combinations are observed under the coarse stratification, and the analysis is restricted to these.

The three judges are chosen from caseloads alone. Among the 859 comparable sets I maximize the smallest number of court dates per judge, then the number of shared strata, then the number of cases. The selected judges share eight misdemeanor strata in 2006--2010, and each sat on at least 33 dates. Joint frequencies of treatment and outcome are averaged over the eight strata with equal weights. Judges have equal weight within cells.

Let $n_{gsj}$ be the number of cases of judge $j$ in stratum $s$ on date $g$, $n_{sj}=\sum_gn_{gsj}$, and $\omega_{gj}=\sum_s\tfrac18n_{gsj}/n_{sj}$. The Gaussian calculation uses ratio scores by court date. The Hoeffding calculation conditions on caseloads and assumes that court dates are independent and that joint probabilities are constant within each judge--stratum combination. The simultaneous radius for judge $j$ is then $\{\tfrac12\sum_g\omega_{gj}^2\log(6/\beta)\}^{1/2}$ with $\beta=.005$. For a contrast with judge weights $c_j$ and observed value $t>0$, the one-sided p-value is $\exp(-2t^2/\sum_g\mathcal B_g^2)$ with $\mathcal B_g=\sum_j|c_j|\omega_{gj}$, and one if $t\le0$. A structural interpretation of the pooled comparison also requires a common ordering of judges across strata.

\begin{table}[htbp]\centering\small
\caption{Miami-Dade: confidence intervals and number of attainable patterns}\label{tab:miami}
\begin{tabular}{lrrr}\toprule
Judge & Release rate & Gaussian & Hoeffding\\\midrule
First & .277 & [.111,.443] & [0,.717]\\
Second & .165 & [.053,.277] & [0,.661]\\
Third & .245 & [.075,.414] & [0,.687]\\\midrule
Patterns at $Q=3$ &&9&245\\
Patterns at $Q=4$ &&75&567\\
Patterns at $Q=5$ &&405&2{,}925\\\bottomrule
\end{tabular}
\par\smallskip\begin{minipage}{.92\textwidth}\footnotesize Notes: 717 cases, 112 court dates, eight strata with equal weights, simultaneous error .005. All grouped p-values, plug-in and projected, equal one. The cell-free p-value is .63 with the Gaussian and one with the Hoeffding calculation.\end{minipage}
\end{table}

For the analysis of all 859 sets the error allowance is $.005/859$ per set. The sets cover 20{,}229 cases, 63 judges and 33 strata. In every set the three Hoeffding intervals have a common point. At a common propensity all three judges belong to the same cells, every contrast is zero, and the projected p-value is one. The local cell-free p-values also equal one.

\subsection{Philadelphia}

The records cover September 2006 to February 2013. For each sample I compute the joint frequencies of detention and conviction for each magistrate on each day of the week and average over the seven days with equal weights. All magistrate-by-day combinations are observed. Standard errors use weekly ratio scores with Bartlett weights at lags zero, four and eight. The raw-frequency version omits the averaging and treats either 336 weeks or 78 months as independent blocks. Simultaneous propensity bands have error $.005$.

\begin{table}[htbp]
\centering\small
\caption{Philadelphia: percent of cases with unresolved magistrates at $Q=5$}\label{tab:phillycase}
\begin{tabular}{lrrrrr}\toprule
& &\multicolumn{2}{c}{Raw frequencies}&\multicolumn{2}{c}{Day averages}\\\cmidrule(lr){3-4}\cmidrule(l){5-6}
Sample & Cases & Week & Month & No lags & Eight lags\\\midrule
All &331{,}971&63.1&79.5&63.1&79.5\\
Aggravated assault&30{,}039&64.4&70.5&64.4&64.4\\
Robbery&24{,}303&64.7&64.7&64.7&64.7\\
Drug sale&42{,}015&50.5&67.6&67.6&83.2\\
Drug possession&44{,}837&48.7&82.7&48.7&82.7\\\bottomrule
\end{tabular}
\end{table}

All magistrates are resolved in the full sample at $Q=3$ and $Q=4$, and some are unresolved at $Q=5$ in every sample (Table~\ref{tab:phillycase}). Across the 30 raw specifications and the 45 specifications with day averages, the projected p-value is always one, and an attainable pattern with p-value one certifies this without enumeration. No plug-in p-value is below five percent. The smallest is $.0695$, for drug possession at $Q=4$ with raw frequencies and monthly blocks.

\begin{table}[htbp]\centering\small
\caption{Philadelphia: cell-free p-values}\label{tab:matchedphilly}
\begin{tabular}{lrrr}\toprule
Sample & No lags & Four lags & Eight lags\\\midrule
All & $5.5\times10^{-8}$ & $8.2\times10^{-7}$ & $2.1\times10^{-6}$\\
Aggravated assault &1&1&1\\
Robbery &1&1&1\\
Drug sale & .0010 & .0013 & .0010\\
Drug possession & $2.4\times10^{-9}$ & $2.8\times10^{-5}$ & $1.9\times10^{-4}$\\\bottomrule
\end{tabular}
\par\smallskip\begin{minipage}{.92\textwidth}\footnotesize Notes: P-values from \eqref{eq:cfp} with 28 pairs, day averages and Bartlett weights on weekly scores. The nine values below .05 also survive a Bonferroni correction over the 15 entries.\end{minipage}
\end{table}

\begin{table}[htbp]\centering\small
\caption{Philadelphia: leading pairs of magistrates, four lags}\label{tab:phillypairs}
\begin{tabular}{lrrrrr}\toprule
Sample (pair) & $\widehat p_j$ & $\widehat p_k$ & Positive & Negative & Adjusted $p$\\\midrule
All (1,5)&40.23&41.33&3.39 (.60)&$-4.49$ (.61)&$8.2\times10^{-7}$\\
Drug sale (1,5)&41.40&46.38&4.40 (1.04)&$-9.37$ (1.71)&.0013\\
Drug possession (2,5)&25.83&19.04&7.54 (1.06)&$-8.01$ (1.59)&$2.8\times10^{-5}$\\\bottomrule
\end{tabular}
\par\smallskip\begin{minipage}{.92\textwidth}\footnotesize Notes: Detention rates in percent. ``Positive'' and ``Negative'' are the entries of $100(\widehat{\boldsymbol\mu}_j-\widehat{\boldsymbol\mu}_k)$ with the largest positive and negative studentized values, with standard errors in parentheses. They refer to $(D,Y)=(1,0)$ and $(1,1)$ in the first two rows and to $(1,0)$ and $(0,0)$ in the third. P-values are multiplied by 28.\end{minipage}
\end{table}

\paragraph{Overlap and time effects.} There are six shift categories. Magistrates 1 and 5 share one of them (55{,}213 cases), and magistrates 2 and 7 share another (54{,}562 cases). Each remaining shift has one magistrate. Magistrate 1 last sat on 23 February 2009 and magistrate 5 first sat on 1 March 2009. Magistrate 2 last sat on 21 February 2008 and magistrate 7 first sat the next day. Neither pair sat on a common day.

\begin{table}[!b]\centering\footnotesize
\caption{Philadelphia: time checks for the leading pairs}\label{tab:phillytime}
\begin{tabular}{lrrrr}\toprule
Comparison & Cases & Positive & Negative & Pair $p$\\\midrule
\multicolumn{5}{l}{\emph{All (1,5)}}\\
\quad 4 weeks & 532/574 & 6.15 (0.38) & $-0.40$ (0.60) & 1\\
\quad 8 weeks & 1{,}164/1{,}195 & 5.07 (1.62) & 0.76 (0.73) & .86\\
\quad 13 weeks & 2{,}070/2{,}201 & 3.28 (1.36) & 0.04 (0.83) & .062\\
\quad 26 weeks & 4{,}218/4{,}438 & 2.95 (0.98) & 1.49 (0.89) & 1\\
\quad Magistrates 3, 4, 6, 8, change & -- & 2.99 & $-4.24$ & \\
\quad Difference in differences & -- & 0.40 (0.63) & $-0.25$ (0.51) & .65\\
\multicolumn{5}{l}{\emph{Drug sale (1,5)}}\\
\quad 4 weeks & 44/55 & 2.10 (0.60) & 26.61 (1.17) & 1\\
\quad 8 weeks & 103/155 & $-5.15$ (2.85) & 11.79 (6.97) & .18\\
\quad 13 weeks & 225/276 & 3.32 (4.54) & $-2.07$ (7.21) & 1\\
\quad 26 weeks & 444/543 & 2.37 (2.57) & 2.83 (4.40) & 1\\
\quad Magistrates 3, 4, 6, 8, change & -- & 4.70 & $-8.16$ & \\
\quad Difference in differences & -- & $-0.30$ (1.14) & $-1.21$ (1.43) & .62\\
\multicolumn{5}{l}{\emph{Drug possession (2,5)}}\\
\quad 4 weeks & 102/135 & 8.33 (0.66) & 2.03 (1.83) & .29\\
\quad 8 weeks & 191/278 & 8.01 (2.54) & 2.59 (2.92) & .003\\
\quad 13 weeks & 310/452 & 5.93 (1.80) & 3.77 (1.59) & .72\\
\quad 26 weeks & 664/893 & 4.58 (1.47) & 0.51 (2.01) & .94\\
\quad Magistrates 3, 4, 6, 8, change & -- & 4.50 & $-10.48$ & \\
\quad Difference in differences & -- & 3.04 (0.96) & 2.47 (1.34) & 1\\
\bottomrule
\end{tabular}
\par\smallskip\begin{minipage}{.94\textwidth}\footnotesize Notes: Signed contrasts in percentage points (standard errors), cells as in Table~\ref{tab:phillypairs}. Cases of the two magistrates. Day averages, Bartlett weights at four lags. ``Pair $p$'' is not adjusted for the number of pairs.\end{minipage}
\end{table}

Table~\ref{tab:phillytime} reports the first two checks of Section~\ref{sec:empirical}. A window of $W$ weeks compares the last $W$ weeks of magistrate 1 with the first $W$ weeks of magistrate 5. For magistrates 2 and 5, who sat a year apart, only the difference in differences is informative. It subtracts the change between the two periods among magistrates 3, 4, 6 and 8, who sat in most weeks of both. Over the full periods the contrasts are those of Table~\ref{tab:phillypairs}, with single-pair p-values of $2.9\times10^{-8}$, $4.7\times10^{-5}$ and $1.0\times10^{-6}$. Near the switch the detained-and-convicted gap is $-0.4$ points, against $-4.5$ over the full periods.

For the third check, the two changes of roster divide the records into periods with 79{,}615, 57{,}718 and 194{,}638 cases. Within each period I compute the pair p-values as in Table~\ref{tab:matchedphilly} and correct for all 45 pairs. The adjusted p-value is one in all nine specifications. The smallest unadjusted pair p-values are .067, .055 and .051 for all cases at zero, four and eight lags, .23, .15 and .10 for drug sales, and .049, .041 and .053 for drug possession.

\singlespacing

\end{document}